\documentclass[letterpaper,11pt]{article}
\pdfoutput=1

\usepackage{jheppub}
\usepackage{multirow}
\usepackage{xspace}
\usepackage[countmax]{subfloat}
\usepackage{enumitem}
\usepackage{amssymb}
\usepackage{amsmath}
\usepackage{cancel}
\usepackage{color}
\usepackage{braket}
\usepackage{graphicx}
\usepackage{multirow}
\usepackage{verbatim} 
\usepackage{amsthm}
\usepackage{slashed}
\usepackage{wasysym}
\usepackage{simplewick}
\usepackage{mathtools}
\usepackage{soul}
\usepackage{subcaption}
\usepackage{xspace}
\usepackage{hyperref}
\usepackage{float}
\usepackage{adjustbox}
\usepackage{xcolor}
\usepackage{marginnote}
\usepackage[normalem]{ulem}

\definecolor{dancomment}{RGB}{0,159,0}
\newcommand{\fd}[2]{\parbox{#1}{\includegraphics[width=#1]{#2}}}

\def\cB{\mathcal{B}}

\def\cL{\mathcal{L}}

\def\cO{\mathcal{O}}
\def\cS{\mathcal{S}}

\def\cP{\mathcal{P}}

\def\nn{{\nonumber}}
\def\mcdot{\!\cdot\!}

\newcommand{\Eq}[1]{Equation~\eqref{#1}}

\DeclareRobustCommand{\Sec}[1]{Sec.~\ref{#1}}
\DeclareRobustCommand{\Secs}[2]{Secs.~\ref{#1} and \ref{#2}}

\DeclareRobustCommand{\Tab}[1]{Table~\ref{#1}}

\DeclareRobustCommand{\Eq}[1]{Eq.~(\ref{#1})}

\newcommand{\refcite}[1]{ref.~\cite{#1}}

\def\be{\begin{equation}}
\def\ee{\end{equation}}

\newcommand{\nbar}{{\bar n}}

\newcommand{\SCETI}{\mbox{${\rm SCET}_{\rm I}$}\xspace}
\newcommand{\SCETII}{\mbox{${\rm SCET}_{\rm II}$}\xspace}

\newcommand{\Sl}[1]{\slashed{#1}}

\allowdisplaybreaks[3]

\newcommand{\eq}[1]{Eq.~\eqref{eq:#1}}
\newcommand{\eqs}[2]{Eqs.~\eqref{eq:#1} and \eqref{eq:#2}}

\renewcommand{\sec}[1]{Sec.~\ref{sec:#1}}
\newcommand{\secs}[2]{Secs.~\ref{sec:#1} and \ref{sec:#2}}

\newcommand{\app}[1]{App.~\ref{app:#1}}

\newcommand{\citerefs}[1]{refs.~\cite{#1}}

\newcommand{\sdt}{\!\cdot\!}

\newcommand\bn{{\bar n}}

\newcommand{\lqcd}{\Lambda_\mathrm{QCD}}

\newcommand{\bnP}{\overline {\mathcal P}}

\def\RPIO{\text{RPI-0} }

\def\lambdahalf{\lambda^{1/2}}

\definecolor{darkgreen}{rgb}{0.13,0.55,0.13}
\definecolor{purple}{RGB}{153, 0, 153}

  \newcount\hour \newcount\minute
  \hour=\time \divide \hour by 60 \minute=\time
  \newcommand{\todaytime}{\today \ -- \number\hour :\ifnum \minute<10 0\fi\number\minute}

\preprint{\vbox{%
\hbox{MIT-CTP 5024}
\hbox{CERN-TH-2026-210}
}
}

\title{Subleading Power Lagrangians in \SCETII}

\author[a]{Cyuan-Han Chang,}
\author[b]{Anna Ferdinand,}
\author[b]{Iain W. Stewart,}
\author[c]{and Gherardo Vita}

\affiliation[a]{Leinweber Institute for Theoretical Physics, University of Chicago, Chicago, Illinois 60637, USA}
\affiliation[b]{Center for Theoretical Physics - a Leinweber Institute,\,Massachusetts Institute of Technology,\\ 
Cambridge,\,MA\,02139,\,USA}
\affiliation[c]{CERN, Theoretical Physics Department, CH-1211 Geneva 23, Switzerland}

\emailAdd{cchang10@uchicago.edu}
\emailAdd{annaferd@mit.edu}
\emailAdd{iains@mit.edu}
\emailAdd{gherardo.vita@cern.ch}

\abstract{
Recent progress has been made in studying factorization beyond leading power using the Soft Collinear Effective Theory (SCET). An important distinction in dealing with SCET is the scaling of the soft degrees of freedom. Transverse momentum sensitive observables are described by SCET$_{\rm II}$, an effective theory where the soft degrees of freedom scale as the transverse momentum of collinear particles and have the same virtuality as the collinear fields.  
Glauber operators that describe factorization violation at leading power, as well as forward scattering processes and the Regge limit, also appear in SCET$_{\rm II}$.
In this paper, we enumerate the operators that appear in the subleading power Lagrangians of SCET$_{\rm II}$ with non-zero tree level matching.
These include subleading effects generated by integrating out hard, hard-collinear, and Glauber exchanges, which can't be uniquely disentangled at this order.
These results are needed to study factorization and resummation of transverse momentum distributions, collider correlators, and forward scattering processes beyond leading power.
}


\begin{document}
 
\maketitle

\section{Introduction}\label{sec:intro}

Understanding the behavior of Quantum Chromodynamics (QCD) is crucial to making precise theoretical predictions for collider physics observables.
Factorization theorems allow us to separate the relevant energy scales entering a process in order to describe the cross sections as convolutions of self-consistent objects encoding the physics of different scales in a way that is valid at all orders in perturbation theory~\cite{Collins:1989gx}.
Because of the non-Abelian structure of the gauge theory, factorization theorems are in general difficult to prove in QCD.
Soft and Collinear Effective Theory \cite{Bauer:2000ew, Bauer:2000yr, Bauer:2001ct, Bauer:2001yt}, an effective field theory describing the soft and collinear limits of QCD, allows for a systematic power expansion in $\lambda \ll 1$ at the level of the Lagrangian, and simplifies many aspects of factorization proofs \cite{Bauer:2002nz}, although not obviously the cancellation of effects associated with the Glauber region~\cite{Rothstein:2016bsq}.
While many results regarding factorization theorems are known at leading power, the situation at subleading powers is much less well understood, but also lends itself well to study with SCET.

As in any EFT the determination of the fundamental degrees of freedom plays a crucial role in setting up the theory. In SCET, the momentum of an energetic particle collinear to a reference axis $n$ has scaling
\be\label{eq:collMomScaling}
	p_n^\mu \sim Q(\lambda^2, 1, \lambda)\,,
\ee
where $Q$ is some reference hard scale, $\lambda \ll 1$ is the power counting parameter of the theory, and we used the lightcone decomposition and notation
\be
	p^\mu = \bn\cdot p \frac{n^\mu}{2} + n\cdot p \frac{\bn^\mu}{2}  + p_\perp^\mu \equiv (n\cdot p,\bn \cdot p, p^\mu_\perp).
\ee
An important distinction in dealing with SCET is the scaling of the soft degrees of freedom. In what is called \SCETI$\!\!$, the scaling of the (ultra)soft particles is
\be\label{eq:usoftMomScaling}
	p_{us}^\mu \sim Q(\lambda^2,\lambda^2,\lambda^2)\,,
\ee
and therefore collinear fields are directly sensitive to the soft radiation only through their small light-cone component.
On the other hand, one can consider an EFT where the soft degrees of freedom have scaling
\be\label{eq:softMomScaling}
	p_s^\mu \sim Q(\lambda,\lambda,\lambda)\,.
\ee
This setup is called \SCETII \cite{Bauer:2002aj} and is, for example, relevant for transverse momentum sensitive observables where the soft radiation can change the perpendicular momentum of collinear fields.
\begin{figure}
\centering
    \fd{0.4\textwidth}{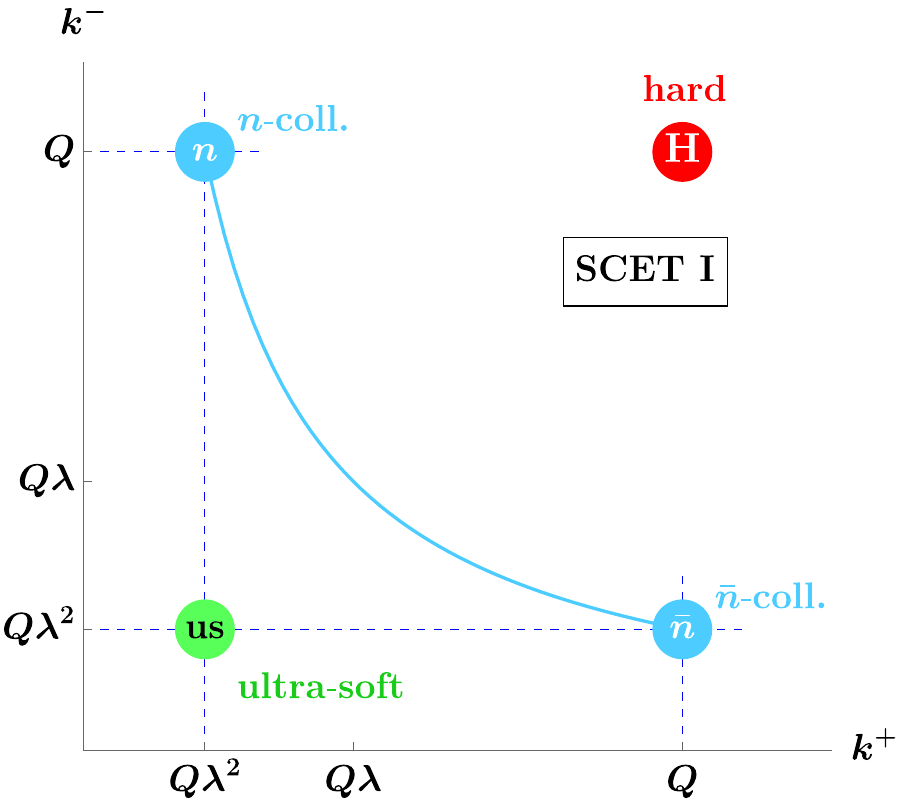}
    \hspace{0.1 \textwidth}
    \fd{0.4\textwidth}{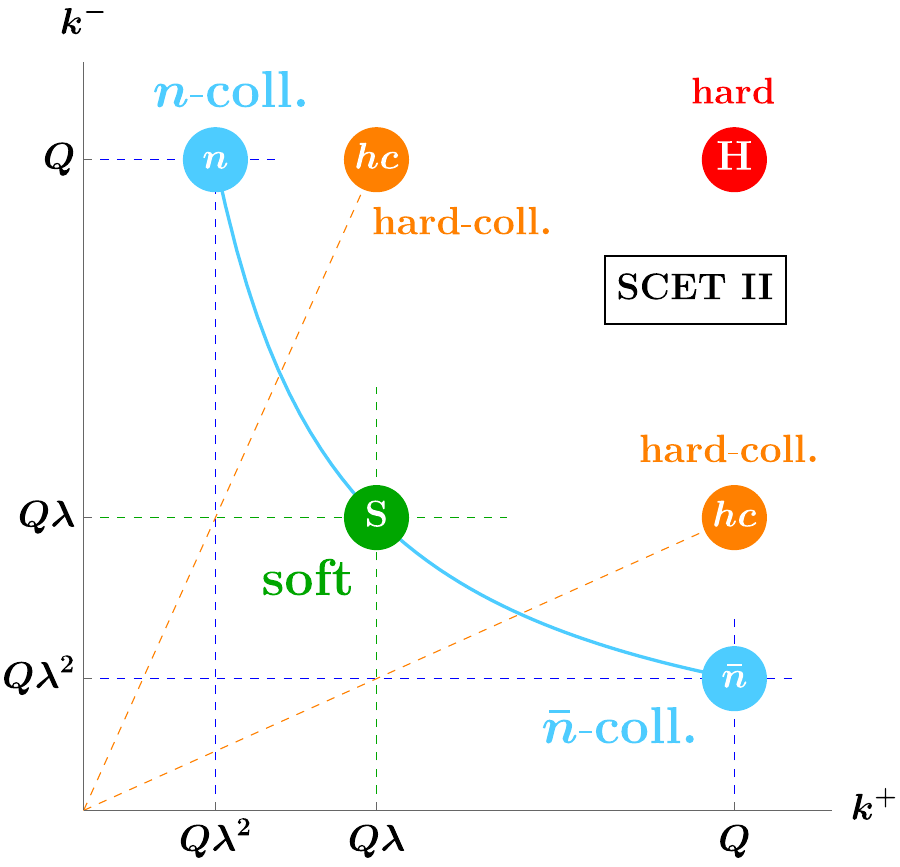}
    \caption{Representation of the modes in \SCETI (left) and \SCETII (right) in the lightcone coordinates plane. Diagonal dashed lines pictorially identify the rapidity sectors. Note that in this picture all modes are on-shell modes apart from hard and hard-collinear modes which are integrated out. Glauber modes are not shown.}\label{fig:lightconeplane}
\end{figure}
Note that the interactions between soft and collinear fields in \SCETII are more non-local than the interactions in \SCETI. In \SCETI if we consider the interaction between an ultrasoft particle of momentum $p_{us}^\mu$ and a collinear particle of momentum $p_n^\mu$, then since
\begin{align}
  p_f^\mu = p_n^\mu + p^\mu_{us} \sim (\lambda^2, 1, \lambda) \sim p_n^\mu
  \,,
\end{align}
the resulting particle with momentum $p_f^\mu$ is still described by a collinear field in the EFT. Thus collinear-ultrasoft interactions can be described by a local \SCETI Lagrangian, both at leading and subleading power. On the other hand, for an interaction between a collinear particle with $p_n^\mu$ and a soft particle with $p_s^\mu$, the resulting particle has momentum
\begin{align}
	p_f^\mu &= p_n^\mu + p^\mu_{s} \sim (\lambda, 1, \lambda)
   \in \text{hard-collinear}\, .
\end{align}
Since this $p_f^\mu$ is off-shell relative to $p_n^\mu$ and $p_s^\mu$, such off-shell hard-collinear particles are integrated out in the construction of the \SCETII Lagrangian, leading to non-localities from factors of $1/(p_n^- p_s^+)$.  At leading power this leads to soft and collinear Wilson line interactions in \SCETII hard scattering operators and in the Glauber Lagrangian. Thus the main distinction between the two EFTs is due to the locality at the soft scale ${\cal O}(\lambda)$.  We illustrate all the modes in \SCETI and \SCETII in the lightcone coordinates plane in Fig. \ref{fig:lightconeplane}.

In recent years, there has been increased interest in understanding subleading power corrections for a range of collider physics observables.
In \SCETI$\!\!$, results at subleading power have been obtained at the level of the amplitude \cite{Larkoski:2014bxa,Moult:2019mog}, and at the cross section level for collider observables in the back-to-back limit
like event shapes \cite{Freedman:2013vya,Freedman:2014uta,Moult:2016fqy,Feige:2017zci,Ebert:2018lzn,Moult:2018jjd,Moult:2019mog,Moult:2019uhz}, Higgs production in gluon fusion \cite{Moult:2017rpl,Moult:2017jsg}, and Higgs production in quark anti-quark annihilation \cite{Chang:2017atu}.
These ingredients were used to obtain the first leading logarithmic resummation at subleading power for a collider observable (thrust in $H\to gg$)~\cite{Moult:2018jjd}. 
Endpoint factorization and resummation for the off-diagonal gluon-thrust contribution were subsequently developed in \cite{Beneke:2022obx}.
Studies of subleading power corrections for observables with more collinear directions have been carried out in \cite{Bhattacharya:2018vph,Boughezal:2019ggi} for Higgs + 1 jet, and for hard scattering operators for $N$-jet production in \cite{Beneke:2017ztn,Beneke:2018rbh}. The leading logarithmic resummation of large threshold logarithms at subleading power was also carried out in \cite{Beneke:2018gvs,Beneke:2019oqx,Beneke:2019mua,Bahjat-Abbas:2019fqa,Beneke:2020ibj}.

On the other hand, much less is known about the perturbative structure of subleading power corrections in \SCETII.
This is directly tied to the extra complications involved in analyzing power corrections in this more non-local field theory. As an example, subleading dynamic Lagrangian operators in \SCETI start already at 3-point, but in \SCETII only start at 4-point due to momentum conservation. We also note that at subleading power, it is not possible to separate Glauber contributions from non-Glauber contributions; the different types of subleading corrections that appear will be expanded on in Section \ref{sec:lagrangians}.

A first step towards understanding subleading power \SCETII for collider observables was taken in \cite{Ebert:2018gsn}, where the power corrections in $q_T^2 \ll Q^2$ for the $q_T$ spectra of color singlet production in $pp$ collisions were calculated (see also \citerefs{Buonocore:2019puv,Ebert:2020dfc,Buonocore:2021tke}).
In \cite{Ebert:2018gsn} these power corrections were obtained by using \SCETII power counting to directly expand full QCD matrix elements and phase space.
One of the goals of this paper is to formulate the corresponding \SCETII operators that can be used to carry out such collider physics calculations directly within SCET.

Another prior application of subleading \SCETII has been for subleading power factorization theorems for $B$ decays \cite{Lee:2004ja,Beneke:2004in,Hill:2004if,Bosch:2004cb,Beneke:2004rc,Paz:2009ut,Benzke:2010js}, where the size of the expansion parameter $\lambda^2 \sim \lqcd/m_B$ requires considering subleading power corrections for precision phenomenology.
Deriving these theorems involved the formulation of a variety of subleading power interactions in \SCETI, which were then matched onto a simple set of \SCETII operators.
Here, we determine the subleading power \SCETII Lagrangian interactions generated at tree level by hard-collinear, Glauber, and mixed exchanges. Earlier matching studies from \SCETI to \SCETII, such as \cite{Beneke:2003pa}, instead considered hard-scattering operators for specific processes, in that case heavy-to-light form factors.
In the hard-collinear sector, we recover the Lagrangian interaction previously encountered in color-suppressed $B$ decays \cite{Mantry:2003uz}.
Subleading power factorization involving soft and collinear modes at the same virtuality has also been used to study the light-quark contribution to Higgs amplitudes, see for example \cite{Liu:2019oav,Liu:2020wbn}.

Finally, a notable application of \SCETII at subleading power is the calculation of the 1-loop quark Regge trajectory which has been carried out in \cite{Moult:2017xpp}. Fermion exchange in forward scattering processes only starts at subleading power with respect to the ones involving gluon exchange \cite{Rothstein:2016bsq}, hence establishing the relevant subleading power \SCETII operators is crucial.
This was accomplished in \cite{Moult:2017xpp}, but the question of the completeness of the operator basis was postponed.
In \cite{Bhattacharya:2021zsg}, it was shown that this same operator basis receives no hard matching corrections at one loop.
In this paper, we extend the analysis of operators contributing to quark exchange forward scattering and find that the basis of subleading power operators is larger than the one used in \cite{Moult:2017xpp}.
At the same time, the new operators presented in this paper involve additional fields and therefore start at higher order in $\alpha_s$ than that considered in \cite{Moult:2017xpp}; hence they do not contribute to the calculation of the one-loop Regge trajectory.
Our analysis therefore confirms the correctness of the analysis in \cite{Moult:2017xpp} concerning the relevant set of operators.

There are many further \SCETII observables where this subleading power formalism can be applied: examples include recoil sensitive event-shape observables and energy-energy correlators (see for example \citerefs{Dokshitzer:1998kz,Becher:2012qc,Larkoski:2014uqa,Moult:2018jzp,Gao:2019ojf,Moult:2019vou,Monni:2025zyv,Chen:2025ffl,Duhr:2022yyp,Moos:2023yfa,Camarda:2023dqn,Jaarsma:2025tck}), jet-veto resummation (see for example \citerefs{Banfi:2012jm, Becher:2013xia, Stewart:2013faa}), double parton scattering (see for example \citerefs{Diehl:2011yj, Manohar:2012jr, Buffing:2017mqm}), processes involving massive electroweak gauge bosons or quarks (see for example \citerefs{Ciafaloni:1998xg, Fadin:1999bq, Kuhn:1999nn, Chiu:2007yn,Chiu:2009mg, Gritschacher:2013pha, Hoang:2015vua, Pietrulewicz:2017gxc}), small-$x$ physics beyond BFKL (see for example \citerefs{Catani:1990eg,Balitsky:1995ub,Kovchegov:1999yj,JalilianMarian:1996xn,JalilianMarian:1997gr,Iancu:2001ad,Stewart:2023lwz}), diffractive scattering \cite{Lee:2025fml}, and jet observables in a quark-gluon plasma \cite{Vaidya:2020cyi,Vaidya:2020lih}.

It has also recently been noted that in Glauber SCET for gravity, relevant for studying the super-Planckian regime, subleading Glauber operators will play a crucial role due to the superleading scaling of insertions of the leading power Glauber Lagrangian \cite{Rothstein:2024nlq}.

The paper is organized as follows.
In \sec{review} we review the SCET ingredients needed to construct subleading power operators.
In \sec{LagRPI0} we derive the subleading pure-collinear and pure-soft Lagrangians, together with the reparameterization type-0 completion of the leading power Glauber Lagrangian.
In \sec{lagrangians} we determine the additional subleading \SCETII Lagrangian operators generated by matching.
We conclude in \sec{conclusions} with an outlook on future directions. 
In \app{matching} we carry out the matching that yields the operators given in \sec{lagrangians}. In \app{boostargument} we provide boost invariance constraints on operators connecting different rapidity sectors, and finally in \app{rescattering} we use our \SCETII subleading Lagrangians to write down new subleading power rescattering Lagrangians in \SCETI.

\section{SCET ingredients}\label{sec:review}

In this section we provide definitions and ingredients that will be useful for our analysis of \SCETII operators. 
In Secs.~\ref{sec:review_buildingb}--\ref{sec:review_glauber} and \Sec{sec:powercounting} we set up notation and review \SCETII at leading power, including Glauber exchange operators.
In \Sec{sec:ops_def} we define operators that will be useful for our subleading power discussion, in particular for subleading power Glauber operators.
Finally, in \Secs{sec:rpidef}{sec:RPI0} we discuss SCET reparameterization invariance (RPI), 
including deriving transformation properties of SCET building blocks under type-0 RPI that are needed for our analysis.

\subsection{\SCETII structure}\label{sec:review_buildingb}

The SCET Lagrangian can be divided into terms related to the dynamics of soft and collinear interactions and terms associated with hard scattering operators which in general are process dependent. It may therefore be expanded as
\begin{align}
 {\cal L}_{\rm dyn}
	= \sum_k {\cal L}^{(k)} \,,
 \qquad
	{\cal L}_{\rm hard} = \sum_k 	{\cal L}_{\rm hard}^{(k)} 
 = \sum_k \sum_i C_i^{(k)} O_i^{(k)} 
\,, 
\end{align}
where $O_i^{(k)}$ is a hard scattering operator and $C_i^{(k)}$ is its corresponding Wilson coefficient. The superscript $(k)$ indicates terms that are suppressed by ${\cal O}(\lambda^k)$, and the subscript $i$ runs over various terms that enter at a given order. The values of $k$ for which there are non-zero contributions will depend on whether we consider \SCETI or \SCETII. In the case of \SCETII, one finds the first subleading contribution to be at ${\cal O}(\lambda^{1/2})$ so the Lagrangian expansions can be written as
\begin{align}\label{eq:SCETIIstructure}
  &{\cal L}^{\rm II}_{\rm dyn}
  = {\cal L}^{(0)}_{\rm II} + {\cal L}^{(1/2)}_{\rm II}
  + {\cal L}^{(1)}_{\rm II} + \ldots , \qquad {\cal L}^{\rm II}_{\rm hard} = {\cal L}^{{\rm II},(0)}_{\rm hard} + {\cal L}^{{\rm II},(1/2)}_{\rm hard} + \ldots \,,
\end{align}
whereas for \SCETI, subleading contributions start at ${\cal O}(\lambda)$ such that
\begin{align}
&{\cal L}^{\rm I}_{\rm dyn}
= {\cal L}^{(0)}_{\rm I} + {\cal L}^{(1)}_{\rm I}
+ {\cal L}^{(2)}_{\rm I} + \ldots , \qquad {\cal L}^{\rm I}_{\rm hard} 
= {\cal L}^{{\rm I},(0)}_{\rm hard} + {\cal L}^{{\rm I,(1)}}_{\rm hard} + \ldots \,.
\end{align}
We will from here on drop the subscript label on $\cL_{\text{dyn}}$ as we'll only be discussing the dynamic Lagrangian. Additionally, as we are concerned with determining the \SCETII subleading Lagrangian in this paper, we will also drop the label {\rm II}. When discussing \SCETI Lagrangians we will keep the {\rm I} label for clarity. 

As noted in the introduction, there are crucial differences between the dynamics of \SCETI and \SCETII which have direct implications for the structure of their Lagrangians. In \SCETI, the subleading Lagrangian insertions are corrections to the dynamics of a single collinear field like, for example, the correction coming from the emission of a non-eikonal soft particle from a collinear one. In \SCETII, however, soft emissions knock collinear particles off-shell. This implies that in \SCETII, we cannot have operators with $n$-collinear fields and only one soft particle. The operators either have two fields per rapidity region or they can involve 3 rapidity regions, in which case they need to have at least two fields per collinear direction to conserve the large ${\cal O}(\lambda^0)$ collinear momentum component, but the number of soft fields is unconstrained\footnote{The appropriate components of the soft momentum can be routed in the collinear fields, therefore if there are both $n$- and $\bn$-collinear fields, the soft momentum doesn't need to be fully conserved in the soft sector.}. From a practical point of view this implies that, apart from kinematic correction contributions to be discussed in \sec{LagRPI0}, \SCETII subleading Lagrangian insertions correct the dynamics of more than one particle at one time. Therefore these subleading Lagrangians can be seen as dynamical power corrections due to the re-scattering of the strongly interacting particles. 

Returning to the leading power \SCETII Lagrangian, we note that it can be split into three types of terms
\begin{align}\label{eq:IIatLP}
  {\cal L}^{(0)} &= \sum_n {\cal L}^{(0)}_n +  {\cal L}^{(0)}_s + {\cal L}^{(0)}_G \,.
\end{align}
Here ${\cal L}^{(0)}_n$ is the leading power $n$-collinear Lagrangian, and ${\cal L}^{(0)}_s$ is the leading power soft Lagrangian. Both of these are individually equivalent to full QCD and have no soft-collinear interactions. We describe $\cL_n^{(0)}$ and $\cL_s^{(0)}$ in detail in \sec{IIatLP}. The Lagrangian ${\cal L}^{(0)}_G$ contains Glauber exchange interactions which couple together soft and collinear fields, and it will be described in detail in \sec{review_glauber}.
It is interesting to note that only interactions mediated by ${\cal L}^{(0)}_G$ can result in factorization violation in SCET.
The subleading Lagrangians ${\cal L}_x^{(k)}$ with $k\ge 1/2$ do couple together soft and collinear fields, but they can only appear a finite number of times at a definite order in the power counting, and hence can still be factorized.
The same finiteness restriction allows all hard scattering operators to also be factorized.

There are several possible methods for constructing the operators appearing in the subleading power \SCETII Lagrangians, ${\cal L}_x^{(k)}$ for $k\ge 1/2$.
The direct approach is to construct these operators by starting with QCD diagrams and carrying out expansions to integrate out off-shell particles (including Glauber exchange potentials).
The resulting amplitudes can then be directly used to yield a corresponding set of SCET operators.
A second approach is to first match onto \SCETI at subleading power, factorize the results, and then match the resulting operators and time-ordered products onto \SCETII. 
Finally, a basis of subleading \SCETII operators can also be constructed based on power counting, momentum conservation, and symmetry constraints on the allowed operators. We note that such a bottom-up perspective is made more difficult in \SCETII by the increased degree of non-locality relative to \SCETI.
In this paper we use a combination of the first and third approaches. An example of the second approach applied to subleading power \SCETII operators can be found in \refcite{Chang:2026paper2}.

At subleading power $k \geq 1/2$, it's useful to decompose the \SCETII Lagrangian as
\begin{align}\label{eq:Lagdecomp}
	\cL^{(k)} = \sum_n \left(\cL_{ns}^{(k)} + \cL_{n}^{(k)}\right) + \sum_{n,\bn}\cL_{n\bn}^{(k)}  + \cL_{s}^{(k)} \,,
\end{align}
and the focus of this paper is to fully determine the constituent operators of these Lagrangians for $k=1/2$ and $k=1$. In this decomposition, $\cL^{(k)}_{ns}$ and $\cL^{(k)}_{n\bn}$ describe the 2 and 3 rapidity sector operators respectively, both of which are generated from integrating out off-shell modes which are hard-collinear or Glauber (see \sec{lagrangians}).\footnote{A subset of these terms can also be obtained by reparametrization invariance of type 0 applied to the leading power Glauber Lagrangian, see \sec{GlauberRPI}.} On the other hand, $\cL^{(k)}_{n}$ (see \sec{CollinearRPI}) and $\cL^{(k)}_s$ (see \sec{SoftRPI}) contain the purely $n$-collinear and purely soft operators respectively. These single rapidity sector Lagrangians are fully constrained by reparametrization invariance of type 0, a symmetry of SCET which we describe in \sec{RPI0}.

\subsection{\SCETII operator building blocks}

SCET operators can be formulated in terms of gauge invariant building blocks. Here we review these building blocks for \SCETII. For $n$-collinear fields, the gauge invariant quark and gluon building block fields are defined as
\begin{align} \label{eq:chiB}
\chi_{{n}}(x) &= \Bigl[W_{n}^\dagger(x)\, \xi_{n}(x) \Bigr]
\,,\qquad
\cB_{{n}\perp}^\mu(x)
= \frac{1}{g}\Bigl[ W_{n}^\dagger(x)\,i  D_{n\perp}^\mu W_{n}(x)\Bigr]
 \,,
\end{align}
where $D_{n}^\mu$ is the collinear covariant derivative defined by
\begin{align}
	iD_n^\mu = i\partial_{n}^\mu + gA_n^\mu \,, \quad i\partial_{n}^\mu = in \cdot \partial_{us} \frac{\bar n^\mu}{2} + \bar \cP \frac{n^\mu}{2} + \cP_\perp^\mu \,.
\end{align}
Here $\cP^\mu$ is the label momentum operator for which $\bar \cP = \bar  n \cdot \cP \sim \lambda^0$ extracts the large $\cO(\lambda^0)$ momenta, and $i n \cdot \partial_{us} \sim \cO({\lambda^2})$. One can then obtain the definition of collinear fields in another collinear direction $n_j$ by taking $n \to n_j$ in \eq{chiB}. Taking $n_j = \bn$ gives us the definition for $\bn$-collinear fields.
The collinear Wilson line is given by
\begin{align}\label{eq:collWilsonline}
W_n =\left[  \sum\limits_{\text{perms}} \exp \left(  -\frac{g}{\bar \cP } \bar n \cdot A_n(x)  \right) \right]\,.
\end{align}
Note that while the operators $\chi_n$ and $\cB^\mu_{n\perp}$ have Wilson lines that are non-local at the $\frac{1}{\nbar\cdot\cP} \sim \lambda^0$ scale, they are local at the scale of the dynamics of the EFT, both at $\lambda$ and $\lambda^2$.
The soft operators can also be built out of gauge invariant soft building blocks. The definitions of the soft building blocks are
\begin{align} \label{eq:gauge_soft}
	\cB^{\mu}_{s(n)\perp}=\frac{1}{g} [S_n^\dagger i D^\mu_{s\perp} S_n]\,, 
  \quad \cB_{s(n)0} = \bn \cdot \cB_{s(n)} = \frac{1}{g} [S_n^\dagger i \bn \cdot D_{s} S_n] \,,
\end{align}
where the soft covariant derivative $D_s^\mu$ is defined in terms of the soft derivative operator $\partial_s^\mu$ which extracts $\cO({\lambda})$ momenta as
\begin{align}
	iD_s^\mu = i\partial_s^\mu + gA_s^\mu \,,  \quad i\partial_s^\mu = in \cdot \partial_s \frac{\bn^\mu}{2} + i\bn \cdot \partial_s \frac{n^\mu}{2} + \cP_\perp^\mu \,.
\end{align}
We note that there is no distinction between $\cP_\perp$ and $i\partial_{s\perp}$ as the transverse momentum of the soft and collinear fields have the same $\cO({\lambda})$ scaling. 
$S_n$ is the soft Wilson line in the fundamental representation given by
\begin{align}\label{eq:softWilsonline}
	S_n =\left[  \sum\limits_{\text{perms}} \exp \left(  -\frac{g}{i n\cdot \partial_s } n \cdot A_s(x)  \right) \right]\,,
\end{align}
which is related to the soft Wilson line in the adjoint representation $\mathcal{S}_n^{AB}$ through the relation $S_n^\dagger T^A S_n = \mathcal{S}_n^{AB} T^B$. Note that while the non-locality of the collinear Wilson line is at the hard scale $\sim \lambda^0$, the soft Wilson lines are non-local at the soft scale $in\cdot \partial_s \sim \lambda$. A definite prescription should be adopted for the coordinate space Wilson lines $W_n(x)$ and $S_n(x)$ which extend along their light-cones to the point $x$ starting at either $\pm \infty$. This gives rise to $\pm i0$ terms in eikonal denominators in momentum space, e.g. $(n\cdot k\pm i0)$.
Either direction choice yields the same results for collinear and soft contributions due to the presence of subtractions from the Glauber region~\cite{Rothstein:2016bsq}.
Both the soft and the collinear Wilson lines scale as $\lambda^0$ and are equal to the identity operator at lowest order in $g$. We note that the building block $\bn \cdot \cB_{s(n)}$ can be eliminated using the equation of motion at the expense of introducing non-local operators $1/in \cdot \partial_s$, 
\begin{align} \label{eomg}
  in\cdot\partial_s\, g \bn\mcdot {\mathcal B}_{s(n)}  
&=
    2 {\mathcal P}^\perp_\nu  g {\mathcal B}^\nu_{s(n)\perp}
   +  \frac{2}{in\cdot\partial_s} \big[ (g{\mathcal B}_{s(n)\perp}^\nu), 
         in\cdot\partial_s (g {\mathcal B}^\perp_{s(n)\nu}) \big]
 \nn\\
 &\quad -\frac{2}{in\cdot\partial_s}\, g^2  T^A \sum_{f}  {\bar\psi}_{s(n)}^f\: T^A \slashed{n} 
     \psi_{s(n)}^f
     \,.
\end{align}
This is analogous to how $gn \cdot \cB_n = [W_n^\dagger i n \cdot D_n W_n]$ is eliminated via the equation of motion while introducing $1/\bnP$. 
 We can therefore use $\cB^{\mu}_{s(n)\perp}$ as the only soft gluon building block in subleading power operators, though it is sometimes still useful to use $\bn \cdot \cB_{s(n)}$ as a shorthand for the object obtained by this replacement. 

Analogously to the gauge invariant $n$-collinear quark field, $\chi_n$ of \eq{chiB}, it is convenient to define a gauge invariant soft quark $\psi_{s(n)}$ via the use of the soft Wilson line \eq{softWilsonline},
\be\label{eq:softquark}
	\psi_{s(n)}(x) = \Bigl[S_{n}^\dagger(x)\, q_s(x) \Bigr]\,,
\ee
where $q_s(x)$ is a full QCD quark field with soft scaling.

We will also use fields that transform as adjoint matrices in the color space, which we denote with a tilde as:
\begin{align}\label{eq:color_matrices}
\widetilde{\cB}^{\mu AB}_{n\perp}=-if^{ABC}\cB_{n\perp}^{\mu C}, \qquad \widetilde{\cB}^{\mu AB}_{s(n)\perp}=-if^{ABC}\cB_{s(n)\perp}^{\mu C}, \qquad \widetilde{G}_s^{\mu\nu AB}=-if^{ABC}G_s^{\mu\nu C}
  \,,
\end{align}
where $G^{\mu \nu}_s = \frac{i}{g} [D^\mu_s, D^\nu_s]$ is the soft field strength tensor. 

The building blocks defined in this section all have homogeneous scaling in the EFT power counting parameter $\lambda$.
These powers are determined by setting the scaling of the SCET quark and gluon fields to ensure that the leading power action of the EFT scales as $\lambda^0$.
This power counting in general differs from the operators' mass dimension.
The power counting of the building blocks that we are going to use in this paper is summarized in \Tab{tab:Powercounting} and together with the information of \sec{powercounting} will determine the power counting of any subleading power operator or Lagrangian.
\begin{table}
\begin{center}
\begin{tabular}{| l | c | c | c |c | c | c | c | c | c | c | }
  \hline
  Operator & $\cB_{n_i\perp}^\mu$ & $\chi_{n_i}$& $ \bar{\cP}$ & $\cP_\perp^\mu$&$\psi_{s(n_i)}$&$\cB_{s(n_i)\perp}^{\mu}$& $i\partial^\mu_s$ \\[2mm]
  Power counting & $\lambda$ &  $\lambda$& $\lambda^0$ & $\lambda$& $\lambda^{3/2}$& $\lambda$& $\lambda$ \\
  \hline
\end{tabular}
\end{center}
\caption{Power counting for building block operators in SCET}\label{tab:Powercounting}
\end{table}

\subsection{\SCETII at leading power}\label{sec:IIatLP}

In this section we describe in detail the leading power collinear and soft \SCETII Lagrangians $\cL_n^{(0)}$ and $\cL_s^{(0)}$ as they appeared in \eq{IIatLP}. We delay a discussion of the Glauber Lagrangian $\cL_G^{(0)}$ to \sec{review_glauber}.
The leading power \SCETII collinear Lagrangian is equivalent to the BPS redefined \SCETI leading power collinear Lagrangian~\cite{Bauer:2001yt} and may be decomposed as
\begin{align}\label{eq:L0nexpansion}
	\cL^{(0)}_n = \cL^{(0)}_{\chi_n} + \cL_{A_n}^{(0)} + \cL_{\zeta_n}^{(0)} + \cL^{(0)}_{c_n} \,,
\end{align}
where \cite{Bauer:2000ew, Bauer:2000yr, Bauer:2001ct, Bauer:2001yt}
\begin{align}\label{eq:SCETIILP}
	&\cL^{(0)}_{\chi_n} = \bar \chi_n \big(i n \cdot \mathcal{D}_n + i \Sl{\mathcal{D}}_{n\perp} \frac{1}{\bar \cP} i\Sl{\mathcal{D}}_{n\perp} \big) \frac{\Sl{\bar n}}{2} \chi_n \,, &&\cL^{(0)}_{A_n} = \frac{1}{2g^2} {\rm Tr}\{ ([i\mathcal{D}_n^\mu, i\mathcal{D}_n^\nu])^2\} \,, \\
	&\cL_{\zeta_n}^{(0)} = \zeta_n {\rm Tr} \{([i\partial^\mu_{n}, A_{n\mu}])^2\} \,, &&\cL_{c_n}^{(0)} = 2{\rm Tr} \{\bar c_n [i\partial_{n\mu},[iD^\mu_n, c_n]]\} \,,
\end{align}
in which $\zeta_n$ is the collinear gauge fixing parameter, $c_n$ is the collinear ghost field, and we have introduced the gauge invariant collinear covariant derivative $i\mathcal{D}_n^\mu = W_n^\dagger iD_n^\mu W_n$ which has components
\begin{align}
	i \bar n \cdot \mathcal{D}_n = \bar \cP, \quad i n \cdot \mathcal{D}_n = i n \cdot \partial_{us} + gn \cdot \cB_n, \quad i\mathcal{D}_{n\perp}^\mu = \cP_{\perp}^\mu + g\cB_{n\perp}^\mu \,.
\end{align}
The leading power soft Lagrangian is simply the QCD Lagrangian and may be written in the form of \eq{L0nexpansion} as
\begin{align}\label{eq:L0sexpansion}
	\cL^{(0)}_s = \cL^{(0)}_{\psi_s} + \cL_{A_s}^{(0)} + \cL_{\zeta_s}^{(0)} + \cL^{(0)}_{c_s} \,,
\end{align}
where
\begin{align}
	&\cL^{(0)}_{\psi_s} = \bar q_s i \Sl{D}_{s} q_{s} \,,  &&\cL^{(0)}_{A_s} =  - \frac{1}{2} {\rm Tr} \{G^{\mu \nu}_s G_{\mu \nu}^s\} \,, \\ &\cL^{(0)}_{\zeta_s} = \zeta_s {\rm Tr} \{(i\partial^s_\mu A^\mu_s)^2 \}\,, && \cL^{(0)}_{c_s} = 2 {\rm Tr} \{\bar c_s i\partial^s_\mu iD^\mu_s c_s \} \,,
\end{align}
in which $c_s$ is the soft ghost field and $\zeta_s$ is the soft gauge fixing parameter. It is convenient to rewrite the soft quark Lagrangian $\cL_{\psi_s}^{(0)}$  in terms of gauge invariant building blocks. To do this, we define the gauge invariant soft covariant derivative
\begin{align}
	i\mathcal{D}_{s(n)}^\mu = S_n^\dagger iD_s^\mu S_n = i\partial^\mu_s + g \cB_{s(n)}^\mu \,,
\end{align}
where $n$ has been used as the reference direction. One could similarly define  $\mathcal{D}^\mu_{s(\bar n)}$ by replacing $S_n$ with $S_{\bar n}$. The components of  $\mathcal{D}^\mu_{s(n)}$ and  $\mathcal{D}^\mu_{s(\bar n)}$ are
\begin{align}
	&i n \cdot \mathcal{D}_{s(n)} = i n \cdot \partial_s, \quad i \bar n \cdot \mathcal{D}_{s(n)} = i \bar n \cdot \partial_s + g \bar n \cdot \cB_{s(n)}, \quad \mathcal{D}_{s(n)\perp}^\mu = \cP_\perp^\mu + g \cB_{s(n)\perp}^\mu \,, \nn \\ & i \bn \cdot \mathcal{D}_{s(\bn)} = i \bn \cdot \partial_s, \quad i n \cdot \mathcal{D}_{s(\bn)} = i n \cdot \partial_s + g n \cdot \cB_{s(\bn)}, \quad \mathcal{D}_{s(\bn)\perp}^\mu = \cP_\perp^\mu + g \cB_{s(\bn)\perp}^\mu \,.
\end{align}
The choice of reference directions that yields the simplest parametrization of $\cL_{\psi_s}^{(0)}$ is
\begin{align}\label{eq:psisLP}
	 \cL_{\psi_s}^{(0)} =\bar \psi_{s(n)} i n \cdot \partial_s \frac{\Sl{\bar n}}{2} \psi_{s(n)} + \bar \psi_{s(\bn)} i \bn \cdot \partial_s \frac{\Sl{n}}{2} \psi_{s(\bn)} + \bar \psi_{s(n)} (\Sl{\cP}_\perp + g \Sl{\cB}_{s(n)\perp}) \psi_{s(n)}\,,
\end{align}
where either $n$ or $\bn$ could have been chosen for the perpendicular component. By choosing reference directions in this manner, only the building block $\cB_{s(n)\perp}^\mu$ appears. This form will be helpful for writing down the RPI-0 completion of $\cL_{\psi_s}^{(0)}$ as we will do in \sec{SoftRPI}. 

\subsection{Glauber Lagrangians}\label{sec:review_glauber}

An important piece of the SCET Lagrangian is the set of Glauber operators that mediate forward scattering in ${\cal L}_G^{(0)}$.
As some of the subleading Lagrangians that will appear in this work contribute to corrections to forward scattering processes, here we review explicitly what is already known for this category of operators in the SCET literature, both at leading \cite{Rothstein:2016bsq} and subleading power \cite{Moult:2017xpp}.

Forward scattering processes can be seen as being mediated by Glauber exchanges, a set of off-shell modes with momenta $p^\mu\sim (\lambda^a,\lambda^b,\lambda)$ where $a+b>2$, that are integrated out from the EFT and give rise to non-local potentials of the form $1/\cP_\perp^2$ .

\begin{table}[]
\hspace{4cm}
\begin{tabular}{c|ccc @{\quad} c}  %
\cline{1-4}
\textbf{Mode} & $n \cdot p$ & $\bar{n} \cdot p$ & $p_\perp$ & \\ 
\cline{1-4}
$n$-collinear      
  & $Q\lambda^2$ & $Q$             & $Q\lambda$ 
  & \multirow{3}{*}{$\left.\begin{array}{c} \\[0.8em] \\[0.8em] 
   \end{array}\right\}$ On-shell modes} \\

$\bn$-collinear   
  & $Q$          & $Q\lambda^2$   & $Q\lambda$  
  & \\

Soft              
  & $Q\lambda$   & $Q\lambda$     & $Q\lambda$  
  & \\

\cline{1-4}
Hard              
  & $Q$          & $Q$            & $Q$         
  & \multirow{6}{*}{$\left.\begin{array}{c} \\[1.2em] \\[1.2em] \\[1.2em]  \end{array}\right\}$ Off-shell modes} \\

$n$-$s$ hard-collinear   
  & $Q\lambda$   & $Q$            & $Q\lambda$  
  & \\

$\bn$-$s$ hard-collinear  
  & $Q$          & $Q\lambda$     & $Q\lambda$  
  & \\

$n$-$\bn$ Glauber       
  & $Q\lambda^2$ & $Q\lambda^2$   & $Q\lambda$  
  & \\

$n$-$s$ Glauber          
  & $Q\lambda^2$ & $Q\lambda$     & $Q\lambda$  
  & \\

$\bn$-$s$ Glauber        
  & $Q\lambda$   & $Q\lambda^2$   & $Q\lambda$  
  & \\

\cline{1-4}
\end{tabular}
\caption{Momentum scaling of on-shell and off-shell modes in \SCETII.}
\label{tab:scaling}
\end{table}

The Glauber Lagrangian has been demonstrated~\cite{Rothstein:2016bsq} to yield gluon reggeization and the BFKL equation \cite{Kuraev:1977fs,Balitsky:1978ic,Lipatov:1985uk} via rapidity renormalization group (RRG) \cite{Chiu:2011qc,Chiu:2012ir} techniques.
At subleading power, forward scattering operators allow for new types of contributions with different quantum numbers, namely the exchange of a Glauber quark.
These operators were derived in~\cite{Moult:2017xpp}, where it was shown how they allow the derivation of the quark reggeization and BFKL equation. 
These subleading operators are just one part of the subleading \SCETII Lagrangians we aim to discuss here.
Among the operators we derive in this paper there are also subleading corrections to the leading power Glauber gluon Lagrangians and mixed contributions from the Glauber quark Lagrangians.

The leading power \SCETII Lagrangian mediating forward scattering processes reads~\cite{Rothstein:2016bsq}
\begin{align}\label{eq:Glauber_Lagrangian_old}
\cL_G^{(0)}
&= e^{-ix\cdot \cP} \sum\limits_{n,\bar n} \sum\limits_{i,j=q,g}   \cO_{n}^{iB} \frac{1}{\cP_\perp^2} \cO_s^{BC}   \frac{1}{\cP_\perp^2} \cO_{\bar n}^{jC}   + e^{-ix\cdot \cP} \sum\limits_{n} \sum\limits_{i,j=q,g} \cO_{n}^{iB}   \frac{1}{\cP_\perp^2} \cO_s^{j_n B}\,,
\end{align}
where we can see the presence of the $1/\cP_\perp^2$ Glauber potentials that mediate the interaction.
\Eq{eq:Glauber_Lagrangian_old} is organized in two classes of contributions. The first term includes the interaction of $n$ and $\bar n$ collinear particles in a forward scattering, while the second contains the operators mediating the forward scattering of collinear particles with soft particles. As explained in~\cite{Rothstein:2016bsq}, since no physics is integrated out at the hard scale, this Lagrangian is not corrected by matching corrections from loops that start at higher orders in $\alpha_s$.
The $n$-collinear operators are
\begin{align}\label{eq:OnLP_old}
\cO_{n}^{qB} =\bar \chi_n T^B \frac{\Sl{\bar n}}{2} \chi_n \,, \qquad \cO_{n}^{gB} =\frac{i}{2} f^{BCD} \cB^C_{n\perp \nu} \frac{\bar n}{2} \sdt (\cP+\cP^\dagger ) \cB^{D\nu}_{n\perp}\,,\end{align}
where the $\bar n$-collinear operators can be obtained by $n\leftrightarrow \bar n$. On the other hand the soft radiation entering the forward scattering process is described by the operators
\begin{align}\label{eq:iain_ira_soft_old}
\cO_s^{BC}&=8\pi \alpha_s \bigg \{   \cP^\mu_\perp \mathcal{S}_n^T \cS_{\bar n} \cP_{\perp \mu} -\cP^\perp_\mu g\tilde \cB_{s\perp}^{(n)\mu} \cS_n^T \cS_{\bar n} - \cS_n^T \cS_{\bar n} g \tilde \cB_{s\perp}^{(\bar n)\mu} \cP^\perp _\mu -g \tilde\cB_{s\perp}^{(n)\mu} \cS_n^T \cS_{\bar n} g\tilde\cB_{s\perp \mu}^{(\bar n)} \,  \nn \\
&\qquad  -\frac{n_\mu \bar n_\nu}{2}   \cS_n^T ig\tilde G^{\mu \nu}_s \cS_{\bar n}    \bigg \} ^{BC}    \,, \nn \\
\cO_{s}^{q_nB}&=8\pi\alpha_s\left\{\bar\psi_s^{(n)}T^B\frac{\Sl{n}}{2}\psi_s^{(n)}\right\}\,, \nn \\
\cO_{s}^{g_n B}&=8\pi \alpha_s\left \{   \frac{i}{2} f^{BCD} \cB^{(n)C}_{s\perp \nu} 
\frac12 \Big(in\cdot\partial_s + (i n\cdot \partial_s)^\dagger \Big)
\cB_{s\perp}^{(n)D\nu} \right\}\,.
\end{align}
In \Eq{eq:Glauber_Lagrangian_old}, the soft operator $\cO_s^{BC}$ sits between the operators of two collinear sectors. For this reason it is called the \emph{mid-rapidity} soft operator, to distinguish it from the single indexed one $\cO_s^{q_n B}$, which appears in combination with operators of only one sector.
The mid-rapidity soft operator $\cO_s^{BC}$ includes Feynman rules for any number of soft gluon emissions, which can be systematically determined order by order in $g$ by expanding both the soft gauge invariant gluon fields and the soft Wilson lines. At the first non-trivial order, corresponding to no soft emissions, it reduces to $8\pi \alpha_s \cP_\perp^2 \delta^{BC}$ which cancels one of the $1/\cP_\perp^2$ potentials in \Eq{eq:Glauber_Lagrangian_old}. Therefore it reproduces the expected single $1/\cP_\perp^2$ arising from the direct calculation of tree level forward scattering between two collinear partons. At one emission the soft gluon Feynman rule is exactly that of the Lipatov vertex, first derived in~\cite{Kuraev:1976ge}.

At subleading power, forward scattering processes can also be mediated by a Glauber quark. In SCET, Glauber quarks are off-shell modes that are integrated out and they give rise to non-local operators involving $1/{\Sl{\cP}_\perp}$ potentials which reflect the fermionic nature of the particle that has been integrated out. The subleading Lagrangian that describes Glauber quark exchange reads \cite{Moult:2017xpp}
\begin{align}\label{eq:Glauber_Lagrangian_cquark}
	\cL_{qG} &= \cL_{qG}^{(1/2)} + \cL_{qG}^{(1)} \,,
\end{align}
where the constituent Lagrangians are
\begin{align}
	\cL_{qG}^{(1/2)} = e^{-ix\cdot \cP} \left[\sum\limits_{n}\left(\bar{\cO}_n \frac{1}{\Sl{\cP}_\perp}  \cO_{s(n)}  + \bar{\cO}_{s(n)} \frac{1}{\Sl{\cP}_\perp} \cO_n \right) \right] \,,
\end{align}
and 
\begin{align}
	\cL_{qG}^{(1)} = e^{-ix\cdot \cP} \left[ \sum\limits_{n,\bar n} \bar{\cO}_{\bar n} \frac{1}{\Sl{\cP}_\perp}  \cO^{\bn n}_s   \frac{1}{\Sl{\cP}_\perp} \cO_{n} \right]\,,
\end{align}
where the operators are
\begin{align}\label{eq:collinearqgn_def}
\cO_{\bar n}&=\Sl{\cB}_{\bar n \perp} \chi_{\bar n}\,, \qquad\qquad\quad \cO_{n}=\Sl{\cB}_{n\perp} \chi_n\,,\\
\cO_{s(n)}&=-4\pi \alpha_s \Sl{\cB}_{s\perp}^{(n)} \psi^{(n)}_s\,, \qquad \bar{\cO}_{s(n)}=-4\pi \alpha_s \bar \psi^{(n)}_s \Sl{\cB}_{s\perp}^{(n)} \,, \nn\\
\cO^{\bn n}_s &=-4\pi \alpha_s \left[ S_{\bn}^\dagger S_{n} \Sl{\cP}_\perp -  g\Sl{\cB}^{(\bn)}_{s\perp} S_{\bn}^\dagger S_n \right] \,.
\nn
\end{align}
Note that the identity
\begin{align}
	\cP^\mu_\perp S_\bn^\dagger S_{n} - S_\bn^\dagger S_{n} g \cB_{s\perp}^{(n) \mu} =S_\bn^\dagger S_{n} \cP^\mu_\perp -g\cB_{s\perp}^{(\bn) \mu} S_\bn^\dagger S_{n} \,,
\end{align}
can be used to write the soft operator in the more symmetric, albeit less compact, form
\begin{equation}\label{eq:soft_operator_quark}
	\cO_s^{\bn n} = -2\pi \alpha_s \left[ S_{\bn}^\dagger S_{n} \Sl{\cP}_\perp + \Sl{\cP}_\perp S_{\bn}^\dagger S_{n} - S_{\bn}^\dagger S_{n} g\Sl{\cB}^{(n)}_{s\perp} - g\Sl{\cB}^{(\bn)}_{s\perp} S_{\bn}^\dagger S_{n} \right]\,.
\end{equation}
Analogously to the case of the Glauber gluon, using the Lagrangian in \eq{Glauber_Lagrangian_cquark} the LL quark Regge trajectory and BFKL can be derived using RRG techniques.

\subsection{Operator building blocks beyond leading power}\label{sec:ops_def} 
At subleading power it's convenient to work with slightly modified operator building blocks which we introduce in this section. In particular, it's more natural to use operators with free Lorentz indices unlike the operators introduced in \eqs{OnLP_old}{iain_ira_soft_old}, and we introduce the following new $n$-collinear operators:
\begin{align}\label{eq:OnLP}
\cO_{n\mu}^{qB} = n_\mu\bar \chi_n T^B \frac{\Sl{\bar n}}{2} \chi_n= n_\mu\cO_n^{qB} \,, \quad \cO_{n\mu}^{gB} = n_\mu\frac{i}{2} f^{BCD} \cB^C_{n\perp \nu} \frac{\bar n}{2} \sdt (\cP+\cP^\dagger ) \cB^{D\nu}_{n\perp}= n_\mu\cO_{n}^{gB}\,,
\end{align}
where $\cO_n^{qB}$ and $\cO_n^{gB}$ are the original operators in \eq{OnLP_old}, and the $\bar n$-collinear operators can be obtained by $n\leftrightarrow \bar n$. 
As we will see below, the following new soft operators appear at subleading power
\begin{align}\label{eq:iain_ira_soft}
\cO_{s\mu\nu}^{BC}&=\frac{g_{\mu\nu}}{2}\cO_{s}^{BC}   \,,  \nn \\
\cO_{s\mu}^{q_nB}&=4\pi\alpha_s\left\{\bar\psi_s^{(n)}T^B\gamma_\mu\psi_s^{(n)}
  \right\}\, 
\nn \\
&=4\pi\alpha_s\bn_\mu\left\{\bar\psi_s^{(n)}T^B\frac{\Sl{n}}{2}\psi_s^{(n)}\right\}+4\pi\alpha_s\left\{\bar\psi_s^{(n)}T^B\gamma_{\perp\mu}\psi_s^{(n)}\right\}+n_\mu(...)\, \nn \\
&=\cO_s^{q_nB}\frac{\bn_\mu}{2}+\cO_{s\perp\mu}^{q_nB}+n_\mu(...)\,, \nn\\
\cO_{s\mu}^{g_n B}&=4\pi \alpha_s if^{BCD}\left\{\frac{1}{2}\left[\cB^{(n)C\nu}_{s\perp}(\cP_\mu+\cP_\mu^{\dagger})\cB^{(n)D}_{s\perp\nu}\right]-2\left[\cB^{(n)C}_{s\mu}(\cP^\dagger_\perp-\cP_\perp)\cdot\cB^{(n)D}_{s\perp}\right]\right\} \, 
\nn \\
&=4\pi \alpha_s\bn_\mu\left \{   \frac{i}{2} f^{BCD} \cB^{(n)C}_{s\perp \nu} 
\frac12 \Big(in\cdot\partial_s+(i n\cdot\partial_s)^\dagger \Big)
\cB_{s\perp}^{(n)D\nu} \right\}\, 
\nn \\
&\quad+4\pi \alpha_s if^{BCD}\left\{\frac{1}{2}\left[\cB^{(n)C\nu}_{s\perp}(\cP_{\mu\perp}+\cP_{\mu\perp}^{\dagger})\cB^{(n)D}_{s\perp\nu}\right]-2\left[\cB^{(n)C}_{s\perp\mu}(\cP^\dagger_\perp-\cP_\perp)\cdot\cB^{(n)D}_{s\perp}\right]\right\}+n_\mu(...)\, 
\nn \\
&=\cO_s^{g_nB}\frac{\bn_\mu}{2}+\cO^{g_nB}_{s\perp\mu}+n_\mu(...)
\,,
\end{align}
where $\cO_s^{BC}$, $\cO_s^{q_nB}$ and $\cO_s^{g_nB}$ are the original operators in \eq{iain_ira_soft_old}. Also, the $n_\mu(\dots)$ terms are not important here, since later we will see that in the subleading Lagrangian $\cO_{s\mu}^{q_nB}$ and $\cO_{s\mu}^{g_nB}$ only contract with either $n^\mu$ or $\gamma_\perp^\mu$. Finally, one should notice that using the new operators with Lorentz indices, $\cL_G^{(0)}$ can be written as
\begin{align}\label{eq:Glauber_Lagrangian}
\cL_G^{(0)}
&= e^{-ix\cdot \cP} \sum\limits_{n,\bar n} \sum\limits_{i,j=q,g}   \cO_{n}^{iB\mu} \frac{1}{\cP_\perp^2} \cO_{s\mu\nu}^{BC}   \frac{1}{\cP_\perp^2} \cO_{\bar n}^{jC\nu}   + e^{-ix\cdot \cP} \sum\limits_{n} \sum\limits_{i,j=q,g} \cO_{n\mu}^{iB}   \frac{1}{\cP_\perp^2} \cO_s^{j_n B\mu}\,.
\end{align}

\subsection{Power counting formula}\label{sec:powercounting}

An important ingredient in discussing subleading power contributions is the SCET power counting theorem, which we review here.
In~\cite{Rothstein:2016bsq} a power counting formula valid for both \SCETI and \SCETII has been worked out. Given a graph in SCET that has:
\begin{itemize}
  	\item $V_k^S$ vertices from operators with only soft fields and scaling $\sim \lambda^k$,
  	\item $V_k^n$ vertices from operators involving only $n$-collinear fields and scaling $\sim \lambda^k$,
  	\item $V_k^\bn$ vertices  from operators with only $\bn$-collinear fields and scaling $\sim \lambda^k$,
  	\item $V_k^{n\bn}$ vertices from operators with both $n$ and $\bn$-collinear fields (and possibly soft fields) which are $\sim \lambda^k$,
  	\item $V_k^{nS}$ vertices from operators that have both $n$-collinear and soft fields but do not have $\bn$ fields which are $\sim \lambda^k$,
  	\item $V_k^{\bn S}$ vertices from operators with both $\bn$-collinear and soft fields but not $n$ fields which are $\sim \lambda^k$,
  	\item $V_k^{us}$ vertices from operators that have only ultrasoft fields and scaling $\sim \lambda^k$
	\item $N^{\bn S}$ number of disconnected subgraphs that appear if we erase all $n$-collinear propagators,
	\item $N^{n S}$ number of disconnected subgraphs that appear if we erase all $\bn$-collinear propagators,
	\item $N^{n }$ number of disconnected subgraphs that appear if we erase all propagators except $n$-collinear ones.
	\item $N^{\bn}$ number of disconnected subgraphs that appear if we erase all propagators except $\bn$-collinear ones.
\end{itemize}
then this graph scales as $\lambda^\delta$ where
\begin{align} \label{eq:delta1}
   \delta
 & = 6 - N^n - N^\bn - N^{nS} - N^{\bn S} + 2 u
   \\
  & +
 \sum_k \Big[
    (k-8) V_k^{us} +  (k- 4) \big( V_k^n + V_k^\bn + V_k^S \big)
       + (k-3)\big(  V_k^{nS} + V_k^{\bn S} \big)
       + (k- 2) V_k^{n\bn}  \Big]
     \,. \nn
\end{align}
Here $u=1$ for purely ultrasoft graphs and $u=0$ otherwise.
Note that the label $k$ in $V_k^i$ indicates the overall scaling of the operator inserted\footnote{For example if in a graph there are 2 vertices involving leading power collinear operators and one insertion of a purely collinear operator suppressed by $m$ powers with respect to the leading power operator, then that graph would have $V_4^n = 2$ and $V_{4+m}^n=1$.}, and that in the counting procedure to determine $N^{i}$, a vertex is erased only if all types of fields that appear in it are erased.
If we define $ \delta^\text{conn} \equiv 6 -N^n - N^\bn - N^{nS} - N^{\bn S} $, then it can be noted that in (most) cases this topological factor can be ignored, since one is only interested in determining subleading corrections to an amplitude that has the same connectedness at leading and subleading power. In this paper we focus on operators arising from tree level matching, which involve 
mixtures of soft, $n$-collinear, and $\nbar$-collinear fields, captured by 
$V_k^{nS}$, $V_k^{\bn S}$, and $V_k^{n\bn}$ (where the latter can contain all three types of fields). 
An important consequence of \eq{delta1} is that the power counting for these mixed operators is obtained by subtracting either $3$ (for $ns$ and $\bn s$) or $2$ (for $n \bn$ and $n \bn s$) from the scaling determined by the operators' field ingredients. 

\subsection{Reparametrization invariance of Type I-III}\label{sec:rpidef}
Reparametrization invariance (RPI) \cite{Manohar:2002fd} encodes the residual Lorentz invariance of operators in SCET. In this section we discuss RPI for both \SCETI and \SCETII treating collinear, soft and usoft momenta simultaneously.
There are four types of RPI transformations:
\begin{itemize}
\item RPI-0 encodes the freedom in how one splits large and small momenta in the same component direction. Since it is an important part of our analysis we provide a dedicated discussion of this symmetry in the next section.
\item RPI-I and RPI-II encode the freedom of shifting the light cone directions in their own perpendicular directions without affecting the leading power kinematics and dynamics.
RPI-I and RPI-II transformations can be used to derive constraints on Lagrangians at different orders in the power counting \cite{Manohar:2002fd,Marcantonini:2008qn}, and we refer to \Tab{tab:RPI} for their definition.
In this work we will not make use of RPI-I and RPI-II invariance, but it would be interesting to see if one can use them to relate to all orders some of the coefficients that we will derive in this paper at tree level.
\item RPI-III encodes the freedom of simultaneously multiplying the $n^\mu$ by a factor $e^{\alpha}$ and $\bn^\mu$ by its inverse $e^{-\alpha}$. In the case of a single collinear sector, an RPI-III transformation can be seen as a boost. This transformation implies that in each operator/Lagrangian that is invariant under RPI-III, each $n^\mu$ operator must either come in product with a $\bn^\nu$ operator or in a ratio over another $n^\mu$ operator. The same applies for $\bn^\mu$ operators.
We will use RPI-III extensively throughout our analysis.
\end{itemize}
Note that the RPI transformations can be performed \emph{independently} for the basis vectors introduced for each collinear sector.

\begin{table}
\centering
	\begin{tabular}{lc|lc|l}
		\scshape{~~~~~~\bf{RPI-I}}&&\scshape{~~~~~\bf{RPI-II}}&&\scshape{~~\bf{RPI-III}}\\
		\hline
		$n^\mu \to n^\mu + \underbrace{\Delta_\perp^\mu}_{\cO(\lambda)}$ && $n^\mu \to n^\mu$ && $n^\mu \to e^\alpha n^\mu$ \\
		$\bn^\mu \to \bn^\mu$ && $\bn^\mu \to \bn^\mu + \underbrace{\epsilon_\perp^\mu}_{\cO(1)}$ && $\bn^\mu \to e^{-\alpha} \bn^\mu $\\
	\end{tabular}
	\caption{Definition of RPI-I, II and III transformations}
	\label{tab:RPI}
\end{table}

\subsection{Reparametrization invariance of Type 0}\label{sec:RPI0}

We describe RPI-0 in \SCETI and \SCETII with careful attention given to the role of gauge transformations. We emphasize the difference between doing RPI $\to$ BPS and BPS $\to$ RPI, and the impact this has on how to correctly implement RPI-0 in \SCETII. 
(For those unfamiliar with BPS field redefinitions, see \cite{Bauer:2001yt}.)

We begin with reviewing RPI-0 without introducing any gauge fields in a manner suitable for use in both \SCETI and \SCETII. RPI-0 describes the freedom of the multipole expansion of a momentum in terms that are ${\cal O}(\lambda^{0,1,2})$, often referred to as label $p_\ell^\mu$, soft $p_s^\mu$, and residual $p_r^\mu$ components. Therefore if we decompose a four-momentum $p^\mu$ as
\be
	p^\mu = p^\mu_\ell + p^\mu_s + p^\mu_r = \frac{n^\mu}{2} \nbar \cdot (p_\ell + p_s + p_r) + \frac{\nbar^\mu}{2} (n \cdot p_s + n \cdot p_r) + (p_{\perp}^\mu + p_{r \perp}^\mu)\,,
\ee
	then RPI-0 transformations can be used to shift by $\nbar\cdot k_s$ to send
\be
	\nbar \cdot p_\ell \to \nbar \cdot (p_\ell - k_s) \,,\quad \nbar \cdot p_s \to \nbar \cdot( p_s + k_s)\,,
\ee
or to shift by $\nbar\cdot k_r$ as in
\be
	\nbar \cdot p_\ell \to \nbar \cdot (p_\ell - k_r) \,,\quad \nbar \cdot p_r \to \nbar \cdot( p_r + k_r)\,,
\ee
or to shift by $k_{r\perp}^\mu$ as in
\be
	p_{\perp}^\mu \to p_{\perp}^\mu - k_{r \perp}^\mu \,,\quad  p_{r \perp}^\mu \to p_{r \perp}^\mu + k_{r \perp}^\mu\,.
\ee
These transformations connect operators that appear at different orders in the power expansion, ensuring that when combined they involve combinations like:
\begin{align}\label{eq:RPIOINV}
		\bar{\cP} \to \bar{\cP} + {i\bn\cdot \partial_s} + i\nbar\cdot \partial_{us}\,,\qquad \cP_\perp^\mu \to \cP_\perp^\mu + i\partial_{us\perp}^\mu\,.
\end{align}
In \SCETII there is also an RPI-0 hierarchy for $n \cdot p_s$ from the shift
\begin{align}
	n \cdot p_s \to n \cdot (p_s - k_r)\, , \quad n \cdot p_r \to n \cdot (p_r + k_r) \,,
\end{align}
which implies the operator connection
\begin{align}
	i n \cdot \partial_s \to i n \cdot \partial_s + i n \cdot \partial_{us}\,.
\end{align}
From these connections one can infer the existence of subleading operators with the same structure as leading power operators, and we will make use of this frequently.

\subsubsection{RPI-0 in \SCETI with gauge fields}\label{sec:RPI0SCETI}
Upon introducing gauge fields, the RPI-0 connections are modified 
to ensure that all parts of the RPI operation behave the same way under gauge transformations. In the case of RPI-0 in \SCETI, demanding uniformity under $n$-collinear and ultrasoft gauge transformations results in the covariant derivative RPI-0 operator connections~\cite{Bauer:2003mga}
\begin{align} \label{eq:RPIDn}
	i \bn \cdot D_n \to i \bn \cdot D_n + W_n i \bn \cdot D_{us} W_n^\dagger\,, \quad i D_{n\perp}^\mu \to i D_{n\perp}^\mu + W_n i D_{us\perp}^\mu W_n^\dagger \,.
\end{align}
Rewriting this in terms of the gauge singlet $i \mathcal{D}_n^\mu$ we equivalently have
\begin{align}
	i \bn \cdot \mathcal{D}_n = \bar \cP \to \bar \cP + i \bn \cdot D_{us} \,, \quad i \mathcal{D}_{n\perp}^\mu \to  i \mathcal{D}_{n\perp}^\mu + i D_{us\perp}^\mu \,.
\end{align}
If we instead work with the BPS redefined \SCETI Lagrangian, the RPI-0 connections are modified since the covariant derivatives now transform differently under gauge transformations. The function of the BPS field redefinition is to decouple collinear and ultrasoft physics; it is therefore not difficult to see that the collinear covariant derivative now no longer transforms under ultrasoft gauge transformations post BPS. Ensuring that the same results are obtained whether the transformation is done pre or post BPS, implies that it is convenient to attach ultrasoft Wilson lines $Y_n$ to compensate with the appropriate transformation for the post BPS version. In particular, the correct RPI-0 operator connections post BPS are
\begin{align}
	&i \bn \cdot \mathcal{D}_n = \bar \cP \to  \bar \cP + Y_n^\dagger i \bn \cdot D_{us} Y_n = \bar \cP+ i \bn \cdot \partial_{us} + g \bn \cdot \cB_{us(n)}\,, \\&	i \mathcal{D}_{n\perp}^\mu \to i\mathcal{D}_{n\perp}^\mu + Y_n^\dagger i D_{us\perp}^\mu Y_n =  i \mathcal{D}_{n\perp}^\mu + i \partial_{us\perp}^\mu + g\cB_{us\perp}^\mu \,. \nn
\end{align}
Using these RPI-0 connections, the BPS redefined subleading power \SCETI Lagrangians can be obtained directly from the leading power BPS redefined Lagrangian.

Note that the collinear Wilson lines $W_n$ do not have subleading terms induced by RPI-0.  The defining equation for the collinear Wilson line is $[i\bn\cdot D_n W_n ]=0$, which upon RPI-0 completion would become 
\begin{align}
\big[(i\bn\cdot D_n +W_n i\bn\cdot D_{us} W_n^\dagger) W^{\rm RPI}_n \big]=0 \,.
\end{align}  
However the latter equation has the same solution, $W^{\rm RPI}_n=W_n$, so there are no subleading terms induced by RPI-0 at this level. 
This argument can also be made acting on an arbitrary operator $\Phi$, where $i\bn\cdot D_n W_n \Phi = W_n \bnP \Phi$, and the RPI-0 complete version is again solved by the same Wilson line, $(i\bn\cdot D_n +W_n i\bn\cdot D_{us} W_n^\dagger)  W_n \Phi = W_n  ( \bnP + i\bn\cdot D_{us} ) \Phi$.
Another way of stating this argument is that there is no subleading power operator built out of an $i\bn\cdot D_{us}$ and any number of $W_n$ and $W_n^\dagger$ terms, which has the same gauge transformation as $W_n$ itself. This same argument implies that there is no RPI-0 completion of ${\cal B}_n^{\perp\mu} =\frac{1}{g} \big[ W_n^\dagger i D_{n\perp}^\mu W_n \big]$. Alternatively, this follows from directly RPI-0 completing the expression which yields $\cB_{n\perp}^\mu \to \cB_{n\perp}^\mu + \frac{1}{g}[iD^\mu_{us\perp}] = \cB_{n\perp}^\mu $ since the Wilson lines are already RPI-0 complete. Another implication of $W_n$ being RPI-0 complete is that $\bn \cdot \epsilon(p)/\bn \cdot p$ is an RPI-0 invariant; from this, the expansion of $\bn\cdot \epsilon(p)$ when $p$ has residual terms can be deduced. This is discussed further in Ref.~\cite{Chang:2026paper2}.

\subsubsection{RPI-0 in \SCETII with gauge fields}\label{sec:SCETIIRPI0}

RPI-0 in \SCETII works significantly differently than in \SCETI since the different on-shell EFT modes can no longer interact directly with one another in a local manner. Therefore the regular \SCETII Lagrangians (other than gauge fixing terms) are constructed from collinear and soft building blocks invariant under their own gauge transformations, and only regular derivative operators act on these.  Thus in \SCETII we only have RPI-0 connecting derivatives with different scaling in $\lambda$, and RPI-0 transformations of building blocks that parallel those in \SCETI post BPS.   

The completion for derivatives corresponds to
\begin{align}\label{eq:SCETIIRPI0}
	\bar \cP \to \bar \cP + i \bn \cdot \partial_s + i \bn \cdot \partial_{us}\,, \quad i n \cdot \partial_s \to i n \cdot \partial_s + i n \cdot \partial_{us}
  \,.
\end{align}
We note that there is no $\cO({\lambda^2})$ perpendicular momentum in pure \SCETII and hence no RPI-0 connection for this component.
This RPI-0 completion can directly be used to complete the leading power pure collinear, pure soft, and Glauber Lagrangian terms. For other subleading power mixed collinear and soft operators RPI-0 is not expected to fix the coefficients. In particular for operators that are non-local in plus and minus momenta, obtained from integrating out hard-collinear regions, one expects non-trivial Wilson coefficients with corrections from loop diagrams.\footnote{Such operators may be connected by RPI-0 to further operators which are higher order in the power counting.}
We choose to organize our calculations by carrying out explicit matching calculations to determine the structure of all subleading power Lagrangians that are not RPI-0 connected to those at leading power (see \sec{lagrangians}).

Using \eq{SCETIIRPI0} together with soft gauge invariance we can give the RPI-0 completion of $i D_s^\mu$, which is analogous to \eq{RPIDn}. This will be used to RPI-0 complete the leading power soft Lagrangian in \sec{SoftRPI}. At the level of the covariant derivative, the RPI-0 completion of the operators 
are taken to be
\begin{align}
	i n \cdot D_s \to i n \cdot D_s + S_n i n \cdot \partial_{us} S_n^\dagger, 
   \qquad  
i \bn \cdot D_s \to i \bn \cdot D_s + S_\bn i \bn \cdot \partial_{us} S_\bn^\dagger 
  \,,
\end{align}
which is consistent with $S_n$ and $S_\bn$ themselves being taken to be RPI complete, with the same
argument given above for $W_n$. 
For the corresponding non-trivial gauge singlet covariant derivatives the RPI-0 completions then follow from these results, and are given by
\begin{align}
	&i \bn \cdot \mathcal{D}_{s(n)} = i \bn \cdot \partial_s + g \bn \cdot \cB_{s(n)} 
  \to i \bn \cdot \mathcal{D}_{s(n)} + S_n^\dagger S_\bn i \bn \cdot \partial_{us} S_\bn^\dagger S_n \,,\label{eq:softRPI1} \\
& i n \cdot \mathcal{D}_{s(\bn)} = i n \cdot \partial_s + g n \cdot \cB_{s(\bn)}
  \to i n \cdot \mathcal{D}_{s(\bn)} + S_\bn^\dagger S_n i n \cdot \partial_{us} S_n^\dagger S_\bn
  \,. \nn
\end{align}
Finally we note that the above implies that $\bn \cdot \cB_{s(n)}$ and $n \cdot \cB_{s(\bn)}$ have RPI-0 completions unlike $\cB_{n\perp}^\mu$. Since $S_n$ is already RPI-0 complete by the same arguments given for $W_n$ in \sec{RPI0SCETI}, the RPI-0 completions follow trivially as
\begin{align}
	g\bn \cdot \cB_{s(n)} = [S_n^\dagger i \bn \cdot D_s S_n] 
  \to g\bn \cdot \cB_{s(n)} + [S_n^\dagger S_\bn i \bn \cdot \partial_{us} S_\bn^\dagger S_n] \,,
\end{align}
and similarly for $n \cdot \cB_{s(\bn)}$ with $n \leftrightarrow \bn$. The appearance of these non-trivial transformations is related to the appearance of soft Wilson lines in two directions, and thus the possibility of derivatives and operators that involve both directions.  We also note that $\cB_{s(n)\perp}$ is RPI-0 invariant, much like $\cB_{n\perp}$. Much like the collinear case, the invariance of $S_n$ and $S_\bn$ under RPI-0 implies that $\bn \cdot \epsilon_s(p_s)/\bn \cdot p_s$ and $n \cdot \epsilon_s(p_s)/n \cdot p_s$ are also invariant. In the case of soft residual terms, the subleading terms that arise from expanding the longitudinal components of $\epsilon_s^\mu$ are directly compensated by the corresponding residuals of $n \cdot p_s$ and $\bn \cdot p_s$.

\section{Subleading \SCETII Lagrangians from RPI-0}\label{sec:LagRPI0}

In this section we construct the terms in the subleading \SCETII Lagrangians which can be obtained through RPI-0 as described in \sec{SCETIIRPI0}. 
In terms of the subleading power Lagrangian decomposition given in \eq{Lagdecomp}, this amounts to the purely $n$-collinear operators ${\cal L}_n^{(1)}$ (see \sec{CollinearRPI}), the purely soft operators ${\cal L}_s^{(1)}$ (see \sec{SoftRPI}), and the RPI-0 completion of the leading power Glauber Lagrangian which amounts to parts of ${\cal L}_{ns}^{(1)}$ and ${\cal L}_{n\bn}^{(1)}$ (see \sec{GlauberRPI}). We also give results for the Lagrangians ${\cal L}_n^{(2)}$ and ${\cal L}_s^{(2)}$. 
Since these terms are determined by a symmetry, their Wilson coefficients are fixed to the values obtained here to all orders in $\alpha_s$. 
There are no subleading power single rapidity sector terms for fractional powers so $\cL^{(1/2)}_n = \cL^{(1/2)}_s = 0$.

\subsection{Collinear Lagrangian}\label{sec:CollinearRPI}
We start with the subleading power purely $n$-collinear Lagrangian $\cL^{(k)}_n$ which arises from RPI-0 completing the leading power collinear Lagrangian given in \eq{L0nexpansion}.
Following the leading power decomposition, the subleading power terms can equally well be written as
\begin{align}
	\cL^{(1)}_{n} = \cL^{(1)}_{\chi_n} + \cL^{(1)}_{A_n} + \cL^{(1)}_{\zeta_n} + \cL^{(1)}_{c_n} \,,
\end{align}
and similarly for $\cL^{(2)}_{n}$. These terms are particularly straightforward as they are largely shared with collinear terms in the subleading \SCETI Lagrangian. In fact, the subleading \SCETII terms could equally well be obtained by taking the subleading \SCETI terms and carrying out the \SCETI to \SCETII matching procedure \cite{Bauer:2002aj}, subject to the \SCETII momentum conservation constraints which disallow 3-point $nns$ operators. 

Starting with the collinear quark terms, we RPI-0 complete the leading power quark Lagrangian given in \eq{SCETIILP} to obtain 
\begin{align}
	\cL^{(1)}_{\chi_n} = -\bar\chi_n \big(\Sl{\cP}_\perp+ g \Sl{\cB}_{n\perp} \big) \frac{i\bn\cdot\partial_s}{\bar \cP^2}  \big(\Sl{\cP}_\perp+ g \Sl{\cB}_{n\perp} \big) \frac{\Sl{\bn}}{2} \chi_n \,,
\end{align}
at next-to-leading power and 
\begin{align}
	\cL^{(2)}_{\chi_n} =  -\bar\chi_n \big(\Sl{\cP}_\perp+ g \Sl{\cB}_{n\perp} \big) \bigg(\frac{i\bn\cdot\partial_{us}}{\bar \cP^2} - \frac{(i \bn \cdot \partial_s)^2}{\bar \cP^3} \bigg) \big(\Sl{\cP}_\perp+ g \Sl{\cB}_{n\perp} \big) \frac{\Sl{\bn}}{2} \chi_n \,,
\end{align}
at next-to-next-to-leading power.

For the collinear gluon terms, we RPI-0 complete the leading power Lagrangian in \eq{SCETIILP} to obtain
\begin{align}
	\cL^{(1)}_{A_n} = \: &\frac{1}{2} {\rm Tr} \bigg\{[\bar \cP, n \cdot \cB_n][n \cdot \cB_n, i \bn \cdot \partial_s] \bigg\} + {\rm Tr} \bigg\{[\cP_\perp^\mu, n\cdot \cB_n][ \cB_{n\perp\mu}, i \bn \cdot \partial_s] \bigg\} \\&\nn + {\rm Tr} \bigg\{[\cB^\mu_{n\perp}, i n \cdot \partial_{us}][\cB_{n\perp\mu}, i \bn \cdot \partial_s] \bigg\} +  {\rm Tr} \bigg\{[\cB^\mu_{n\perp}, g n \cdot \cB_n][\cB_{n\perp\mu}, i \bn \cdot \partial_s] \bigg\} \,,
\end{align}
at next to leading power and 
\begin{align}\label{eq:subsubAn}
	\cL^{(2)}_{A_n} = \: &\frac{1}{2} {\rm Tr} \bigg\{[\bar \cP, n \cdot \cB_n][n \cdot \cB_n, i \bn \cdot \partial_{us}] \bigg\} + {\rm Tr} \bigg\{[\cP_\perp^\mu, n\cdot \cB_n][ \cB_{n\perp\mu}, i \bn \cdot \partial_{us}] \bigg\} \\&\nn + {\rm Tr} \bigg\{[\cB^\mu_{n\perp}, i n \cdot \partial_{us}][\cB_{n\perp\mu}, i \bn \cdot \partial_{us}] \bigg\} +  {\rm Tr} \bigg\{[\cB^\mu_{n\perp}, g n \cdot \cB_n][\cB_{n\perp\mu}, i \bn \cdot \partial_{us}] \bigg\} \\&\nn - \frac{1}{4} {\rm Tr} \bigg\{[i \bn \cdot \partial_s, n \cdot \cB_n]^2 \bigg\}\,,
\end{align}
at next to next to leading power.\footnote{While we find agreement for the terms pre-BPS with Ref.~\cite{Moult:2019mog}, we note that there are typos in their post-BPS result for $\cL^{(2)}_{ng}$. Therefore our \eq{subsubAn} differs by having an extra factor of $\frac{1}{2}$ in the first term, and the addition of the fourth term.}

For the subleading gauge fixing and ghost terms we need to do spurion analysis to correctly determine the Wilson line structure. This procedure is described in detail in Ref.~\cite{Chang:2026paper2} where it's used to obtain the subleading power \SCETI gauge fixing and ghost Lagrangians. 
The analysis in \SCETII is similar with the caveat that \RPIO acts differently as described in \sec{SCETIIRPI0}. 
Taking the leading power gauge fixing Lagrangian, we rewrite it as
\begin{align}
	\cL_{\zeta_n}^{(0)} = \zeta_n {\rm Tr} \bigg\{[i\partial^\mu_{n}, A_{n\mu}]^2\bigg\} 
   \to \zeta_n \frac{1}{g^2} {\rm Tr} \bigg\{[i \mathcal{D}_n^{\mu S}, i \mathcal{D}_{n\mu}]^2 \bigg\}
\end{align}
by introducing the spurion covariant derivative $\mathcal{D}^{\mu S}_{n}$. Crucially, $\mathcal{D}^{\mu S}_{n}$ and $\mathcal{D}^{\mu}_{n}$ have the same \RPIO completion so at this point it is straightforward to obtain the subleading power Lagrangian by \RPIO completing and subsequently removing the spurion field. For further details on this procedure we refer to Ref.~\cite{Chang:2026paper2}. From this analysis we obtain
\begin{align}
	\cL^{(1)}_{\zeta_n} &= 
      \zeta_n {\rm Tr} \bigg\{[i \bn \cdot \partial_s, n \cdot \cB_n]W_n^\dagger[i\partial_n^\nu, A_{n\nu}]W_n \bigg\} 
    \\&\nn
      \qquad - \zeta_n  \frac{1}{g} {\rm Tr} \bigg\{[i \bn \cdot \partial_s, W_n^\dagger i n \cdot \partial_{us} W_n]W_n^\dagger[i\partial_n^\nu, A_{n\nu}]W_n \bigg\} \\
   & = \zeta_n {\rm Tr} \bigg\{[W_n i \bn \cdot \partial_s W_n^\dagger, n \cdot A_n][i\partial^\nu_n, A_{n\nu}] \bigg\}\,, \nn
\end{align}
(using $gn \cdot \cB_n - W_n^\dagger [i n \cdot \partial_{us} W_n] = g W_n^\dagger n \cdot A_n W_n$) at next to leading power and
\begin{align}
	\cL^{(2)}_{\zeta_n} &=  \zeta_n{\rm Tr} \bigg\{[i \bn \cdot \partial_{us}, n \cdot \cB_n]W_n^\dagger[i\partial_n^\nu, A_{n\nu}]W_n \bigg\} \\
   &\nn  \qquad-  \zeta_n  \frac{1}{g} {\rm Tr} \bigg\{[i \bn \cdot \partial_{us}, W_n^\dagger i n \cdot \partial_{us} W_n]W_n^\dagger[i\partial_n^\nu, A_{n\nu}]W_n \bigg\} \\
   &\nn \qquad
    + \frac{1}{4} \zeta_n {\rm Tr} \bigg\{[i \bn \cdot \partial_s,  n \cdot \cB_n]^2 \bigg\} 
  + \frac{1}{4}  
    \frac{1}{g^2} \zeta_n {\rm Tr} \bigg\{[W_n^\dagger i n\cdot \partial_{us} W_n, i \bn \cdot \partial_s]^2 \bigg\} \\
    &\nn \qquad + \frac{1}{2}  \frac{1}{g} \zeta_n {\rm Tr} \bigg\{[i \bn \cdot \partial_s, n \cdot \cB_n][W_n^\dagger i n \cdot \partial_{us} W_n, i \bn \cdot \partial_s] \bigg\} \\
    &\nn 
	= \zeta_n {\rm Tr} \bigg\{[W_n i \bn \cdot \partial_{us} W_n^\dagger, n \cdot A_n][i\partial^\nu_n, A_{n\nu}]  \bigg\} + \frac{1}{4}\zeta_n {\rm Tr} \bigg\{[W_n i \bn \cdot \partial_s W_n^\dagger, n \cdot A_n]^2 \bigg\}
\end{align}
at next to next to leading power. 

Finally for the subleading power ghost terms we obtain
\begin{align}
	\cL^{(1)}_{c_n} = {\rm Tr} \bigg\{\bar c_n [W_n i \bn \cdot \partial_s W_n^\dagger, [i n \cdot D_n, c_n]]\bigg\} + {\rm Tr} \bigg\{\bar c_n [i n \cdot \partial_{us}, [W_n i \bn \cdot \partial_s W_n^\dagger, c_n]] \bigg\} \,,
\end{align}
at next to leading power and
\begin{align}
	\cL^{(2)}_{c_n} = {\rm Tr} \bigg\{\bar c_n [W_n i \bn \cdot \partial_{us} W_n^\dagger, [i n \cdot D_n, c_n]]\bigg\} + {\rm Tr} \bigg\{\bar c_n [i n \cdot \partial_{us}, [W_n i \bn \cdot \partial_{us} W_n^\dagger, c_n]] \bigg\} \,,
\end{align}
at next to next to leading power.

\subsection{Soft Lagrangian}\label{sec:SoftRPI}
In this section, we obtain the subleading power soft \SCETII Lagrangian by RPI-0 completing $\cL_s^{(0)}$ as described in \sec{SCETIIRPI0}.
The subleading soft Lagrangian can be expanded in terms of the usual four components as
\begin{align}
	\cL^{(1)}_s = \cL^{(1)}_{\psi_s} + \cL_{A_s}^{(1)} + \cL_{\zeta_s}^{(1)} + \cL^{(1)}_{c_s} \,,
\end{align}
with a similar decomposition for $\cL^{(2)}_s$. The subleading soft quark Lagrangian is obtained by RPI-0 completing $\cL^{(0)}_{\psi_s}$ as given in \eq{psisLP} which yields
\begin{align}\label{eq:psisOlambda}
	\cL_{\psi_s}^{(1)} = \bar \psi_{s(n)} i n \cdot \partial_{us} \frac{\Sl{\bar n}}{2} \psi_{s(n)} + \bar \psi_{s(\bn)} i \bar n \cdot \partial_{us} \frac{\Sl{n}}{2} \psi_{s(\bn)} \,,
\end{align}
and $\cL^{(2)}_{\psi_s} = 0$. We note that a different Wilson line parametrization could have been chosen for $\cL^{(0)}_{\psi_s}$ but any RPI-0 completion will yield the same result for the subleading Lagrangian as the RPI-0 completions of the soft derivatives also differ depending on the parametrization as seen in \eq{softRPI1}.

To RPI-0 complete the leading power soft gluon Lagrangian, we write it in the form
\begin{align}
	\cL_{A_s}^{(0)}\nn &= \frac{1}{g^2} {\rm Tr} \{[i\bn \cdot D_s, iD_{s\perp}^\mu][in \cdot D_s, iD_{s\perp\mu}]\} + \frac{1}{2g^2} {\rm Tr} \{[iD_{s\perp}^\mu, iD_{s\perp}^\nu][iD_{s\perp\mu}, iD_{s\perp\nu}]\} \nn \\ &~~~-\frac{1}{4g^2} {\rm Tr}\{[i \bn \cdot D_s, in \cdot D_s][i\bn \cdot D_s, i n \cdot D_s] \} \,,
\end{align} 
from which we obtain at next to leading power 
\begin{align}
	\cL^{(1)}_{A_s} = \: &\frac{1}{g^2} {\rm Tr} \{[S_\bn i \bn \cdot \partial_{us} S_\bn^\dagger, iD_{s\perp}^\mu][in \cdot D_s, iD_{s\perp\mu}]\} \\&\nn + \frac{1}{g^2} {\rm Tr} \{[i\bn \cdot D_s, iD_{s\perp}^\mu][S_n i n \cdot \partial_{us} S_n^\dagger, iD_{s\perp\mu}]\} \\&\nn - \frac{1}{2g^2} {\rm Tr}\{[S_\bn i \bn \cdot \partial_{us} S_\bn^\dagger, i n \cdot D_s][i\bn \cdot D_s, i n \cdot D_s] \big\} \\&\nn -\frac{1}{2g^2} {\rm Tr}\{[i \bn \cdot D_s, S_n i n \cdot \partial_{us} S_n^\dagger][i\bn \cdot D_s, i n \cdot D_s] \} \,,
\end{align} 
and at next to next to leading power
\begin{align}
	\cL^{(2)}_{A_s} = \: &\frac{1}{g^2} {\rm Tr} \{[S_\bn i \bn \cdot \partial_{us} S_\bn^\dagger, iD_{s\perp}^\mu][S_n i n \cdot \partial_{us} S_n^\dagger, iD_{s\perp\mu}]\} \\&\nn -\frac{1}{4g^2} {\rm Tr}\{[S_\bn i \bn \cdot \partial_{us} S_\bn^\dagger, in \cdot D_s][S_\bn i \bn \cdot \partial_{us} S_\bn^\dagger, i n \cdot D_s] \} \\&\nn -\frac{1}{4g^2} {\rm Tr}\{[i \bn \cdot D_s, S_n i n \cdot \partial_{us} S_n^\dagger][i\bn \cdot D_s, S_n i n \cdot \partial_{us} S_n^\dagger] \} \\&\nn -\frac{1}{2g^2} {\rm Tr}\{[S_\bn i \bn \cdot \partial_{us} S_\bn^\dagger, S_n i n \cdot \partial_{us} S_n^\dagger][i\bn \cdot D_s, i n \cdot D_s] \} \\&\nn -\frac{1}{2g^2} {\rm Tr}\{[S_\bn i \bn \cdot \partial_{us} S_\bn^\dagger, in \cdot D_s][i\bn \cdot D_s, S_n i n \cdot \partial_{us} S_n^\dagger] \} \,.
\end{align}

For the subleading power gauge fixing Lagrangian we again determine it using spurion analysis. Introducing a spurion field we rewrite the leading power Lagrangian as
\begin{align}
	\cL^{(0)}_{\zeta_s} = \zeta_s {\rm Tr} \bigg\{[i \partial^\mu_s, A_{s\mu}]^2 \bigg\} \to \zeta_s \frac{1}{g^2} {\rm Tr} \bigg\{[i \mathcal{D}^{\mu S}_{s(n)}, i \mathcal{D}_{s(n)\mu}]^2 \bigg\} \,,
\end{align}
where $\mathcal{D}^{\mu S}_{s(n)}$ is a soft spurion covariant derivative which gets RPI-0 completed in the same way as the standard covariant derivative. Upon RPI-0 completion and after removing the spurion field we then find the subleading power Lagrangians
\begin{align}
	\cL^{(1)}_{\zeta_s} &= \zeta_s \frac{1}{g^2} {\rm Tr} \bigg\{([S_n^\dagger S_\bn i \bn \cdot \partial_{us} S_\bn^\dagger S_n, i n \cdot \partial_{s}] + [i n \cdot \partial_{us}, g \bn \cdot \cB_{s(n)}] \\
  &\nn \qquad + [S_n^\dagger i n \cdot \partial_s S_n, S_n^\dagger S_\bn i \bn \cdot \partial_{us} S_\bn^\dagger S_n] + [S_n^\dagger i \bn \cdot \partial_s S_n, i n \cdot \partial_{us}])S_n^\dagger [i\partial^\mu_s, g A_{s\mu}]S_n \bigg\} \\
  &= \zeta_s {\rm Tr} \bigg\{([S_\bn i \bn \cdot \partial_{us} S_\bn^\dagger, n \cdot A_s] + [S_n i n\cdot\partial_{us} S_n^\dagger, \bn \cdot A_s])[i \partial^\mu_s, A_{s\mu}] \bigg\}
  \,,\nn
\end{align}
at next to leading power and
\begin{align}
	\cL^{(2)}_{\zeta_s} = \: &\frac{1}{4} \zeta_s \frac{1}{g^2}{\rm Tr} \bigg\{([S_n^\dagger S_\bn i \bn \cdot \partial_{us} S_\bn^\dagger S_n, i n \cdot \partial_{s}] + [i n \cdot \partial_{us}, g \bn \cdot \cB_{s(n)}])^2 \bigg\} \\&\nn + \frac{1}{4} \zeta_s \frac{1}{g^2} {\rm Tr} \bigg\{([S_n^\dagger i n \cdot \partial_s S_n, S_n^\dagger S_\bn i \bn \cdot \partial_{us} S_\bn^\dagger S_n] + [S_n^\dagger i \bn \cdot \partial_s S_n, i n \cdot \partial_{us}])^2 \bigg\} \\&\nn + \frac{1}{2} \zeta_s \frac{1}{g^2} {\rm Tr} \bigg\{([S_n^\dagger S_\bn i \bn \cdot \partial_{us} S_\bn^\dagger S_n, i n \cdot \partial_{s}] + [i n \cdot \partial_{us}, g \bn \cdot \cB_{s(n)}])\\&\nn \hspace{50pt} \times ([S_n^\dagger i n \cdot \partial_s S_n, S_n^\dagger S_\bn i \bn \cdot \partial_{us} S_\bn^\dagger S_n] + [S_n^\dagger i \bn \cdot \partial_s S_n, i n \cdot \partial_{us}]) \bigg\}  \\&\nn 
	= \zeta_s \frac{1}{4} {\rm Tr} \bigg\{([S_\bn i \bn \cdot \partial_{us} S_\bn^\dagger, n \cdot A_s] + [S_n i n\cdot\partial_{us} S_n^\dagger, \bn \cdot A_s])^2 \bigg\} \,,
\end{align}
at next to next to leading power.

Finally we determine the subleading power ghost Lagrangian. We again use the spurion trick and rewrite the leading power Lagrangian as
\begin{align}
	\cL^{(0)}_{c_s} = 2 {\rm Tr} \{\bar c_s [i\partial_{s\mu}, [iD^\mu_s, c_s]] \} \to 2 {\rm Tr} \bigg\{\bar c_s [iD_{s\mu}^S, [iD^\mu_s, c_s]] \bigg\} \,.
\end{align}
Upon RPI-0 completion and removing the spurion field we obtain 
\begin{align}
	\cL^{(1)}_{c_s} = &{\rm Tr} \bigg\{\bar c_s [S_n i n \cdot \partial_{us} S_n^\dagger, [i \bn \cdot D_s, c_s]] \bigg\} + {\rm Tr} \bigg\{\bar c_s [S_\bn i \bn \cdot \partial_{us} S_\bn^\dagger, [i n \cdot D_s, c_s]] \bigg\} \\&\nn + {\rm Tr} \bigg\{\bar c_s [in \cdot \partial_s, [S_\bn i \bn \cdot \partial_{us} S_\bn^\dagger, c_s]] \bigg\} + {\rm Tr} \bigg\{\bar c_s [i \bn \cdot \partial_s, [S_n i n \cdot \partial_{us} S_n^\dagger, c_s]] \bigg\} \,,
\end{align}
at next to leading power and
\begin{align}
	\cL^{(2)}_{c_s} = {\rm Tr} &\bigg\{\bar c_s [S_n i n\cdot \partial_{us} S_n^\dagger, [S_\bn i \bn \cdot \partial_{us} S_\bn^\dagger, c_s]] \bigg\} \\&\nn + {\rm Tr} \bigg\{\bar c_s [S_\bn i \bn \cdot \partial_{us} S_\bn^\dagger, [S_n i n \cdot \partial_{us} S_n^\dagger, c_s]] \bigg\} \,,
\end{align}
at next to next to leading power. 

\subsection{Glauber Lagrangian}\label{sec:GlauberRPI}

Finally we RPI-0 complete the leading power Glauber Lagrangian given in \eq{Glauber_Lagrangian} to obtain the subleading Lagrangians $\cL^{(1)\RPIO}_{ns,G}$ and $\cL^{(1)\RPIO}_{n\bn,G}$. These constitute a subset of terms in $\cL^{(1)}_{ns}$ and $\cL^{(1)}_{n\bn}$, see \eq{nsdecomp} and \eq{nnblambda} respectively for the full decompositions. We consider separately the RPI-0 completion of each object appearing in this Lagrangian. First consider the $n$-collinear operator building blocks $\cO^{iA \mu}_n$. The RPI-0 completions for these operators are
\begin{align}\label{eq:gRPIO}
	\mathcal{O}_{n\mu}^{g(1) A\,\text{RPI-0}} &= n_\mu \frac{i}{2} f^{ABC} \cB^B_{n\perp \nu} \frac{1}{2}(i \bn \cdot \partial_s + (i \bn \cdot \partial_s)^\dagger ) \cB^{C\nu}_{n\perp}\,, 
  && \mathcal{O}_{n\mu}^{q (1)A\, \text{RPI-0}} = 0 \,,
\end{align}
where the leading power quark operator has no RPI-0 completion since it contains no derivatives. For the soft operators we similarly find
\begin{align}\label{eq:qRPIO}
	\cO_{s\mu}^{g_n(1) A \,\RPIO}&=4\pi \alpha_s\bn_\mu\left\{\frac{i}{2} f^{ABC} \cB^{(n)B}_{s\perp \nu} \frac{1}{2} (i n\cdot\partial_{us}+(i n\cdot \partial_{us})^\dagger) \cB_{s\perp}^{(n)C\nu}\right\}, \hspace{5pt} \cO_{s\mu}^{q_n (1)A\,\RPIO} = 0 \,.
\end{align}
Putting everything together, we obtain the subleading power 2 rapidity sector Glauber Lagrangian
\begin{align}\label{eq:GlaubernsRPI}
	\cL_{ns,G}^{(1)\RPIO} =  e^{-ix\cdot \cP} \sum_{i,j={q,g}}\bigg(
	&\cO_{n\mu}^{i(1) A\RPIO} \frac{1}{ \cP_\perp^2} \cO_s^{j_n A\mu}+\cO_{n\mu}^{i A} \frac{1}{ \cP_\perp^2} \cO_s^{j_n(1) A\RPIO\mu} \bigg) \,.
\end{align}
For the 3 rapidity sector terms we also need to RPI-0 complete the mid-rapidity soft operator. 
Only the last term in \eq{iain_ira_soft_old} has an RPI-0 completion so we find
\begin{align}\label{eq:Os_RPI0}
	\cO^{(1)\RPIO AB}_{s\mu\nu}= - 2\pi\alpha_s g_{\mu\nu} \bigg(\cS_n^T n_\alpha \bn_\beta ig\tilde G^{\alpha \beta(1)}_{s\RPIO} \cS_{\bar n}\bigg)^{AB}\,,
\end{align}
where we have defined
\begin{align}\label{eq:GRPI0}
	ig n_\alpha \bn_\beta G_{s\RPIO}^{\alpha\beta(1) A} T^A = [ S_n i n \cdot \partial_{us} S_n^\dagger, i \bn \cdot D_s] + [i n \cdot D_s, S_\bn i \bn \cdot \partial_{us}  S_\bn^\dagger ] \,,
\end{align}
and we recall that $\widetilde{G}_s^{\mu\nu AB}=-if^{ABC}G_s^{\mu\nu C}$. 

Putting this together with the operator building block and Glauber potential RPI-0 completions above we obtain the subleading power 3 rapidity sector Glauber Lagrangian
\begin{align}\label{eq:GlaubernbnRPI}
	\cL^{(1)\RPIO}_{n\bn,G}=e^{-ix\cdot\cP}\sum_{n, \bn}\sum_{i,j=q,g}& \bigg(\cO_{n}^{i A\mu}  \frac{1}{\cP^2_\perp}  \cO_{s\mu\nu}^{(1)\RPIO AB} \frac{1}{\cP^2_\perp} \cO_{\bn}^{j B\nu}\, +\cO_{n}^{i(1)\RPIO A\mu}\frac{1}{\cP_\perp^2}\cO_{s\mu\nu}^{AB}\frac{1}{\cP_\perp^2}\cO_\bn^{jB\nu}\, \nn \\
	&+\cO_{n}^{iA\mu}\frac{1}{\cP_\perp^2}\cO_{s\mu\nu}^{AB}\frac{1}{\cP_\perp^2}\cO_\bn^{j(1)\RPIO B\nu}\bigg)\,.
\end{align}

\section{Subleading \SCETII Lagrangians from Matching}\label{sec:lagrangians}

In this section we give the 2 and 3 rapidity sector subleading Lagrangians in \SCETII up to $\cO(\lambda)$ including only the operators that have non-vanishing tree level Wilson coefficients.  Therefore for these terms we leave understood that all the equalities are true at tree level, unless explicitly stated. The matching calculation is carried out only up to 5 points, so operators with six or more fields will not be discussed here.

To construct the subleading Lagrangian terms with interactions of type $ns$, $n\bn$, or $n\bn s$ we rely on direct matching from QCD. The details of the QCD matching calculations can be found in App. \ref{app:matching} where we present results for the relevant tree level diagrams expanded in $\lambda$. These results form the basis of our discussion of the subleading Lagrangians in \sec{FractionalLagr} and \sec{LagrorderLambda}. The pure $n$-collinear and pure soft subleading Lagrangian terms, as well as Glauber \RPIO terms, were obtained using \RPIO in \sec{LagRPI0} and will be referred to as appropriate. 

\subsection{$\cL^{(1/2)}_{ns}$ and $\cL^{(1/2)}_{n\bn}$}\label{sec:FractionalLagr}
In this section we list the \SCETII Lagrangians that appear at tree level at $\cO(\lambdahalf)$ from integrating out hard-collinear and Glauber modes.
Because of their strange power counting, we will sometimes refer to these Lagrangians as \emph{fractional}. Given the SCET power counting theorem and the scaling of the building blocks illustrated respectively in \secs{powercounting}{review_buildingb}, it is easy to see that all fractional Lagrangians derive from operators that involve an odd number of soft quarks. We will see that the operators that constitute the \SCETII Lagrangians at tree level at $\cO(\lambdahalf)$ contain one soft quark. While some of these operators already appeared in \cite{Moult:2017xpp}, we find new operators. Following the decomposition in \eq{Lagdecomp}, the $\cO(\lambdahalf)$ \SCETII Lagrangian reads
\begin{align}
	\cL^{(1/2)} = \sum_n \cL_{ns}^{(1/2)} + \sum_{n,\bn}\cL_{n\bn}^{(1/2)} \,,
\end{align}
where $\cL_{ns}^{(1/2)}$ contains the Glauber quark 2 rapidity sector operators at $\cO(\lambdahalf)$ of \cite{Moult:2017xpp} and it is quoted in \sec{nsFractional}, while $\cL_{n\bn}^{(1/2)}$ contains the new 3 rapidity sector operators at $\cO(\lambdahalf)$ and is treated in \sec{nbnFractional}. In comparison with \eq{Lagdecomp} we note that $\cL^{(1/2)}_n = \cL^{(1/2)}_s = 0$.

\subsubsection{$n$-$s$ (2 rapidity sector) operators}\label{sec:nsFractional}
In this section we write the operators mediating the scattering between particles in two separated rapidity sectors at $\cO(\lambdahalf)$.
These operators have already appeared in \cite{Moult:2017xpp} as we mentioned in \Sec{sec:review_glauber}, and we report them here again for completeness and to write them in our more general notation for subleading power Lagrangians. We also refer to \app{Glauberquark} where we show directly how the operators arise via matching from QCD 4 point functions. We have
\be\label{eq:qreggens}
	\cL_{ns}^{(1/2)} = \cL_{qG}^{(1/2)} = e^{-ix\cdot\cP}\sum\limits_{n} \left( \bar{\cO}_n \frac{1}{\Sl{\cP}_\perp}  \cO_{s(n)}  + \bar{\cO}_{s(n)} \frac{1}{\Sl{\cP}_\perp} \cO_n \right)\,,
\ee
where the constituent operators were defined in Section \ref{sec:review_glauber}.
We find that these operators also exactly reproduce the $n$-$s$ scattering for 5 point functions at tree level, see \app{nsFractional5point} for further details.

\subsubsection{$n$-$\bn$ (3 rapidity sector) operators}\label{sec:nbnFractional}
For scattering involving particles in two collinear directions and soft particles we find two new operators that contribute at $\cO(\lambdahalf)$ (see \app{nnbarsoftquark}):
\begin{align}\label{eq:Lnbn12}
\cL_{n\bn}^{(1/2)} =-4\pi\alpha_s&e^{-ix\cdot\cP}\sum_{n, \bn}\sum_{i=q,g} \left(g\cO^{i B}_{n\mu}\frac{1}{\cP_\perp^2}\bn^\mu\bar\psi_s^{(\bn)}(\cS^T_n\cS_{\bn})^{BC}T^C\frac{\Sl{n}}{2}\frac{1}{\Sl{\cP}_\perp}\cO_\bn\right.\, \nn \\
&\qquad\qquad\left.+g\cO^{iB}_{n\mu}\frac{1}{\cP_\perp^2}\left[\bar\psi_s^{(\bn)}\frac{\bn^\mu}{(i\bn\cdot\partial_s)^\dagger}\right](\cS^T_n\cS_{\bn})^{BC}T^C\cO_\bn + \text{h.c.}\right)\,.
\end{align}
The structure of the soft Wilson lines is determined by the fact that we expect one adjoint Wilson line to be generated from $\cO^{iB}_{n\mu}$ and one fundamental Wilson line to be generated from $\cO_\bn$, hence the color structure of the operators should be
\begin{align}
\cO^{i B}_{n\mu}(\cS^T_n)^{BA}\bar q_s T^AS_\bn\cO_\bn^{gq}&=\cO^{i B}_{n\mu}(\cS^T_n)^{BA}(\bar q_s S_\bn)S^\dagger_\bn T^AS_\bn\cO_\bn^{gq} \nn \\ &=\cO^{i B}_{n\mu}\bar \psi_s^{(\bn)}(\cS^T_n\cS_\bn)^{BC}T^C\cO_\bn^{gq}\,,
\end{align}
where we have ignored the colorless factor and used the relation $S^\dagger_\bn T^AS_\bn=\cS_\bn^{AC}T^C$.

These operators both have a very interesting structure. The first operator turns out to be the leading operator involving both a Glauber gluon and a Glauber quark potential, as can be seen from its order in $\lambda$ and $\alpha_s$.
As discussed in \cite{Moult:2017xpp}, it is also possible to generate forward scattering amplitudes with different color channels by taking T-products of the leading power Glauber gluon Lagrangian $\cL^{(0)}_{G}$, defined in \eq{Glauber_Lagrangian}, and Glauber quark operators, defined in \eq{qreggens}.
However, those T-products are subleading with respect to $\cL_{n\bn}^{(1/2)}$ either by one power of $g$, in the case of $T\left[\cL_{ns}^{(1/2)},\cO_\bn^{iB}   \frac{1}{\cP_\perp^2} \cO_s^{j_\bn B}\right]$, or also by one power in $\lambda$, in the case of $T\left[\cL^{(1)}_{qG},\cL^{(0)}_{G}\right]$. It would be interesting to investigate the renormalization and RGE consistency properties of these mixed quark-gluon operators, but this would go beyond the scope of this paper where we  stopped the analysis at tree level. The second operator is the first example of an operator with both a hard-collinear potential and a Glauber potential - we'll encounter more of such mixed operators at $\cO(\lambda)$.

\subsection{$\cL^{(1)}_{ns}$ and $\cL^{(1)}_{n\bn}$}\label{sec:LagrorderLambda}
At $\cO{(\lambda)}$ the Lagrangian may be decomposed as
\begin{align}
	\cL^{(1)} = \sum_n \left(\cL_{ns}^{(1)} + \cL_{n}^{(1)}\right) + \sum_{n,\bn}\cL_{n\bn}^{(1)}  + \cL_{s}^{(1)} \,,
\end{align}
following \eq{Lagdecomp}. The single rapidity sector terms $\cL^{(1)}_n$ and $\cL^{(1)}_s$ were already obtained using \RPIO in \sec{CollinearRPI} and \sec{SoftRPI} respectively.
In this section we determine the 2 and 3 rapidity sector terms $\cL^{(1)}_{ns}$ and $\cL^{(1)}_{n\bn}$, see \sec{nsEven} and \sec{nbnEven} respectively, which arise from integrating out hard-collinear and Glauber modes. 

\subsubsection{$n$-$s$ (2 rapidity sector) operators}\label{sec:nsEven}
In this section we focus on the $\cO{(\lambda)}$ contributions that mediate the scattering between two rapidity sectors, namely collinear ($n$) and soft ($s$) particles, at tree level.
We organize them by their non-localities as
\begin{align}\label{eq:nsdecomp}
 	\cL_{ns}^{(1)} &= \cL_{ns,G}^{(1)\RPIO}  + \cL_{ns,G}^{(1)} + \cL_{ns,\text{h-c}}^{(1)} + \cL_{ns, \text{mix}}^{(1)} \,,
\end{align}
where we have abbreviated hard-collinear as h-c. As can be seen from the expression, there are four main categories. Firstly are the subleading terms obtained from RPI-0 completing the leading power Glauber Lagrangian; these are given in \eq{GlaubernsRPI}. Secondly is the set of interactions involving a single non-local Glauber potential which are analogous to the leading power Glauber $n$-$s$ scattering but with a subleading collinear operator. Thirdly, we have operators that mediate the interaction of soft and collinear particles via a hard-collinear potential, which only begin to appear at subleading power. Finally, we have \emph{mixed} operators exhibiting both Glauber and hard-collinear potentials. More details about each category are provided in the following paragraphs.
\paragraph{Subleading Glauber $n$-$s$ operators}
We start by analyzing the operators involving only a Glauber potential. 
At tree level we find two new categories of operators which can be written as (see \app{qngsqngs}, \app{qsgnqsgn}, \app{qnqsqnqs}, and \app{gngsgngs})
\begin{align}\label{eq:ops_G_ns}
\cL_{ns,G}^{(1)} =  e^{-ix\cdot \cP} \sum_{i,j={q,g}}& \bigg(\cO_{n \mu}^{i (1) A } \frac{1}{ \cP_\perp^2}  \cO_{s \perp}^{j_nA\mu}  -\cO_{n\mu}^{i A} \frac{i \bn \cdot \partial_s \, in\cdot \partial_{us}}{\cP_\perp^4} \cO_s^{j_n A\mu} \bigg)\,.
\end{align}
The second category follows directly from keeping subleading terms in the expansion of the gluon propagator. In particular, for general kinematics where we have both an $n$ and $\bn$-collinear sector this expansion amounts to extending the Glauber potential as
\begin{align}\label{eq:pperpexp}
	\frac{1}{\cP_\perp^2} \longrightarrow\frac{1}{\cP_\perp^2} - \frac{i \bn \cdot \partial_s i n \cdot \partial_{us}}{\cP_\perp^4}  - \frac{i n \cdot \partial_s i \bn \cdot \partial_{us}}{\cP_\perp^4} + \ldots \,.
\end{align}
In SCET, this connection follows from a combination of RPI-I and RPI-II symmetry.

For the first category of operators, we see that the soft operator that appears at subleading power is $\cO_{s \perp \mu}^{i A}$ which is the perpendicular component of $\cO_{s\mu}^{i A}$ of \Eq{eq:iain_ira_soft} i.e.
\begin{align}
	\cO_{s \perp}^{q_n A \mu} &= 4\pi \alpha_s \left\{  \bar \psi_s^{(n)} T^A \gamma_{\perp}^\mu \psi^{(n)}_s  \right \} \,, \\ \nn
	\cO_{s \perp}^{g_n A\mu} &= 4\pi \alpha_s if^{ABC}\left\{\frac{1}{2}\left[\cB^{(n)B\nu}_{s\perp}(\cP^\mu_\perp+\cP_\perp^{\mu\dagger})\cB^{(n)C}_{s\perp\nu}\right]-2\left[\cB^{(n)B\mu}_{s\perp}(\cP^\dagger_\perp-\cP_\perp)\cdot\cB^{(n)C}_{s\perp}\right]\right\}\,.
\end{align}
Note that $\cO_{s \perp \mu}^{i A}$ has the same power counting as $\cO_s^{i A}$, but because of RPI-III it couldn't appear in the leading power Lagrangian. Two new subleading power collinear operators, $\mathcal{O}^{q(1)A}_{n\mu}$ and $\mathcal{O}^{g(1)A}_{n\mu}$, appear.  $\cO_{n \mu}^{q (1) A }$ is a quark current made of one leading power collinear quark and its subleading part $\varphi_n$
\be\label{eq:On_mu_def}
\cO_{n \mu}^{q (1) A } = \bar\chi_n T^A\gamma_{\perp\mu} \varphi_n + \bar\varphi_n T^A\gamma_{\perp\mu} \chi_n\,.
\ee
Since the equation of motion relates the leading and subleading components of the collinear quark as
\be
\varphi_n = \frac{1}{\bn\cdot\cP}\left(\Sl{\cP}_\perp + g\Sl{\cB}_{n\perp}\right)\frac{\Sl{\bn}}{2}\chi_n\,,
\ee
we can rewrite $\cO_{n \mu}^{q (1) A }$ as
\be
\cO_{n \mu}^{q (1) A } = \bar\chi_n \left[\frac{\Sl{\bn}}{2}\left(\Sl{\cP}_\perp^\dagger + g\Sl{\cB}_{n\perp}\right)\frac{1}{\bn\cdot\cP^\dagger}\gamma_{\perp\mu} T^A+T^A\gamma_{\perp\mu}\frac{1}{\bn\cdot\cP}\left(\Sl{\cP}_\perp +g\Sl{\cB}_{n\perp}\right)\frac{\Sl{\bn}}{2}\right]\chi_n\,.
\ee
Here $\cO_{n \mu}^{q (1) A }$ is suppressed by $\lambda$ with respect to the leading power operator $\cO_n^{i A}$, and arises from the subleading component of the collinear quark.
The subleading power gluon operator $\cO_{n \mu}^{g (1) A }$ is given by
\be
\cO_{n \mu}^{g (1) A } =if^{ABC}\left(\frac{1}{2}[\cB^{B\nu}_{n\perp}(\cP^\mu_\perp+\cP_\perp^{\mu\dagger})\cB^{C}_{n\perp\nu}]-2[\cB^{B\mu}_{n\perp}(\cP^\dagger_\perp-\cP_\perp)\cdot\cB^C_{n\perp}]\right)\,,
\ee
which has the same structure as the leading power operator $\cO_n^{g A}$ with the substitution $\bn \cdot (\cP^\dagger + \cP) \to (\cP^\mu_\perp+\cP_\perp^{\mu\dagger})$ and an additional contraction that is missing in the leading power operator due to the fact that $ \bn \cdot \cB_n = 0$.

\paragraph{Pure hard-collinear $n$-$s$ operators}
Here we focus on the operators that are generated by integrating out hard-collinear modes.  The Lagrangian can be decomposed as
\begin{align}
\cL_{ns,\text{h-c}}^{(1)}=e^{-ix\cdot\cP}\sum_{i,j=q,g}\cO^{(1)}_{i_nj_s, \text{h-c}}\,.
\end{align}
The operator that contains two collinear quarks and two soft quarks comes from integrating out a hard-collinear gluon (see \app{qnqsqnqs} and \app{qnqbarsqsqbarn})
\begin{align}\label{eq:ops_hc1}
\cO^{(1)}_{q_nq_s, \text{h-c}}=2\pi\alpha_s&\left\{\bar\psi_s^{(n)}T^B\gamma_{\perp\mu}\chi_n\frac{2}{(in\cdot\partial_s)(\bn\cdot\cP)}\bar\chi_nT^B\gamma_{\perp}^\mu\psi_s^{(n)}\right.\,& \nn \\
&+\bar\psi_s^{(n)}T^B\gamma_{\perp\mu}\chi_n\frac{1}{(in\cdot\partial_s)(\bn\cdot\cP)}\bar\psi_s^{(n)} T^B\gamma_{\perp}^\mu\chi_n\, \nn \\
&+\left.\bar\chi_nT^B\gamma_{\perp\mu}\psi_s^{(n)}\frac{1}{(in\cdot\partial_s)(\bn\cdot\cP)}\bar\chi_n T^B\gamma_{\perp}^\mu\psi_s^{(n)}\right\}\,.
\end{align}
The second operator contains two collinear gluons and two soft gluons. It is from integrating out the hard-collinear gluon and the 4-gluon vertex in QCD (see \app{gngsgngs})
\begin{align}\label{eq:ops_hc2}
\cO^{(1)}_{g_ng_s, \text{h-c}}=2\pi\alpha_sif^{BCD}if^{BEF}&\left[(\cB^C_{n\perp}\cdot\cB^E_{n\perp})(\cB^{(n)D}_{s\perp}\cdot\cB^{(n)F}_{s\perp})\right.\, \nn \\
&+(\cB^C_{n\perp}\cdot\cB^{(n)D}_{s\perp})(\cB^E_{n\perp}\cdot\cB^{(n)F}_{s\perp})\, \nn \\
&+(\cB^C_{n\perp}\cdot\cB^{(n)E}_{s\perp})(\cB^{(n)D}_{s\perp}\cdot\cB^F_{n\perp})\, \nn \\
&+\left.(\cB^C_{n\perp}\cdot\cB^{(n)E}_{s\perp})(\cB^D_{n\perp}\cdot\cB^{(n)F}_{s\perp})\right]\,,
\end{align}
Finally, the operators that contain two gluons and two quarks are generated by integrating out the hard-collinear quarks (see \app{qngsqngs} and \app{qsgnqsgn}):
\begin{align}\label{eq:ops_hc3}
&\cO^{(1)}_{g_nq_s, \text{h-c}}=-4\pi\alpha_s\bar\psi_s^{(n)}\Sl{\cB}_{n\perp}\frac{\Sl{n}}{2in\cdot\partial_s}\Sl{\cB}_{n\perp}\psi_s^{(n)}\,, \\
&\cO^{(1)}_{q_ng_s, \text{h-c}}=-4\pi\alpha_s\bar\chi_{n}\Sl{\cB}^{(n)}_{s\perp}\frac{\Sl{\bar n}}{2\bn\cdot\cP}\Sl{\cB}^{(n)}_{s\perp}\chi_{n}\,.
\end{align}

\paragraph{Mixed hard-collinear-Glauber $n$-$s$ operators}
In this section we focus on operators that have both Glauber and non soft-Wilson line related hard-collinear propagators. This particular class of operators first appears at subleading power\footnote{Operators of this form can formally appear also at leading power but can be related to other operators via the use of the equation of motion, see for example $\cO_s^{AB} \supset n^\mu \bn^\nu \tilde{\cal{G}}_{\mu\nu}$.}. The Lagrangian for this peculiar class of contributions in the case of $n$-$s$ scattering is
\begin{align}
	\cL_{ns, \text{mix}}^{(1)} &= e^{-ix\cdot\cP}\sum_{i,j=q,g}\left\{-\cO^{i(1)B}_{n\mu}\frac{1}{\cP_\perp^2}\left[\frac{n^\nu}{in\cdot\partial_s}g\widetilde{\cB}^{(n)BC\mu}_{s\perp}\right]\cO^{j_nC}_{s\nu} \right.\, \nn \\
	&\qquad\quad\left.+ \cO_{n\mu}^{i(1)B}\frac{1}{\cP_\perp^2}if^{ABC}if^{CDE}\left(g\cB_{s\perp}^{(n)A}\cdot g\cB_{s\perp}^{(n)D}\right)g\cB^{(n)E\mu}_{s\perp}\right\}\, \nn \\
	&\quad+e^{-ix\cdot\cP}\sum_{i,j=q,g}\left\{-\cO^{i_n B}_{s\perp\mu}\frac{1}{\cP_\perp^2}\left[\frac{\bn^\nu}{\bn\cdot\cP}g\widetilde{\cB}^{BC\mu}_{n\perp}\right]\cO^{jC}_{n\nu}\right.\, \nn \\
	&\qquad\quad\left.+\cO_{s\perp\mu}^{i_n B}\frac{1}{\cP_\perp^2}if^{ABC}if^{CDE}\left(\cB^{A}_{n\perp}\cdot\cB^{D}_{n\perp}\right)g\cB^{E\mu}_{n\perp}\right\}\,.
\end{align}
The details of how these arise are given in \app{qnqsqnqsgs}-\ref{app:collineargluoninsert},
except for the operator on the last line which follows from the boost argument of \app{boostargument}.

	\subsubsection{$n$-$\bn$ (3 rapidity sector) operators }\label{sec:nbnEven}

In this section we list the operators mediating the scattering of $n$-$\bn$ particles at subleading power. If no soft fields are present, then an operator involving $n$ and $\bn$ fields mediates the interaction between particles which have the same virtualities and live in two regions that are well separated in rapidity. This is exactly the same situation encountered in \sec{nsEven} for $n$-$s$ scattering.
The relation between $n$-$s$ scattering and two rapidity $n$-$\bn$ scattering is simply a boost and a redefinition of the modes. Since no rapidity regulator is needed, at tree level the Wilson coefficients are independent of the rapidity. Therefore, we can obtain the operators for the two rapidity $n$-$\bn$ scattering from the $n$-$s$ ones derived in \sec{nsEven}. More details about this procedure are given in \app{boostargument}. 

The $\cO(\lambda)$ $n$-$\bn$ Lagrangian can be decomposed as
\begin{align}\label{eq:nnblambda}
	\cL^{(1)}_{n\bn} =  \cL^{(1)\RPIO}_{n\bn,G}+ \cL^{(1)}_{n\bn,G}  + \cL^{(1)}_{n\bn,qG} +\cL^{(1)}_{n\bn, \text{mix}} \,,
\end{align}
which contains contributions from Glauber modes (both gluons and quarks) and mixed hard-collinear-Glauber potentials. The RPI-0 terms $\cL^{(1)\RPIO}_{n\bn,G}$ were given in \eq{GlaubernbnRPI}. We describe the remaining terms in \eq{nnblambda} in detail below.

\paragraph{Subleading Glauber quark $n$-$\bn$ operators} The $\cO(\lambda)$ Glauber quark Lagrangian was discussed in \sec{review_glauber} and is given by \cite{Moult:2017xpp}
\begin{align}\label{eq:ops_regge_nsnbar}
\cL^{(1)}_{n\bn,qG} = \cL^{(1)}_{qG} = e^{-ix\cdot \cP} \sum\limits_{n,\bar n} \bar{\cO}_{\bar n} \frac{1}{\Sl{\cP}_\perp}  \cO^{\bn n}_s   \frac{1}{\Sl{\cP}_\perp} \cO_{n}  \,,
\end{align}
where the definitions of the constituent operators can be found in \eq{collinearqgn_def}.
\paragraph{Subleading Glauber gluon $n$-$\bn$ operators}
This term is given by (see \app{nsnbar_quark} and \app{gnqbarnbgnqbarnbgs}) 
\begin{align}\label{eq:Ops_Glauber_nnbs}
	\cL^{(1)}_{n\bn,G} = e^{-ix\cdot\cP}\sum_{n, \bn}\sum_{i,j=g,q} \bigg(&\cO_{n}^{i A\nu}  \frac{1}{\cP^2_\perp}  \cO_{s (n) \nu\mu}^{AB} \frac{1}{\cP^2_\perp} \cO_{\bn}^{j(1) B\mu} + \cO_{n}^{i(1)A\mu}  \frac{1}{\cP^2_\perp}  \cO_{s (\bn)\mu\nu}^{AB} \frac{1}{\cP^2_\perp} \cO_{\bn}^{jB\nu} \\&\nn + \cO_{n\mu}^{i A}  \frac{1}{\cP^2_\perp}  \cO_{s}^{AB (1)} \frac{1}{\cP^2_\perp} \cO_{\bn}^{j B\mu} -\cO_{n}^{i A\mu}\frac{i \bn \cdot \partial_s in\cdot\partial_{us}}{\cP_\perp^4}\cO_{s\mu\nu}^{AB}\frac{1}{\cP_\perp^2}\cO_\bn^{j B\nu} \\&\nn -\cO_{n}^{iA\mu}\frac{1}{\cP_\perp^2}\cO_{s\mu\nu}^{AB}\frac{i n \cdot \partial_s i\bn\cdot\partial_{us}}{\cP_\perp^4}\cO_\bn^{jB\nu} \bigg)\,.
\end{align}
The last two terms are of identical structure to the corresponding operators in $\cL^{(1)}_{ns,G}$ and again follow from a subleading power extension of the Glauber potential, see \eq{pperpexp}. The first two terms describe the interaction of a subleading quark/gluon current via a Glauber exchange. This can be seen either as the subleading correction to the collinear operator or as the 3 rapidity sector operator describing the exchange of $A_{G \perp}^\mu$ (note that the components of the Glauber gluon that generate the Glauber potential at leading power are the light cone ones). The soft operators $\cO_{s (n)}^{AB \nu\mu}$ and $\cO_{s (\bn)}^{AB \mu\nu}$ at the order we are working are
\begin{align}\label{eq:Gops_nsnbar}
	&\cO_{s (n)}^{AB \nu\mu} = -4\pi\alpha_s\bn^\nu\left[i n\cdot\partial_s g\widetilde{\cB}^{(n)\mu}_{s\perp}\cS^T_n\cS_\bn\right]^{AB}, \:\: \cO_{s (\bn)}^{AB \mu\nu} = 4\pi\alpha_sn^\nu\left[i \bn\cdot\partial_s \cS^T_n\cS_\bn g\widetilde{\cB}_{s\perp}^{(\bn)\mu}\right]^{AB}\,.
\end{align}
The above two operators can be obtained from each other if we swap $(n,A)\leftrightarrow (\bn, B)$. Indeed, after $(n,A)\leftrightarrow (\bn, B)$, the operator $\cO^{AB\nu\mu}_{s(n)}$ becomes
\begin{align}
	-\bn^\nu i n\cdot\partial_s \left(g\widetilde{\cB}^{(n)\mu}_{s\perp}\cS^T_n\cS_\bn\right)^{AB}&\rightarrow -n^\nu i\bn\cdot\partial_s\left(g\widetilde{\cB}^{(\bn)\mu}_{s\perp}\cS^T_\bn\cS_n\right)^{BA}\, \nn \\
	&=-n^\nu i\bn\cdot\partial_s\left(-gif^{BDC}\cB^{(\bn)C\mu}_{s\perp}(\cS^T_\bn\cS_n)^{DA}\right)\, \nn \\
	&=-n^\nu i\bn\cdot\partial_s\left(gif^{DBC}\cB^{(\bn)C\mu}_{s\perp}(\cS^T_n\cS_\bn)^{AD}\right)\, \nn \\
	&=n^\nu i\bn\cdot\partial_s\left(\cS^T_n\cS_\bn g\widetilde{\cB}^{(\bn)\mu}_{s\perp}\right)^{AB}\,,
\end{align}
which is exactly the second operator $\cO_{s (\bn)}^{AB \mu\nu}$. The third operator consists of a subleading power correction to the mid-rapidity soft operator given by
\begin{align}
	\cO_s^{AB(1)} = 4\pi \alpha_s (i\bn\cdot\partial_s \cS^T_n\cS_\bn in\cdot\partial_{us}
     + i\bn\cdot\partial_{us} \cS^T_n\cS_\bn in\cdot\partial_s)^{AB} \,.
\end{align}
As explained further in \mbox{\app{nsnbar_quark}}, this operator follows from an RPI completion in the leading power mid-rapidity soft operator. Finally we note that leading power operators $\cO^{iB}_{n\mu}$ acted on by $i n \cdot \partial_{us}$ can be eliminated from the operator basis using 
\begin{align}
	\frac{\bn^\mu}{2}in\cdot\partial_{us} \cO^{iB}_{n\mu} = - \cP_{\perp}^\mu  \cO_{n\mu}^{i(1)B}+ \ldots \,,
\end{align}
where the ellipses denote higher point terms with more than two building block fields. A proof of this relation is given in \app{nsnbar_quark}. Applying this relation, one can shift the contribution from $\cO_s^{AB(1)}$ into terms with a structure like the first two of \eq{Ops_Glauber_nnbs} where the subleading contribution is captured by the collinear sector operators $\cO^{i(1)A\mu}_n$ as
\begin{align}
	\cO_{n\mu}^{i A}  \frac{1}{\cP^2_\perp}  \cO_{s}^{AB (1)} \frac{1}{\cP^2_\perp} \cO_{\bn}^{j B\mu}=\:&\cO^{i(1)A}_{n\mu}\frac{1}{\cP_\perp^2}4\pi\alpha_sn^\nu(-i\bn\cdot\partial_s\cP_{\perp}^\mu\cS^T_n\cS_\bn)^{AB}\frac{1}{\cP_\perp^2}\cO_{\bn\nu}^{jB}\, \\
	&+\cO^{iA}_{n\nu}\frac{1}{\cP_\perp^2}4\pi\alpha_s\bn^\nu(-\cS^T_n\cS_\bn\cP_{\perp}^\mu in\cdot\partial_s)^{AB}\frac{1}{\cP_\perp^2}\cO_{\bn\mu}^{j(1)B}+ \ldots\,, \nn
\end{align}
where again the ellipses represent terms with more building blocks. 

\paragraph{Subleading mixed $n$-$\bn$ operators}
The contribution from the operators with both Glauber and hard-collinear non-localities reads
\begin{align}\label{eq:hc_nsnbar}
\cL^{(1)}_{n\bn, \text{mix}} &= \sum_{n, \bn}\sum_{i,j=g,q} \cL^{(1)ij}_{n\bn,\text{mix}} \nn\\&= e^{-ix\cdot\cP}\sum_{n, \bn}\sum_{i,j=g,q} \cO^{i(1)B\mu}_{n, \text{h-c}}\frac{1}{\cP_\perp^2}\cO^{jB}_{\bn\mu}+\cO^{iB}_{n\mu}\frac{1}{\cP_\perp^2}\cO^{j(1)B\mu}_{\bn, \text{h-c}}\,,
\end{align}
where the operator for the hard-collinear quark is (see \app{nsnbar_quark})
\begin{align}\label{eq:hc_nsnbar_quark}
\cO^{q(1)B\mu}_{n, \text{h-c}}=&-4\pi\alpha_s\left[\bar\chi_n (T^A T^B\gamma_{\perp\nu} \gamma_{\perp\rho} + T^B T^A\gamma_{\perp\rho} \gamma_{\perp\nu}) \frac{\Sl{\bn}}{2}\frac{1}{\bn\cdot\cP}\chi_n\right]\left[\frac{n^\mu\cP_\perp^\rho}{in\cdot\partial_s}g\cB_{s\perp}^{(n)A\nu}\right]\, \nn \\
&-8\pi\alpha_s\left[\bar\chi_n \left(\cP_{\perp\nu} T^BT^A - \cP^{\dagger}_{\perp\nu}T^AT^B\right) \frac{1}{\bn\cdot\cP}\frac{\Sl{\bn}}{2}\chi_n\right]\left[\frac{n^\mu}{in\cdot\partial_s}g\cB_{s\perp}^{(n)A\nu}\right]\, \nn \\
=&4\pi\alpha_s\left[\bar\chi_n(\cP_{\perp\nu}^\dagger+\cP_{\perp\nu})T^{C}\frac{\Sl{\bn}}{2\bar\cP}\chi_n\right]\left[\frac{if^{ABC}n^\mu}{in\cdot\partial_s}g\cB^{(n)A\nu}_{s\perp}\right]\, \nn \\
&-4\pi\alpha_s\bar\chi_ni\epsilon_{\perp\nu\rho}\frac{\Sl{\bn}}{2\bar\cP}\gamma^5T^{C}\chi_n\left[\frac{if^{ABC}\cP_{\perp}^\nu n^\mu}{in\cdot\partial_s}g\cB^{(n)A\rho}_{s\perp}\right]\, \nn \\
&+4\pi\alpha_s\bar\chi_n\frac{\Sl{\bn}}{2\bar\cP}\{T^A,T^B\}\chi_n\left[\frac{n^\mu}{in\cdot\partial_s}g\cB^{(n)A\nu}_{s\perp}\right]\cP_{\perp\nu}\,.
\end{align}
Here $\epsilon_\perp^{\mu\nu}\equiv\epsilon^{\mu\nu\alpha\beta}\bn_\alpha n_\beta/2$ with $\epsilon^{0123}=-1$, $\gamma^5=i\gamma^0\gamma^1\gamma^2\gamma^3$, and in the last line $\cP_{\perp\nu}$ acts on the $\bn$-collinear operator that follows it in \eq{hc_nsnbar}.
The gluon operator is (see \app{gnqbarnbgnqbarnbgs})
\begin{align}\label{eq:hc_nsnbar_gluon}
	\cO^{g(1)B\mu}_{n, \text{h-c}} = 4\pi\alpha_sif^{ABC}if^{DEC}&\left\{\cB^{A}_{n\perp\nu}\left[\cB^{D\nu}_{n\perp}\left(2\cP_\perp^\dagger-\cP_\perp\right)\cdot\left[\frac{n^\mu}{in\cdot\partial_s}g\cB^{(n)E}_{s\perp}\right]\right]\right.\, \nn \\
	&+\cB^{A}_{n\perp\nu}\left[\left[\frac{n^\mu}{in\cdot\partial_s}g\cB^{(n)E\nu}_{s\perp}\right]
   \Big( -2\cP_\perp^\dagger\cdot\cB^{D}_{n\perp}\Big)\right]\, \nn \\
	&\left.+\cB^{D}_{n\perp\nu}\left[\left[\frac{n^\mu}{in\cdot\partial_s}g\cB^{(n)E\nu}_{s\perp}\right]2\cP_\perp^\dagger\cdot\cB^{A}_{n\perp}\right]\right\}\,.
\end{align}
The operators $\cO^{j(1)\mu}_{\bn, \text{h-c}}$ for the $\bn$-collinear sector are the same as the above two operators, just with $n\leftrightarrow\bn$.

\section{Conclusions}\label{sec:conclusions}

In this paper we have determined the subleading power dynamic Lagrangians of \SCETII at $\cO(\lambdahalf)$ and $\cO(\lambda)$, including all operators with non-vanishing tree level matching coefficients for 4-point and 5-point interactions. Following the decomposition in \eq{Lagdecomp}, the results are organized by the number of rapidity sectors connected by each operator, distinguishing purely $n$-collinear, purely soft, 2 rapidity sector ($n$-$s$), and 3 rapidity sector ($n$-$s$-$\bn$) contributions.

The single rapidity sector Lagrangians $\cL^{(k)}_n$ and $\cL^{(k)}_s$ were derived in \sec{LagRPI0} by \RPIO completing the corresponding leading power Lagrangians, including the gauge fixing and ghost terms, for which we employed a spurion analysis. 
Since these terms are fixed by a symmetry of the EFT, their coefficients are exact to all orders in $\alpha_s$, and we have provided the operators up to $\cO(\lambda^2)$. 
The same \RPIO transformations also determine a subset of the 2 and 3 rapidity sector terms, given by the \RPIO completion of the leading power Glauber Lagrangian, while the remaining 2 and 3 rapidity sector Lagrangians are determined by tree level matching from QCD.

These Lagrangians exhibit several structures that have no analog in \SCETI or at leading power in \SCETII. 
Momentum conservation forces the interactions to start at 4-point, therefore correcting the dynamics of more than one EFT particle at a time. 
Operators arise at the fractional order $\cO(\lambdahalf)$, involving an odd number of soft quark fields. 
Most notably, at subleading power the operators can no longer be uniquely organized in terms of Glaubers or hard-collinear operators: in addition to interactions mediated by a single kind of potential, we found mixed operators containing two distinct potentials, including operators with both hard-collinear and Glauber non-localities as well as operators involving both a Glauber gluon and a Glauber quark potential, starting already at $\cO(\lambdahalf)$.

As a byproduct of our analysis, in \app{rescattering} we obtained new contributions to the subleading power \SCETI Lagrangian, namely subleading Glauber rescattering terms up to $\cO(\lambda_{\rm I}^2)$ and a new class of $\cO(\lambda_{\rm I}^2)$ process independent 
hard rescattering operators arising from integrating out hard propagators.

The most direct application of our results is to forward scattering at subleading power.
The 2 and 3 rapidity sector Lagrangians derived here directly extend the forward scattering sector of \SCETII beyond leading power, generalizing the Glauber gluon Lagrangian of \refcite{Rothstein:2016bsq} and the Glauber quark operators of \refcite{Moult:2017xpp}.
At leading power, the rapidity renormalization group evolution \cite{Chiu:2011qc,Chiu:2012ir} of these operators yields gluon and quark reggeization and the corresponding BFKL equations \cite{Rothstein:2016bsq,Moult:2017xpp}.
A natural next step is therefore the study of the renormalization of the operators derived here, and in particular of the anomalous dimensions of the Glauber, hard-collinear, and mixed operators under both the invariant mass and rapidity renormalization group evolution. 
This would extend the EFT approach to Regge dynamics beyond leading power, address the mixing between operators with different potentials, such as the mixed Glauber gluon--Glauber quark operator found at $\cO(\lambdahalf)$, and more broadly clarify the structure of rapidity divergences and factorization violation 
from power suppressed contributions.
In this context, it has also recently been noted that subleading Glauber operators play a crucial role in Glauber SCET for gravity in the super-Planckian regime \cite{Rothstein:2024nlq}.

For transverse momentum sensitive observables, such as the $q_T$ spectrum of color singlet production or the back-to-back limit of the energy-energy correlator, the impact of the Lagrangians derived here is instead deferred to higher orders in $\alpha_s$. 
Since momentum conservation forbids \SCETII operators with a single soft field, insertions of these Lagrangians in a process whose Born configuration contains only collinear partons require at least two soft partons, first arising in double real and real virtual contributions at NNLO, or purely virtual Glauber exchanges, which also enter only beyond the first non-trivial order since power corrections start with a real emission \cite{Moult:2016fqy}.
The situation is different when soft partons are already present at Born level, as in $B$ decays where the hard-collinear Lagrangian of \eq{ops_hc1} contributes at the first non-trivial order \cite{Mantry:2003uz}. 
The step required to systematically establish when and how these Lagrangian insertions enter the factorization of a given observable is the derivation of the radiative jet and soft functions of \SCETII, in analogy with the \SCETI analysis of \refcite{Moult:2019mog}. 
Additional ingredients, such as subleading power hard scattering operators in \SCETII, are constructed for the case of Higgs production in gluon fusion in the companion paper \cite{Chang:2026paper2}, where the $gq$ channel of the next-to-leading power Higgs $q_T$ spectrum is reproduced from \SCETII operators.

Finally, the matching coefficients presented here were determined at tree level. 
It would be interesting to extend the matching at loop level and investigate whether RPI-I and RPI-II transformations, which relate Lagrangians at different orders in the power counting \cite{Manohar:2002fd,Marcantonini:2008qn}, can be used to fix some of these coefficients to all orders in $\alpha_s$.

\begin{acknowledgments}
We used generative AI tools (Claude Opus 5.5 and Fable 5.2) to proofread the manuscript, to cross-check the internal consistency of typeset equations, and to confirm our results for Feynman diagrams in the Appendices.
We thank UC San Diego for hospitality while part of this work was being completed. We also thank the Erwin-Schrödinger International Institute for Mathematics and Physics at the University of Vienna for partial support during the Program ``New Paradigms for Harnessing Quantum Field Theory at Colliders'', July 27 – August 28, 2026. This work was supported in part by the Office of Nuclear Physics of the U.S. Department of Energy under the Grant No.~DE-SC0011090. CHC is supported by a Kadanoff fellowship at the University of Chicago.
\end{acknowledgments}

\appendix

\section{Matching calculations for subleading \SCETII Lagrangians}\label{app:matching}

In this appendix we present the matching calculations that yield the subleading power \SCETII operators presented in \sec{lagrangians}. The relevant processes are organized as follows: in \app{matching_ns} we match for operators with a soft field in the initial state, in \app{numberchanging} we match for collinear fermion number changing operators, and finally in \app{matching_nsnbar} we obtain the 3 rapidity sector operators. To denote different momentum transfer variables, we will make frequent use of the notation $q = p_2 - p_3$, $q_u = p_2 - p_4$, and $q_s = p_1 + p_2$. We note that when an amplitude is denoted as evaluated at an order $\cO{(\lambda^k)}$ in the below calculations, the power $k$ refers to the power associated with inserting the corresponding Lagrangian operator, including the appropriate subtractions for the measure, see \sec{powercounting} for discussion. We also note that in carrying out the matching, we choose the momenta of the external partons to be purely label. Of course, residual components are needed to ensure momentum conservation to all orders in diagrams with a Glauber exchange. 
However, any term from such a subleading momentum piece will either be captured by the RPI-0 operators in \sec{GlauberRPI} or cancelled by the expansion of polarization vectors in the gluon case, or by a spinor expansion in the quark case (see~\sec{RPI0} and~\cite{Chang:2026paper2} for discussion).  For simplicity, we will therefore neglect explicitly writing such terms in the matching below. 
We follow the convention of~\cite{Rothstein:2016bsq,Moult:2017xpp}, in which the operators of \sec{review_glauber} are written. For example, this means that the label momentum operator $\cP^\mu$ returns the total momentum annihilated by the fields it acts on, i.e.\ $+p$ for a field annihilating an incoming particle of momentum $p$, and $-p$ for a field creating an outgoing particle.

\subsection{Scattering involving soft \& collinear initial states}\label{app:matching_ns}

In this section, we consider the matching calculation when there are soft external states. Note that since there are only two rapidity sectors, we expect that the Wilson line structure for the soft gluons is $\cB^{(n)\mu}_{s\perp}$, which has the expansion
\begin{align}
\cB^{(n)\mu}_{s\perp}=A_{s\perp}^\mu-\frac{n\cdot A_s}{n\cdot p}p_{\perp}^\mu+...\,,
\end{align}
where the dots represent terms with multiple gluon fields. Therefore, in the following calculation, we ignore all the $n\cdot\epsilon_s$ components as they are fixed by the gauge invariant structure of $\cB_{s\perp}^{n\mu}$. Using the on-shell relation $p_s \cdot \epsilon_s = 0$ we choose to eliminate $\bn \cdot \epsilon_s$ as
\begin{align}
	\bn\cdot\epsilon_s\to-\frac{2p_{\perp}\cdot\epsilon_{s\perp}}{n\cdot p}\,,
\end{align}
such that we only need to keep the perpendicular terms $\epsilon_{s\perp}^\mu$.
Similarly, for the collinear gluons we have
\begin{align}
\cB^{\mu}_{n\perp}=A_{n\perp}^\mu-\frac{\bn\cdot A_n}{\bn\cdot p}p_{\perp}^\mu+...\,,
\end{align}
and hence for the collinear gluons, we will ignore $\bn\cdot\epsilon_n$ terms and use the on-shell relation $p\cdot\epsilon_n=0$ to eliminate $n\cdot\epsilon_n$ and then consider only the perpendicular polarization component.

\subsubsection{$(q)_n(g)_s\rightarrow(q)_n(g)_s$}\label{app:qngsqngs}
For the process $(q)_n(g)_s\rightarrow(q)_n(g)_s$, which involves two collinear quarks and two soft gluons, there are three full theory diagrams that can contribute at the $\cO(\lambda)$ power 
\begin{align}
\left. \fd{2.5cm}{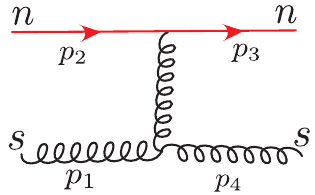}\right|_{\cO(\lambda)} &=-2ig^2\bar u_n(3)\frac{\Sl{\bar n}}{2}T^Bu_n(2)\frac{(n\cdot q)(\bar n\cdot q)}{(q_\perp^2)^2}if^{BA_4A_1}\epsilon^*_{4\perp}\cdot\epsilon_{1\perp}n\cdot p_1 \nn \\
&-ig^2\bar u_n(3)T^B(\frac{\Sl{\bn}}{2}\frac{\Sl{p}_{3\perp}}{\bn\cdot p_3}\gamma_{\perp\mu}+\gamma_{\perp\mu}\frac{\Sl{p}_{2\perp}}{\bn\cdot p_2}\frac{\Sl{\bn}}{2})u_n(2)\frac{1}{q_\perp^2}if^{BA_4A_1}\, \nn \\
&\times(\epsilon_{4\perp}^{*\mu}(2p_{4\perp}-2p_{1\perp})\cdot\epsilon_{1\perp}+\epsilon_{1\perp}^\mu(2p_{1\perp}-2p_{4\perp})\cdot\epsilon_{4\perp}^*-\epsilon^*_{4\perp}\cdot\epsilon_{1\perp}(p_{1\perp}^\mu+p_{4\perp}^\mu))\,, \nn \\
\left. \fd{2.5cm}{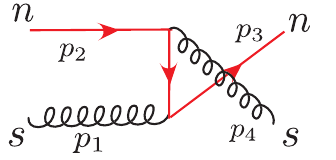}\right|_{\cO(\lambda)} &=-ig^2\bar u_n(3)T^{A_1}T^{A_4}\Sl{\epsilon}_{1\perp}\frac{n\cdot q_u\frac{\Sl{\bar n}}{2}}{(n\cdot q_u)(\bar n\cdot q_u)}\Sl{\epsilon}^*_{4\perp}u_n(2)\,, \nn \\
\left. \fd{2.5cm}{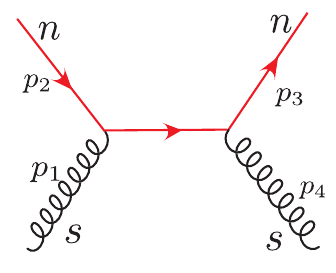}\right|_{\cO(\lambda)} &=-ig^2\bar u_n(3)T^{A_4}T^{A_1}\Sl{\epsilon}^*_{4\perp}\frac{n\cdot q_s\frac{\Sl{\bar n}}{2}}{(n\cdot q_s)(\bar n\cdot q_s)}\Sl{\epsilon}_{1\perp}u_n(2)\,.
\end{align}
The second and third diagrams can be reproduced by the following hard-collinear operator
\begin{align}\label{eq:ops_qgns1}
-4\pi\alpha_s\bar\chi_{n}\Sl{\cB}^{(n)}_{s\perp}\frac{\Sl{\bar n}}{2\bar\cP}\Sl{\cB}^{(n)}_{s\perp}\chi_{n}\,.
\end{align}
Also, the first diagram is reproduced by two Glauber operators: 
\begin{align}\label{eq:ops_qgns2}
-&\cO^{qB}_{n\mu}\frac{i\bn\cdot\partial_sin\cdot\partial_{us}}{(\cP_\perp^2)^2}\cO^{g_nB\mu}_s\,,%
\, \nn \\
&\cO^{q(1)B}_{n\mu}\frac{1}{\cP_\perp^2}\cO^{g_n B\mu}_{s\perp}\,.
\end{align}
Finally, the Feynman rule for the operators is given by
\begin{align}
\fd{2.5cm}{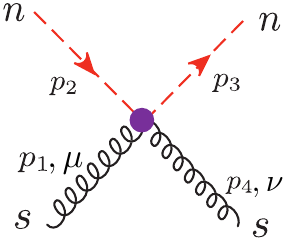}=
&-ig^2T^{A_1}T^{A_4}\left(\gamma_\perp^\mu-\frac{n^\mu}{n\cdot p_1}\Sl{p}_{1\perp}\right)\frac{\Sl{\bn}}{2\bar n\cdot p_2}\left(\gamma_{\perp}^\nu-\frac{n^\nu}{n\cdot p_4}\Sl{p}_{4\perp}\right)+(1\leftrightarrow4)\, \nn \\
&-2ig^2T^{B}\frac{\Sl{\bn}}{2}\frac{n\cdot (p_2-p_3)\bar n\cdot(p_4-p_1)}{(p_{2\perp}-p_{3\perp})^4}if^{BA_4A_1}\, \nn \\
&\left(g^{\mu\nu}_\perp-\frac{n^\mu p_{1\perp}^\nu}{n\cdot p_1}-\frac{n^\nu p_{4\perp}^\mu}{n\cdot p_4}+\frac{n^\mu n^\nu p_{1\perp}\cdot p_{4\perp}}{n\cdot p_1 n\cdot p_4}\right)n\cdot p_1\, \nn \\
&+ig^2T^B(\frac{\Sl{\bn}}{2}\frac{\Sl{p}_{3\perp}}{\bn\cdot p_3}\gamma_{\perp\lambda}+\gamma_{\perp\lambda}\frac{\Sl{p}_{2\perp}}{\bn\cdot p_2}\frac{\Sl{\bn}}{2})\frac{1}{(p_{4\perp}-p_{1\perp})^2}if^{BA_4A_1}\, \nn \\
&\left[(p_{1\perp}^\lambda+p_{4\perp}^\lambda)\left(g^{\mu\nu}_\perp-\frac{n^\mu p_{1\perp}^\nu}{n\cdot p_1}-\frac{n^\nu p_{4\perp}^\mu}{n\cdot p_4}+\frac{n^\mu n^\nu p_{1\perp}\cdot p_{4\perp}}{n\cdot p_1 n\cdot p_4}\right)\right.\, \nn \\
&\left.-2\left(g_\perp^{\nu\lambda}-\frac{n^\nu p_{4\perp}^\lambda}{n\cdot p_4}\right)\left((p_{4\perp}-p_{1\perp})^\mu-\frac{n^\mu(p_{4\perp}-p_{1\perp})\cdot p_{1\perp}}{n\cdot p_1}\right)\right.\, \nn \\
&\left.-2\left(g_\perp^{\mu\lambda}-\frac{n^\mu p_{1\perp}^\lambda}{n\cdot p_1}\right)\left((p_{1\perp}-p_{4\perp})^\nu-\frac{n^\nu(p_{1\perp}-p_{4\perp})\cdot p_{4\perp}}{n\cdot p_4}\right)\right]\,.
\end{align}

\subsubsection{$(q)_n(g)_s\rightarrow(q)_s(g)_n$}\label{app:Glauberquark}
In this case, the lowest non-vanishing power is at $\cO(\lambda^{1/2})$, and the full theory diagram is
\begin{align}
\left. \fd{2.5cm}{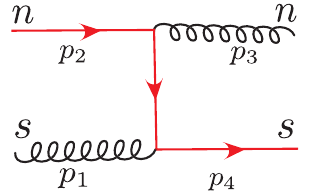}\right|_{\cO(\lambda^{1/2})}&=i\bar u_s(4)T^{A_1}\Sl{\epsilon}_{1\perp}\frac{-g^2\Sl{q}_\perp}{q_\perp^2}T^{A_3}\Sl{\epsilon}^*_{3\perp}u_n(2)\,,
\end{align}
which can be reproduced by the operator
\begin{align}\label{eq:ops_onehalfpower1}
\bar\psi_s^{(n)}\Sl{\cB}^{(n)}_{s\perp}\frac{-4\pi\alpha_s}{\Sl{\cP}_\perp}\Sl{\cB}_{n\perp}\chi_n\,.
\end{align}
The Feynman rule for this operator is given by
\begin{align}
&\fd{2.5cm}{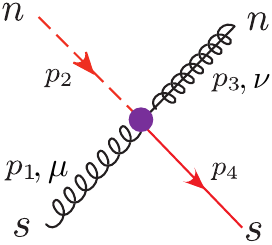}\, \nn \\
&=-ig^2T^{A_1}T^{A_3}\left(\gamma^\mu_\perp-\frac{n^\mu}{n\cdot p_1}\Sl{p}_{1\perp}\right)\frac{1}{\Sl{p}_{4\perp}-\Sl{p}_{1\perp}}\left(\gamma^\nu_\perp-\frac{\bn^\nu}{\bn\cdot p_3}\Sl{p}_{3\perp}\right)\,.
\end{align}
By Hermiticity, we also have the following operator:
\begin{align}\label{eq:ops_onehalfpower2}
\bar\chi_n\Sl{\cB}_{n\perp}\frac{-4\pi\alpha_s}{\Sl{\cP}_\perp}\Sl{\cB}^{(n)}_{s\perp}\psi_s^{(n)}\,.
\end{align}

\subsubsection{$(q)_s(g)_n\rightarrow (q)_s(g)_n$}\label{app:qsgnqsgn}

There are three full theory diagrams for this process, and their $\cO(\lambda)$ terms are 
\begin{align}
\left. \fd{2.5cm}{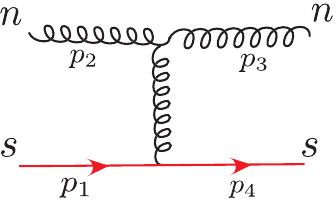}\right|_{\cO(\lambda)}&=\bar u_s(4)igT^B\gamma_{\perp\mu}u_s(1)\frac{-i}{q_\perp^2}gf^{BA_3A_2}\, \nn \\
&(\epsilon^{*\mu}_{3\perp}(2p_{3\perp}-2p_{2\perp})\cdot\epsilon_{2\perp}+\epsilon_{2\perp}^\mu(2p_{2\perp}-2p_{3\perp})\cdot\epsilon^*_{3\perp}-\epsilon^*_{3\perp}\cdot\epsilon_{2\perp}(p_{2\perp}^\mu+p_{3\perp}^\mu))\, 
\nn \\
&+\bar u_s(4)igT^B\frac{\Sl{n}}{2}u_s(1)\frac{-i(n\cdot q)(\bn\cdot q)}{(q_\perp^2)^2}gf^{BA_3A_2}\epsilon^*_{3\perp}\cdot\epsilon_{2\perp}\bn\cdot(p_2+p_3)\,, 
\nn \\
\left. \fd{2.5cm}{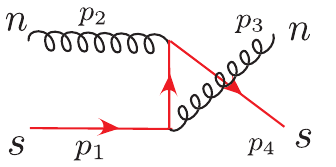}\right|_{\cO(\lambda)} &= +  ig^2\bar u_s(4)T^{A_2}\Sl{\epsilon}_{2\perp}\frac{\bn\cdot q_u\frac{\Sl{n}}{2}}{(n\cdot q_u)(\bn\cdot q_u)}T^{A_3}\Sl{\epsilon}_{3\perp}^*u_s(1)\,, 
\nn \\
\left. \fd{2.5cm}{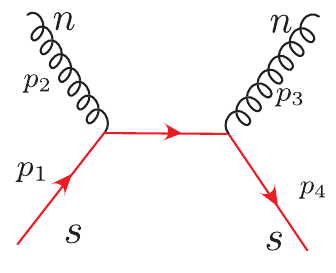}\right|_{\cO(\lambda)} &=-ig^2\bar u_s(4)T^{A_3}\Sl{\epsilon}_{3\perp}^*\frac{\bn\cdot q_s\frac{\Sl{n}}{2}}{(n\cdot q_s)(\bn\cdot q_s)}T^{A_2}\Sl{\epsilon}_{2\perp}u_s(1)\,.
\end{align}
The first diagram is reproduced by the operators:
\begin{align}
&\cO^{g(1)B}_{n\mu}\frac{1}{\cP_\perp^2}\cO^{q_nB\mu}_{s\perp}\,, \nn \\
-&\cO^{gB}_{n\mu}\frac{i\bn\cdot\partial_s i n\cdot\partial_{us}}{(\cP_\perp^2)^2}\cO^{q_nB\mu}_s\,.
\end{align}
Also, the second and the third diagrams can be reproduced by the operator 
\begin{align}
-\bar\psi_s^{(n)}\Sl{\cB}_{n\perp}\frac{4\pi\alpha_s\frac{\Sl{n}}{2}}{i n\cdot\partial_s} \Sl{\cB}_{n\perp}\psi_s^{(n)}\,.
\end{align}
The Feynman rule of the operators is
\begin{align}
\fd{2.5cm}{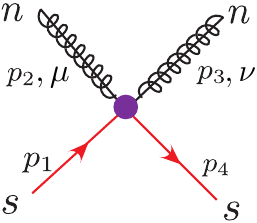}=
&-ig^2T^{A_2}T^{A_3}\left(\gamma^\mu_\perp-\frac{\bn^\mu}{\bn\cdot p_2}\Sl{p}_{2\perp}\right)\frac{\Sl{n}}{2n\cdot p_1}\left(\gamma^\nu_\perp-\frac{\bn^\nu}{\bn\cdot p_3}\Sl{p}_{3\perp}\right)+(2\leftrightarrow 3)\, 
\nn \\
&-2ig^2T^B\frac{\Sl{n}}{2}\frac{n\cdot (p_2-p_3)\bn\cdot (p_4-p_1)}{(p_{2\perp}-p_{3\perp})^4}if^{BA_3A_2}\, 
\nn \\
&\times \left(g_\perp^{\mu\nu}-\frac{\bn^\mu p_{2\perp}^\nu}{\bn\cdot p_2}-\frac{\bn^\nu p_{3\perp}^\mu}{\bn\cdot p_3}+\frac{\bn^\mu\bn^\nu p_{2\perp}\cdot p_{3\perp}}{\bn\cdot p_2\bn\cdot p_3}\right)\bn\cdot p_2\, 
\nn \\
&+ig^2T^B\gamma_{\perp\lambda}\frac{1}{(p_{2\perp}-p_{3\perp})^2}if^{BA_3A_2}\, 
\nn \\
&\times \left[(p_{2\perp}^\lambda+p_{3\perp}^\lambda)\left(g^{\mu\nu}_\perp-\frac{\bn^\mu p_{2\perp}^\nu}{\bn\cdot p_2}-\frac{\bn^\nu p_{3\perp}^\mu}{\bn\cdot p_3}+\frac{\bn^\mu \bn^\nu p_{2\perp}\cdot p_{3\perp}}{\bn\cdot p_2 \bn\cdot p_3}\right)\right.\, 
\nn \\
&\left.-2\left(g_\perp^{\nu\lambda}-\frac{\bn^\nu p_{3\perp}^\lambda}{\bn\cdot p_3}\right)\left((p_{3\perp}-p_{2\perp})^\mu-\frac{\bn^\mu(p_{3\perp}-p_{2\perp})\cdot p_{2\perp}}{\bn\cdot p_2}\right)\right.\, \nn \\
&\left.-2\left(g_\perp^{\mu\lambda}-\frac{\bn^\mu p_{2\perp}^\lambda}{\bn\cdot p_2}\right)\left((p_{2\perp}-p_{3\perp})^\nu-\frac{\bn^\nu(p_{2\perp}-p_{3\perp})\cdot p_{3\perp}}{\bn\cdot p_3}\right)\right]\,.
\end{align}

\subsubsection{$(q)_n(q)_{s}\rightarrow (q)_n(q)_{s}$}\label{app:qnqsqnqs}

There are two full theory diagrams for this process:
\begin{align}
\left. \fd{2.5cm}{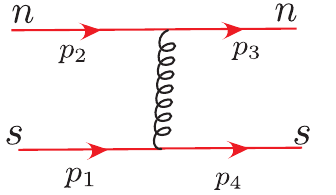}\right|_{\cO(\lambda)} &=-2ig^2\bar u_n(3)T^A\frac{\Sl{\bn}}{2}u_n(2)\frac{(n\cdot q)(\bn\cdot q)}{(q_\perp^2)^2}\bar u_s(4)T^A\frac{\Sl{n}}{2}u_s(1)\, \nn \\
&+ig^2\bar u_n(3)T^A \bigg(\frac{\Sl{\bn}}{2}\frac{\Sl{p}_{3\perp}}{\bn\cdot p_3}\gamma^\mu_\perp+\gamma^\mu_\perp\frac{\Sl{p}_{2\perp}}{\bn\cdot p_2}\frac{\Sl{\bn}}{2}\bigg)u_n(2)\frac{1}{q^2_\perp}\bar u_s(4)T^A\gamma_{\mu\perp}u_s(1)\,, \nn \\
\left. \fd{2.5cm}{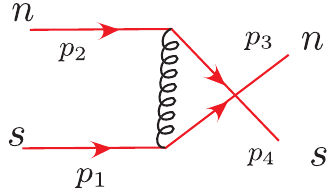}\right|_{\cO(\lambda)} &=
  -  ig^2\bar u_s(4)T^A\gamma^\mu_\perp u_n(2)\frac{1}{(n\cdot q_u)(\bn\cdot q_u)}\bar u_n(3)T^A\gamma_{\mu\perp}u_s(1)\,.
\end{align}
The first diagram is reproduced by the operators
\begin{align}\label{eq:ops_qnqs1}
-&\cO^{qB}_{n\mu}\frac{i\bn\cdot\partial_s i n\cdot\partial_{us}}{(\cP_\perp^2)^2}\cO^{q_nB\mu}_s\,, \nn \\
&\cO^{q(1)B}_{n\mu}\frac{1}{\cP_\perp^2}\cO^{q_nB\mu}_{s\perp}\,.
\end{align}
For the second diagram, the operator is given by
\begin{align}\label{eq:ops_qnqs2}
\bar\psi_s^{(n)}T^B\gamma_{\perp\mu}\chi_n\frac{4\pi\alpha_s}{(i n\cdot\partial_s)(\bn\cdot\cP)}\bar\chi_nT^B\gamma_{\perp}^\mu\psi_s^{(n)}\,,
\end{align}
and the Feynman rule is given by ($i, j, k, l$ are spinor indices, and $\alpha, \beta, \gamma , \delta$ are color indices):
\begin{align}
\fd{2.5cm}{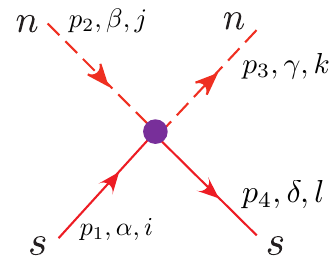}=
&-2ig^2T^B_{\gamma\beta}\frac{\Sl{\bn}_{kj}}{2}\frac{n\cdot (p_2-p_3)\bn\cdot (p_4-p_1)}{(p_{2\perp}-p_{3\perp})^4}T^B_{\delta\alpha}\frac{\Sl{n}_{li}}{2}\, \nn \\
&+ig^2T^B_{\gamma\beta}\left(\frac{\Sl{\bn}}{2}\frac{\Sl{p}_{3\perp}}{\bn\cdot p_3}\gamma_{\perp\mu}+\gamma_{\perp\mu}\frac{\Sl{p}_{2\perp}}{\bn\cdot p_2}\frac{\Sl{\bn}}{2}\right)_{kj}\frac{1}{(p_{4\perp}-p_{1\perp})^2}T^B_{\delta\alpha}\gamma^\mu_{\perp li}\, \nn \\
&+ ig^2T^B_{\delta \beta}\gamma_{\perp\mu lj}\frac{1}{n\cdot p_1\bn\cdot p_2}T^B_{\gamma\alpha}\gamma^\mu_{\perp ki}\,.
\end{align}

\subsubsection{$(q)_n(\bar q)_{s}\rightarrow (q)_{s}(\bar q)_{n}$}\label{app:qnqbarsqsqbarn}
Similar to the previous case, there are two full theory diagrams:
\begin{align}
\left. \fd{2.5cm}{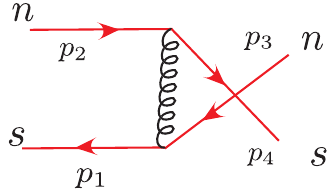}\right|_{\cO(\lambda)} &=
   -  ig^2\bar u_s(4)T^A\gamma^\mu_\perp u_n(2)\frac{1}{(n\cdot q_u)(\bn\cdot q_u)}\bar v_s(1)T^A\gamma_{\mu\perp}v_n(3)\,, \nn \\
\left. \fd{2.5cm}{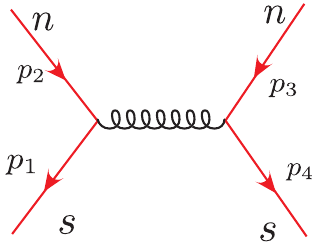}\right|_{\cO(\lambda)} &=ig^2\bar u_s(4)T^A\gamma^\mu_\perp v_n(3)\frac{1}{(n\cdot q_s)(\bn\cdot q_s)}\bar v_s(1)T^A\gamma_{\mu\perp} u_n(2)\,,
\end{align}
and they are reproduced by the operator
\begin{align}
\bar\psi_s^{(n)}T^B\gamma^\mu_\perp\chi_n\frac{2\pi\alpha_s}{(i n\cdot\partial_s)(\bn\cdot\cP)}\bar\psi_s^{(n)}T^B\gamma_{\perp\mu}\chi_n\,,
\end{align}
with the Feynman rule ($i, j, k, l$ are spinor indices, and $\alpha, \beta, \gamma , \delta$ are color indices): 
\begin{align}
&\fd{2.5cm}{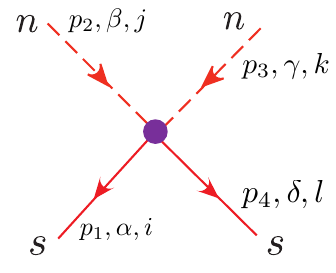}=
ig^2T^B_{\delta\gamma}\gamma^\mu_{\perp lk}\frac{1}{n\cdot p_1\bn\cdot p_2}T^B_{\alpha\beta}\gamma_{\perp\mu ij}+ig^2T^B_{\delta\beta}\gamma^\mu_{\perp lj}\frac{1}{n\cdot p_1\bn\cdot p_2}T^B_{\alpha\gamma}\gamma_{\perp\mu ik}\,.
\end{align}
Moreover, by Hermiticity we should also have the following operator:
\begin{align}
\bar\chi_nT^B\gamma^\mu_\perp\psi_s^{(n)}\frac{2\pi\alpha_s}{(i n\cdot\partial_s)(\bn\cdot\cP)}\bar\chi_nT^B\gamma_{\perp\mu}\psi_s^{(n)}\,.
 \end{align}
 
\subsubsection{$(g)_n(g)_s\to (g)_n (g)_s$}\label{app:gngsgngs}

Since we have argued that it suffices to use the building blocks $\cB_{n\perp}$ and $\cB_{s(n)\perp}$, we can carry out the matching calculation with only external $\perp$ polarized gluons to determine these operators. (Here the \SCETI to \SCETII matching method makes clear that the Wilson lines in the soft operator involve $S_n$.)
Keeping only these polarizations for this process, there are four full theory diagrams: 
\begin{align}
\left. \fd{2.5cm}{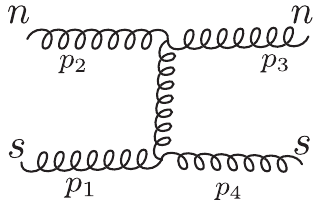}\right|_{\cO(\lambda)} &=-if^{BA_3A_2}f^{BA_4A_1}\frac{g^2}{q_\perp^2}\, \nn \\
&\hspace{-2cm}\times [(\epsilon^*_{3\perp}\cdot\epsilon^*_{4\perp})(2(p_{3\perp}-p_{2\perp})\cdot\epsilon_{2\perp})(2(p_{4\perp}-p_{1\perp})\cdot\epsilon_{1\perp})+(2\leftrightarrow3) + (1\leftrightarrow4) + (2\leftrightarrow3,1\leftrightarrow4)\, 
\nn \\
&\hspace{-2cm}-\epsilon^*_{3\perp}\cdot(p_{4\perp}+p_{1\perp})(\epsilon^*_{4\perp}\cdot\epsilon_{1\perp})(2(p_{3\perp}-p_{2\perp})\cdot\epsilon_{2\perp})+(2\leftrightarrow3)\, 
\nn \\
&\hspace{-2cm}-\epsilon^*_{4\perp}\cdot(p_{2\perp}+p_{3\perp})(\epsilon^*_{3\perp}\cdot\epsilon_{2\perp})(2(p_{4\perp}-p_{1\perp})\cdot\epsilon_{1\perp})+(1\leftrightarrow4)\, 
\nn \\
&\hspace{-2cm}+
(\epsilon^*_{3\perp}\cdot\epsilon_{2\perp})(\epsilon^*_{4\perp}\cdot\epsilon_{1\perp})(p_{2\perp}+p_{3\perp})\cdot(p_{4\perp}+p_{1\perp})]\, \nn \\
&\hspace{-2cm}+if^{BA_3A_2}f^{BA_4A_1}\frac{g^2(n\cdot q)(\bn\cdot q)}{(q_\perp^2)^2}(\epsilon^*_{3\perp}\cdot\epsilon_{2\perp})(\epsilon^*_{4\perp}\cdot\epsilon_{1\perp})\frac{\bn\cdot(p_2+p_3)n\cdot(p_1+p_4)}{2}\,, \nn \\
\left. \fd{2.5cm}{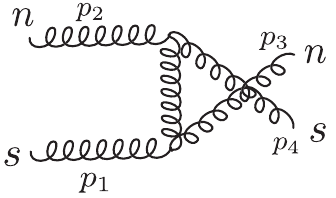}\right|_{\cO(\lambda)} &=-if^{BA_4A_2}f^{BA_3A_1}\frac{g^2}{(n\cdot q_u)(\bn\cdot q_u)}(\epsilon_{2\perp}\cdot\epsilon_{4\perp}^*)(\epsilon^*_{3\perp}\cdot\epsilon_{1\perp})\frac{\bn\cdot p_2n\cdot p_1+\bn\cdot p_3n\cdot p_4}{2}\,, \nn \\
\left. \fd{2.5cm}{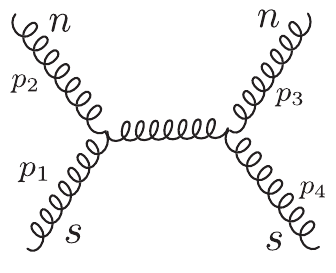}\right|_{\cO(\lambda)} &=if^{BA_2A_1}f^{BA_4A_3}\frac{g^2}{(n\cdot q_s)(\bn\cdot q_s)}(\epsilon_{2\perp}\cdot\epsilon_{1\perp})(\epsilon^*_{3\perp}\cdot\epsilon_{4\perp}^*)\frac{\bn\cdot p_2n\cdot p_4+\bn\cdot p_3n\cdot p_1}{2}\,, \nn \\
\left. \fd{2.5cm}{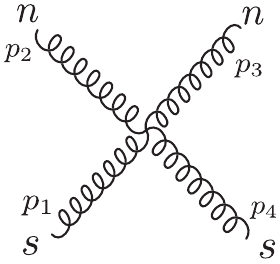}\right|_{\cO(\lambda)} &=-ig^2[f^{BA_2A_3}f^{BA_1A_4}(\epsilon_{2\perp}\cdot\epsilon_{1\perp}\epsilon^*_{3\perp}\cdot\epsilon^*_{4\perp}-\epsilon_{2\perp}\cdot\epsilon^*_{4\perp}\epsilon_{1\perp}\cdot\epsilon^*_{3\perp})\, \nn \\
&\qquad\quad 
+ f^{BA_2A_1}f^{BA_3A_4}(\epsilon_{2\perp}\cdot\epsilon^*_{3\perp}\epsilon_{1\perp}\cdot\epsilon^*_{4\perp}-\epsilon_{2\perp}\cdot\epsilon^*_{4\perp}\epsilon_{1\perp}\cdot\epsilon^*_{3\perp})\, \nn \\
&\qquad\quad 
+ f^{BA_2A_4}f^{BA_3A_1}(\epsilon_{2\perp}\cdot\epsilon^*_{3\perp}\epsilon_{1\perp}\cdot\epsilon^*_{4\perp}-\epsilon_{2\perp}\cdot\epsilon_{1\perp}\epsilon^*_{3\perp}\cdot\epsilon^*_{4\perp})]\,.
\end{align}
The first diagram is reproduced by the operators
\begin{align}
&\cO^{g(1)B\mu}_{n}\frac{1}{\cP_\perp^2}\cO^{g_nB}_{s\perp\mu}\,, \nn \\
-&\cO^{gB}_{n\mu}\frac{i\bn\cdot\partial_s i n\cdot\partial_{us}}{(\cP_\perp^2)^2}\cO^{g_nB\mu}_s\,.
\end{align}
The remaining three diagrams can be reproduced by
\begin{align}
&2\pi\alpha_s if^{BCD}if^{BEF}(\cB^C_{n\perp}\cdot\cB^D_{s(n)\perp})(\cB^E_{n\perp}\cdot\cB^F_{s(n)\perp})\,,
   \nn \\
&2\pi\alpha_s if^{BCD}if^{BEF}(\cB^C_{n\perp}\cdot\cB^E_{n\perp})(\cB^D_{s(n)\perp}\cdot\cB^F_{s(n)\perp})\,,
   \nn \\
&2\pi\alpha_s if^{BCD}if^{BEF}(\cB^C_{n\perp}\cdot\cB^E_{s(n)\perp})(\cB^D_{s(n)\perp}\cdot\cB^F_{n\perp})\,,
   \nn \\
&2\pi\alpha_s if^{BCD}if^{BEF}(\cB^C_{n\perp}\cdot\cB^E_{s(n)\perp})(\cB^D_{n\perp}\cdot\cB^F_{s(n)\perp})\,.
\end{align}

\subsubsection{Soft gluon insertion into $(q)_n(q)_s\to (q)_n (q)_s$}\label{app:qnqsqnqsgs}
In SCET, this process at subleading power can either be from the operators in the 5-point subleading Lagrangian or the T-product of the 4-point subleading Lagrangian and the leading power Lagrangian. Therefore, in order to obtain the subleading 5-point operators that contribute to this process, we have to calculate the difference between the QCD diagrams and the SCET T-products of subleading 4-point Lagrangian and the leading power Lagrangian. We will show the detailed calculation for this case. For other cases involving 5-point matching with 2 rapidity sectors, the calculation is similar.

For the process $(q)_n(q)_s\to (q)_n (qg)_s$, there are ten possible diagrams, and three of them are zero at $\cO(\lambda)$ power. In contrast with the previous sections, here we use $q_s = p_1 - p_4$ to denote the momentum transfer from the external soft lines, and choose $q = p_3 - p_2$ which has the opposite sign of the $q$ used in previous sections.
The diagrams with nonzero $\cO(\lambda)$ terms are
\begin{align}
\left. \fd{2.5cm}{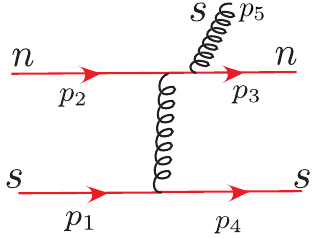}\right|_{\cO(\lambda)} 
\hspace{-0.3cm}
&=-2ig^3\bar u_n(3)T^{A_5}\frac{\Sl{\epsilon}^*_{5\perp}\Sl{p}_{5\perp}}{\bn\cdot p_3n\cdot p_5}T^B\frac{\Sl{\bn}}{2}u_n(2)\frac{1}{q_s^2}\bar u_s(4)T^B\frac{\Sl{n}}{2}u_s(1)\, \nn \\
&-2ig^3\bar u_n(3)T^{A_5}\frac{2p_{3\perp}\cdot\epsilon^*_{5\perp}}{\bn\cdot p_3n\cdot p_5}T^B\frac{\Sl{\bn}}{2}u_n(2)\frac{1}{q_s^2}\bar u_s(4)T^B\frac{\Sl{n}}{2}u_s(1)\, \nn \\
&-ig^3\bar u_n(3)T^{A_5}\frac{\Sl{\epsilon}^*_{5\perp}}{\bn\cdot p_3}T^B\frac{\Sl{\bn}}{2}\gamma_{\perp\mu}u_n(2)\frac{1}{q_s^2}\bar u_s(4)T^B\gamma_\perp^\mu u_s(1)\,, \nn \\
\left. \fd{2.5cm}{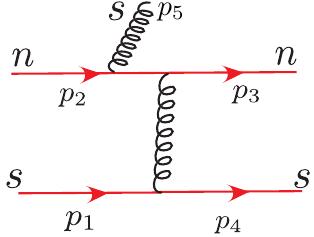}\right|_{\cO(\lambda)} 
\hspace{-0.3cm}
&=-2ig^3\bar u_n(3)T^{B}\frac{\Sl{\bn}}{2}\frac{\Sl{p}_{5\perp}\Sl{\epsilon}^*_{5\perp}}{\bn\cdot p_2n\cdot p_5}T^{A_5}u_n(2)\frac{1}{q_s^2}\bar u_s(4)T^B\frac{\Sl{n}}{2}u_s(1)\, \nn \\
&+2ig^3\bar u_n(3)T^{B}\frac{\Sl{\bn}}{2}\frac{2p_{2\perp}\cdot\epsilon^*_{5\perp}}{\bn\cdot p_2n\cdot p_5}T^{A_5}u_n(2)\frac{1}{q_s^2}\bar u_s(4)T^B\frac{\Sl{n}}{2}u_s(1)\, \nn \\
&-ig^3\bar u_n(3)T^{B}\gamma_{\perp\mu}\frac{\Sl{\bn}}{2}T^{A_5}\frac{\Sl{\epsilon}^*_{5\perp}}{\bn\cdot p_2}u_n(2)\frac{1}{q_s^2}\bar u_s(4)T^B\gamma_\perp^\mu u_s(1)\,, \nn \\
\left. \fd{2.5cm}{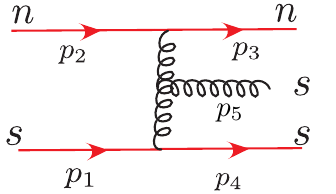}\right|_{\cO(\lambda)} 
\hspace{-0.3cm}
&=ig^3\bar u_n(3)T^{B_1}\frac{\Sl{\bn}}{2}u_n(2)\frac{(\bn\cdot q)(n\cdot q)}{(q_{\perp}^2)^2}if^{A_5B_1B_2}\epsilon_{5\perp}^{*\mu_2}\frac{2n\cdot p_5}{q_s^2}\bar u_s(4)T^{B_2}\gamma_{\perp\mu_2}u_s(1)\, \nn \\
&-2ig^3\bar u_n(3)T^{B_1}\frac{\Sl{\bn}}{2}u_n(2)\frac{(\bn\cdot q)(n\cdot q)}{(q_{\perp}^2)^2}if^{A_5B_1B_2}\frac{(q_{\perp}+q_{s\perp})\cdot\epsilon^*_{5\perp}}{q_s^2}\bar u_s(4)T^{B_2}\frac{\Sl{n}}{2}u_s(1)\, \nn \\
&+ig^3\bar u_n(3)T^{B_1}\frac{\Sl{\bn}}{2}\frac{\Sl{p}_{3\perp}}{\bn\cdot p_3}\gamma_{\perp\mu_1}u_n(2)\frac{1}{q_{\perp}^2}if^{A_5B_1B_2}\epsilon_{5\perp}^{*\mu_1}\frac{\bn\cdot p_5-\bn\cdot q}{q_s^2}\bar u_s(4)T^{B_2}\frac{\Sl{n}}{2}u_s(1)\, \nn \\
&+ig^3\bar u_n(3)T^{B_1}\gamma_{\perp\mu_1}\frac{\Sl{p}_{2\perp}}{\bn\cdot p_2}\frac{\Sl{\bn}}{2}u_n(2)\frac{1}{q_{\perp}^2}if^{A_5B_1B_2}\epsilon_{5\perp}^{*\mu_1}\frac{\bn\cdot p_5-\bn\cdot q}{q_s^2}\bar u_s(4)T^{B_2}\frac{\Sl{n}}{2}u_s(1)\, \nn \\
&+ig^3\bar u_n(3)T^{B_1}\frac{\Sl{\bn}}{2}\frac{\Sl{p}_{3\perp}}{\bn\cdot p_3}\gamma_{\perp\mu_1}u_n(2)\frac{1}{q_{\perp}^2}if^{A_5B_1B_2}\epsilon_{5\perp}^{*\mu_1}\frac{n\cdot p_5}{q_s^2}\bar u_s(4)T^{B_2}\frac{\Sl{\bn}}{2}u_s(1)\, \nn \\
&+ig^3\bar u_n(3)T^{B_1}\gamma_{\perp\mu_1}\frac{\Sl{p}_{2\perp}}{\bn\cdot p_2}\frac{\Sl{\bn}}{2}u_n(2)\frac{1}{q_{\perp}^2}if^{A_5B_1B_2}\epsilon_{5\perp}^{*\mu_1}\frac{n\cdot p_5}{q_s^2}\bar u_s(4)T^{B_2}\frac{\Sl{\bn}}{2}u_s(1)\, \nn \\
&+ig^3\bar u_n(3)T^{B_1}(\frac{\Sl{\bn}}{2}\frac{\Sl{p}_{3\perp}}{\bn\cdot p_3}\gamma_{\perp\mu_1}+\gamma_{\perp\mu_1}\frac{\Sl{p}_{2\perp}}{\bn\cdot p_2}\frac{\Sl{\bn}}{2})u_n(2)\frac{1}{q_{\perp}^2}if^{A_5B_1B_2}\frac{1}{q_s^2}\, \nn \\
&\times (\epsilon^{*\mu_1}_{5\perp}(p_5-q)^{\mu_2}+ g^{\mu_1\mu_2}(q_{\perp}+q_{s\perp})\cdot\epsilon^*_{5\perp}-\epsilon^{*\mu_2}_{5\perp}(q_s+p_5)^{\mu_1})\bar u_s(4)T^{B_2}\gamma_{\perp\mu_2}u_s(1)\,, \nn \\
\left. \fd{2.5cm}{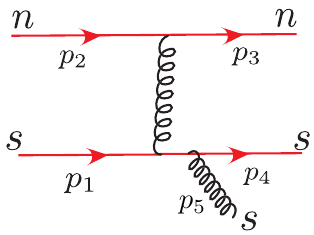}\right|_{\cO(\lambda)} 
\hspace{-0.3cm}
&=2ig^3\bar u_n(3)T^B\frac{\Sl{\bn}}{2}u_n(2)\frac{(n\!\cdot\! q)(\bn\cdot q)}{(q_\perp^2)^2}\bar u_s(4)T^{A_5}\Sl{\epsilon}^*_{5\perp}\frac{n\cdot(p_4\!+\!p_5)\frac{\Sl{\bn}}{2}+(\Sl{p}_{4\perp}\!\!+\Sl{p}_{5\perp})}{(p_4+p_5)^2}T^B\frac{\Sl{n}}{2}u_s(1)\, \nn \\
&-ig^3\bar u_n(3)T^B(\frac{\Sl{\bn}}{2}\frac{\Sl{p}_{3\perp}}{\bn\cdot p_3}\gamma_{\perp\mu}+\gamma_{\perp\mu}\frac{\Sl{p}_{2\perp}}{\bn\cdot p_2}\frac{\Sl{\bn}}{2})u_n(2)\frac{1}{q_\perp^2}\bar u_s(4)T^{A_5}\Sl{\epsilon}^*_{5\perp}\frac{\Sl{p}_4+\Sl{p}_5}{(p_4+p_5)^2}T^B\gamma^{\mu}_\perp u_s(1)\,, \nn \\
\left. \fd{2.5cm}{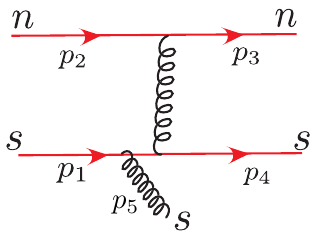}\right|_{\cO(\lambda)} 
\hspace{-0.3cm}
&=2ig^3\bar u_n(3)T^B\frac{\Sl{\bn}}{2}u_n(2)\frac{(n\cdot q)(\bn\cdot q)}{(q_\perp^2)^2}\bar u_s(4)T^B\frac{\Sl{n}}{2}\frac{n\cdot(p_1-p_5)\frac{\Sl{\bn}}{2}+(\Sl{p}_{1\perp}-\Sl{p}_{5\perp})}{(p_1-p_5)^2}T^{A_5}\Sl{\epsilon}^*_{5\perp}u_s(1)\, \nn \\
&-ig^3\bar u_n(3)T^B(\frac{\Sl{\bn}}{2}\frac{\Sl{p}_{3\perp}}{\bn\cdot p_3}\gamma_{\perp\mu}+\gamma_{\perp\mu}\frac{\Sl{p}_{2\perp}}{\bn\cdot p_2}\frac{\Sl{\bn}}{2})u_n(2)\frac{1}{q_\perp^2}\bar u_s(4)T^B\gamma^{\mu}_\perp\frac{\Sl{p}_1-\Sl{p}_5}{(p_1-p_5)^2}T^{A_5}\Sl{\epsilon}^*_{5\perp} u_s(1)\,, \nn \\
\left. \fd{2.5cm}{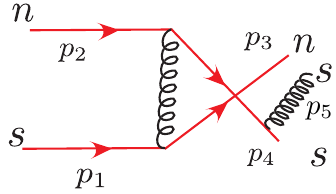}\right|_{\cO(\lambda)} 
\hspace{-0.3cm}
&=ig^3\bar u_s(4)T^{A_5}\Sl{\epsilon}^*_{5\perp}\frac{\Sl{p}_4+\Sl{p}_5}{(p_4+p_5)^2}T^B\gamma_{\perp\mu}u_n(2)\frac{1}{n\cdot(p_3-p_1)\,\bn\cdot(p_3-p_1)}\bar u_n(3)T^B\gamma_{\perp}^\mu u_s(1)\,, \nn \\
\left. \fd{2.5cm}{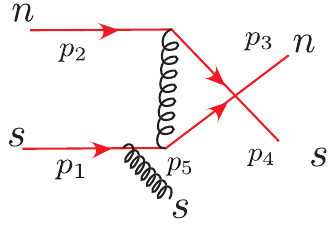}\right|_{\cO(\lambda)} 
\hspace{-0.3cm}
&=ig^3\bar u_s(4)T^B\gamma_{\perp}^\mu u_n(2)\frac{1}{n\cdot(p_2-p_4)\,\bn\cdot(p_2-p_4)}\bar u_n(3)T^B\gamma_{\perp\mu}\frac{\Sl{p}_1-\Sl{p}_5}{(p_1-p_5)^2}T^{A_5}\Sl{\epsilon}^*_{5\perp}u_s(1)\,.
\end{align}
Note that for brevity we have only given the $\epsilon_{5\perp}$ terms for diagrams 3-7. The full expression for diagram 3 after eliminating $\bn \cdot \epsilon_5$ with equation of motion is given in \eq{rewritten3}; diagrams 4-7 are directly captured by T-products in the EFT, see \eq{Tproducts}.
In the EFT, the possible T-products are:
\begin{align}
\fd{3.5cm}{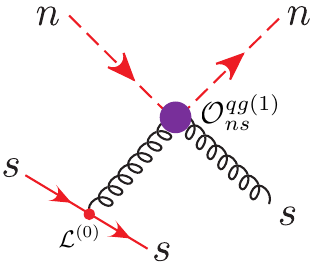}\quad
\fd{3.5cm}{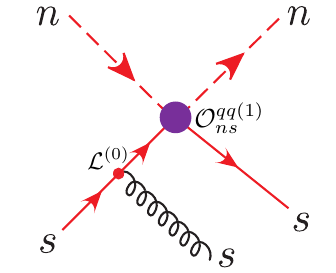}\quad
\fd{2.8cm}{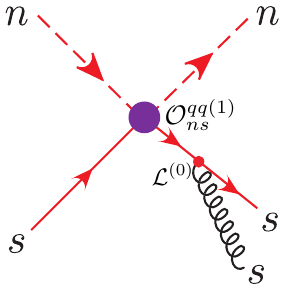}
\end{align}
$\cO^{qg(1)}_{ns}$ contains one hard-collinear operator and two Glauber operators (given by \eqs{ops_qgns1}{ops_qgns2}):
\begin{align}
\cO^{qg(1)}_{ns,\text{h-c}}=&-4\pi\alpha_s\bar\chi_{n}\Sl{\cB}^{(n)}_{s\perp}\frac{\Sl{\bar n}}{2\bar\cP}\Sl{\cB}^{(n)}_{s\perp}\chi_{n}\,, \nn \\
\cO^{qg(1)}_{ns,G1}=&-\cO^{qB}_{n\mu}\frac{i\bn\cdot\partial_sin\cdot\partial_{us}}{(\cP_\perp^2)^2}\cO^{g_nB\mu}_s\,, \nn \\
\cO^{qg(1)}_{ns,G2}=&\cO^{q(1)B}_{n\mu}\frac{1}{\cP_\perp^2}\cO^{g_nB\mu}_{s\perp}\,.
\end{align}
Similarly, $\cO^{qq(1)}_{ns}$ also has one hard-collinear and two Glauber operators: 
\begin{align}
\cO^{qq(1)}_{ns,\text{h-c}}&=\bar\psi_s^{(n)}T^B\gamma_{\perp\mu}\chi_n\frac{4\pi\alpha_s}{(in\cdot\partial_s)(\bn\cdot\cP)}\bar\chi_nT^B\gamma_{\perp}^\mu\psi_s^{(n)}\, ,\nn \\
\cO^{qq(1)}_{ns,G1}&=-\cO^{qB}_{n\mu}\frac{i\bn\cdot\partial_sin\cdot\partial_{us}}{(\cP_\perp^2)^2}\cO^{q_nB\mu}_s\,, \nn \\
\cO^{qq(1)}_{ns,G2}&=\cO^{q(1)B}_{n\mu}\frac{1}{\cP_\perp^2}\cO^{q_n B\mu}_{s\perp}\,.
\end{align}
One can see that some of the QCD diagrams have 1-to-1 correspondences to the T-products of the above subleading operators and the leading power Lagrangian. These diagrams are 
\begin{align}\label{eq:Tproducts}
\left. \fd{2.5cm}{figures/qnqsgs7.pdf}\right|_{\cO(\lambda)}=\fd{2.5cm}{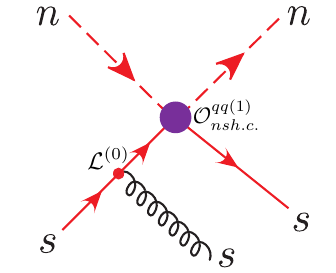}\, \nn \\
\left. \fd{2.5cm}{figures/qnqsgs6.pdf}\right|_{\cO(\lambda)}=\fd{2.5cm}{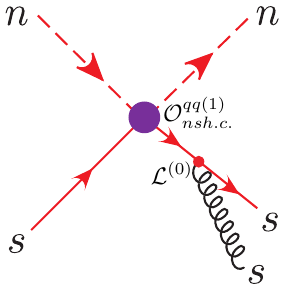}\, \nn \\
\left. \fd{2.5cm}{figures/qnqsgs5.pdf}\right|_{\cO(\lambda)}=\fd{2.5cm}{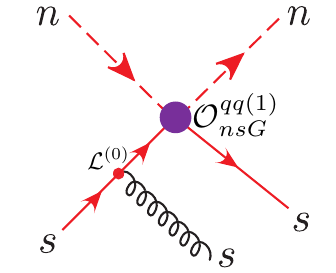}\, \nn \\
\left. \fd{2.5cm}{figures/qnqsgs4.pdf}\right|_{\cO(\lambda)}=\fd{2.5cm}{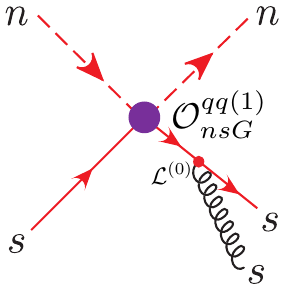}\,,
\end{align}
where $\cO^{qq(1)}_{ns,G}=\cO^{qq(1)}_{ns,G1}+\cO^{qq(1)}_{ns,G2}$.

Now, on the full theory side, we are left with three diagrams:
\begin{align}
\left.\left(\fd{2.5cm}{figures/qnqsgs3.pdf}+\fd{2.5cm}{figures/qnqsgs2.pdf}+\fd{2.5cm}{figures/qnqsgs1.pdf}\right)\right|_{\cO(\lambda)}\,.
\end{align}
On the EFT side, we have two diagrams:
\begin{align}
\left.\left(\fd{2.5cm}{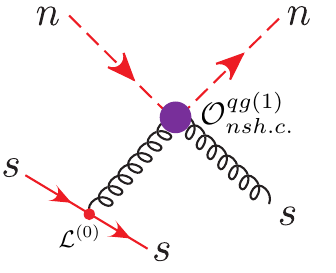}+\fd{2.5cm}{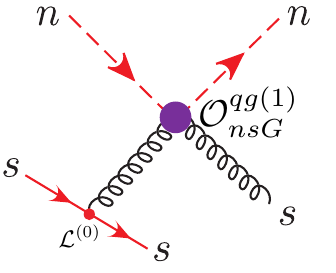}\right)\right|_{\cO(\lambda)}\,.
\end{align}
To perform the 5-point matching, we choose the kinematics to be the following:
\begin{align}\label{eq:5pt_kinematics}
p_2^\mu&=\omega\frac{n^\mu}{2}+p_r\frac{\bn^\mu}{2}-\frac{q_\perp^\mu}{2}\,, \nn \\
p_3^\mu&=\omega\frac{n^\mu}{2}+p_r\frac{\bn^\mu}{2}+\frac{q_\perp^\mu}{2}\,, \nn \\
p_5^\mu&=k_n\frac{n^\mu}{2}+k_\bn\frac{\bn^\mu}{2}+p_{5\perp}\,, \nn \\
q_s^\mu=p_1^\mu-p_4^\mu&=k_n\frac{n^\mu}{2}+k_\bn\frac{\bn^\mu}{2}+q_{s\perp}\,.
\end{align}
As explained above, we know that in the final expression, the soft gluon field must be of the form
\begin{align}
\cB_{s\perp}^{(n)\mu}=A^\mu_{s\perp}-\frac{n\cdot A_s}{n\cdot p_s}p^\mu_{s\perp}\,.
\end{align}
Therefore, in the following calculation, we ignore all the $n\cdot\epsilon_5^*$ components and only consider the $\bn\cdot\epsilon_5^*$ and $\epsilon_{5\perp}^*$ components, and use the relation $p_5\cdot\epsilon^*_5=0$ to eliminate $\bn\cdot\epsilon_5^*$:
\begin{align}
\bn\cdot\epsilon_5^*\to-\frac{2p_{5\perp}\cdot\epsilon_{5\perp}^*}{n\cdot p_5}\,.
\end{align}
Then, for the first QCD diagram, we can rewrite it as: 
\begin{align}\label{eq:rewritten1}
\left.\fd{2.5cm}{figures/qnqsgs2.pdf}\right|_{\cO(\lambda)}=&2ig^3\bar u_n(3)\frac{T^BT^{A_5}}{n\cdot p_5}\Sl{\epsilon}^*_{5\perp}\frac{\Sl{p}_{2\perp}}{\bn\cdot p_2}\frac{\Sl{\bn}}{2}u_n(2)\frac{1}{q_s^2}\bar u_s(4)T^B\frac{\Sl{n}}{2}u_s(1)\, \nn \\
&-ig^3\bar u_n(3)\gamma_{\perp\mu}\frac{T^BT^{A_5}}{\bn\cdot p_2}\frac{\Sl{\bn}}{2}\Sl{\epsilon}^*_{5\perp}u_n(2)\frac{1}{q_s^2}\bar u_s(4)T^B\gamma^\mu_{\perp}u_s(1) \, \nn \\
&+2ig^3\bar u_n(3)\frac{\Sl{\bn}}{2}T^BT^{A_5}\frac{\Sl{p}_{2\perp}-\Sl{p}_{5\perp}}{n\cdot p_5\bn\cdot p_2}\Sl{\epsilon}_{5\perp}^*u_n(2)\frac{1}{q_s^2}\bar u_s(4)T^B\frac{\Sl{n}}{2}u_s(1)\,.
\end{align}
Similarly, the other hard-collinear QCD diagram can be written as
\begin{align}\label{eq:rewritten2}
\left.\fd{2.5cm}{figures/qnqsgs1.pdf}\right|_{\cO(\lambda)}=&-2ig^3\bar u_n(3)\frac{\Sl{\bn}}{2}\frac{\Sl{p}_{3\perp}}{\bn\cdot p_3}\frac{T^{A_5}T^B}{n\cdot p_5}\Sl{\epsilon}^*_{5\perp}u_n(2)\frac{1}{q_s^2}\bar u_s(4)T^B\frac{\Sl{n}}{2}u_s(1)\, \nn \\
&-ig^3\bar u_n(3)\Sl{\epsilon}^*_{5\perp}\frac{T^{A_5}T^B}{\bn\cdot p_3}\frac{\Sl{\bn}}{2}\gamma_{\perp\mu}u_n(2)\frac{1}{q_s^2}\bar u_s(4)T^B\gamma^\mu_{\perp}u_s(1) \, \nn \\
&-2ig^3\bar u_n(3)T^{A_5}T^B\Sl{\epsilon}_{5\perp}^*\frac{\Sl{p}_{3\perp}+\Sl{p}_{5\perp}}{n\cdot p_5\bn\cdot p_3}\frac{\Sl{\bn}}{2}u_n(2)\frac{1}{q_s^2}\bar u_s(4)T^B\frac{\Sl{n}}{2}u_s(1)\,.
\end{align}
Also, the hard-collinear SCET diagram gives
\begin{align}
\left.\fd{2.5cm}{figures/SCET_qnqsgs1_1.pdf}\right|_{\cO(\lambda)}=&-ig^3\bar u_n(3)\Sl{\epsilon}^*_{5\perp}\frac{T^{A_5}T^B}{\bn\cdot p_2}\frac{\Sl{\bn}}{2}\gamma_{\perp\mu}u_n(2)\frac{1}{q_s^2}\bar u_s(4)T^B\gamma_{\perp}^\mu u_s(1)\, \nn \\
&+2ig^3\bar u_n(3)\Sl{\epsilon}^*_{5\perp}\frac{\Sl{\bn}}{2}\frac{T^{A_5}T^B}{\bn\cdot p_2n\cdot q_s}\Sl{q}_{s\perp}u_n(2)\frac{1}{q_s^2}\bar u_s(4)T^B\frac{\Sl{n}}{2}u_s(1)\, \nn \\
&-ig^3\bar u_n(3)\gamma_{\perp\mu}\frac{\Sl{\bn}}{2}\frac{T^BT^{A_5}}{\bn\cdot p_2}\Sl{\epsilon}^*_{5\perp}u_n(2)\frac{1}{q_s^2}\bar u_s(4)T^B\gamma_{\perp}^\mu u_s(1)\, \nn \\
&+2ig^3\bar u_n(3)\Sl{q}_{s\perp}\frac{\Sl{\bn}}{2}\frac{T^BT^{A_5}}{\bn\cdot p_2n\cdot q_s}\Sl{\epsilon}^*_{5\perp}u_n(2)\frac{1}{q_s^2}\bar u_s(4)T^B\frac{\Sl{n}}{2}u_s(1)\,.
\end{align}
After comparing the QCD diagrams and the SCET diagram, we obtain that the difference can be simplified to 
\begin{align}\label{eq:5pt_diff_1}
\left.\left(\fd{2.5cm}{figures/qnqsgs2.pdf}+\fd{2.5cm}{figures/qnqsgs1.pdf}-\fd{2.5cm}{figures/SCET_qnqsgs1_1.pdf}\right)\right|_{\cO(\lambda)}\, \nn \\
=2ig^3\bar u_n(3)T^B \bigg(\frac{\Sl{\bn}}{2}\frac{\Sl{p}_{3\perp}}{\bn\cdot p_3}\Sl{\epsilon}^*_{5\perp}+\Sl{\epsilon}^*_{5\perp}\frac{\Sl{p}_{2\perp}}{\bn\cdot p_2}\frac{\Sl{\bn}}{2}\bigg)u_n(2)\frac{1}{q_s^2}\frac{if^{A_5BC}}{n\cdot p_5}\bar u_s(4)T^C\frac{\Sl{n}}{2}u_s(1)\,,
\end{align}
where in the simplification the only relations we use are $\bn\cdot p_2=\bn\cdot p_3$, $n\cdot p_5=n\cdot q_s$, and $p_3+p_5=p_2+q_s$.

The $\cO(\lambda)$ term of the Glauber QCD diagram, ignoring the propagator expansion terms (which will be captured by the first operator in \eq{ops_qnqs1}), can be written as
\begin{align}\label{eq:rewritten3}
\left.\fd{2.5cm}{figures/qnqsgs3.pdf}\right|_{\cO(\lambda)} &= ig^3\bar u_n(3)T^B(\frac{\Sl{\bn}}{2}\frac{\Sl{p}_{3\perp}}{\bn\cdot p_3}\gamma_{\perp\mu}+\gamma_{\perp\mu}\frac{\Sl{p}_{2\perp}}{\bn\cdot p_2}\frac{\Sl{\bn}}{2})u_n(2)\frac{1}{q_\perp^2}if^{A_5BC}\frac{1}{q_s^2}\, 
 \\
&\hspace{-2cm}\times \left[2\epsilon^{*\mu}_{5\perp}\bar u_s(4)T^C\Sl{p}_5u_s(1)+2(q_{s\perp}-p_{5\perp})\cdot\epsilon^*_{5\perp}\bar u_s(4)T^C\gamma^\mu_{\perp}u_s(1)\right.\, \nn \\
&\hspace{-2cm}\left.-(q_{s\perp}+p_{5\perp})^\mu\bar u_s(4)T^C\Sl{\epsilon}^*_{5\perp}u_s(1)+(q_{s\perp}+p_{5\perp})^\mu\frac{2p_{5\perp}\cdot\epsilon^*_{5\perp}}{n\cdot p_5}\bar u_s(4)T^C\frac{\Sl{n}}{2}u_s(1)\right]
\,.\nn
\end{align}
Finally, the last SCET diagram gives (again ignoring the diagram inserting the first operator in \eq{ops_qnqs1}):  
\begin{align}
\left.\fd{2.5cm}{figures/SCET_qnqsgs1_2.pdf}\right|_{\cO(\lambda)} &=ig^3\bar u_n(3)T^B(\frac{\Sl{\bn}}{2}\frac{\Sl{p}_{3\perp}}{\bn\cdot p_3}\gamma_{\perp\mu}+\gamma_{\perp\mu}\frac{\Sl{p}_{2\perp}}{\bn\cdot p_2}\frac{\Sl{\bn}}{2})u_n(2)\frac{1}{q_\perp^2}if^{A_5BC}\frac{1}{q_s^2}\, \nn \\
&\left[2\epsilon^{*\mu}_{5\perp}\bar u_s(4)T^C(\Sl{p}_{5\perp}-\Sl{q}_{s\perp})u_s(1)-4\epsilon^{*\mu}_{5\perp}\frac{(p_{5\perp}-q_{s\perp})\cdot q_{s\perp}}{n\cdot q_s}\bar u_s(4)T^C\frac{\Sl{n}}{2}u_s(1)\right.\, \nn \\
&+2(q_{s\perp}-p_{5\perp})\cdot\epsilon^*_{5\perp}\bar u_s(4)T^C\gamma_\perp^\mu u_s(1)-4\frac{(q_{s\perp}-p_{5\perp})\cdot\epsilon^*_{5\perp}}{n\cdot q_s}q_{s\perp}^\mu\bar u_s(4)T^C\frac{\Sl{n}}{2}u_s(1)\, \nn \\
&\left.-(p_{5\perp}+q_{s\perp})^\mu\bar u_s(4)T^C\Sl{\epsilon}^*_{5\perp}u_s(1)+2\frac{\epsilon^*_{5\perp}\cdot q_{s\perp}}{n\cdot q_s}(p_{5\perp}+q_{s\perp})^\mu\bar u_s(4)T^C\frac{\Sl{n}}{2}u_s(1)\right]\,.
\end{align}
The difference between the two diagrams is given by 
\begin{align}\label{eq:5pt_diff_2}
&\left.\left(\fd{2.5cm}{figures/qnqsgs3.pdf}-\fd{2.5cm}{figures/SCET_qnqsgs1_2.pdf}\right)\right|_{\cO(\lambda)}\, \nn \\
&=4ig^3\bar u_n(3)T^B(\frac{\Sl{\bn}}{2}\frac{\Sl{p}_{3\perp}}{\bn\cdot p_3}\gamma_{\perp\mu}+\gamma_{\perp\mu}\frac{\Sl{p}_{2\perp}}{\bn\cdot p_2}\frac{\Sl{\bn}}{2})u_n(2)\frac{1}{q_\perp^2}\frac{if^{A_5BC}}{n\cdot p_5}\epsilon^{*\mu}_{5\perp}(p_{5\perp}-q_{s\perp})\cdot q_{s\perp}\frac{1}{q_s^2}\bar u_s(4)T^C\frac{\Sl{n}}{2}u_s(1)\,.
\end{align}
Note that we also use the relation $\Sl{p}u(p)=0$ when simplifying the above equations. For example, in the first term of the QCD diagram, we have $\bar u_s(4)\Sl{p_5}u_s(1)$. Using $\bar u_s(4)\Sl{q_s}u_s(1)=\bar u_s(4)(\Sl{p_1}-\Sl{p_4})u_s(1)=0$, we obtain that $\bar u_s(4)\Sl{p_5}u_s(1)=\bar u_s(4)(\Sl{q_s}-\Sl{q}_{s\perp}+\Sl{p}_{5\perp})u_s(1)=\bar u_s(4)(\Sl{p}_{5\perp}-\Sl{q}_{s\perp})u_s(1)$. Therefore, the first term of the QCD diagram is the same as the first term of the SCET diagram, and hence terms like this cancel out in \eq{5pt_diff_2}. 

Finally, we combine \eqs{5pt_diff_1}{5pt_diff_2} to obtain the following result, which is the 5-point amplitude of the $(q)_n(q)_s\to (q)_n(qg)_s$ process that cannot be reproduced by the T-products of the known four-point operators:
\begin{align}
&\left.\left(\fd{2.5cm}{figures/qnqsgs3.pdf}+\fd{2.5cm}{figures/qnqsgs1.pdf}+\fd{2.5cm}{figures/qnqsgs2.pdf}-\fd{2.5cm}{figures/SCET_qnqsgs1_1.pdf}-\fd{2.5cm}{figures/SCET_qnqsgs1_2.pdf}\right)\right|_{\cO(\lambda)}\, \nn \\
&=-2ig^3\bar u_n(3)T^B\left(\frac{\Sl{\bn}}{2}\frac{\Sl{p}_{3\perp}}{\bn\cdot p_3}\gamma_{\perp\mu}+\gamma_{\perp\mu}\frac{\Sl{p}_{2\perp}}{\bn\cdot p_2}\frac{\Sl{\bn}}{2}\right)u_n(2)\frac{1}{q_\perp^2}\frac{if^{A_5BC}}{n\cdot p_5}\epsilon^{*\mu}_{5\perp}(q_{s\perp}^2-p_{5\perp}^2)\frac{1}{q_s^2}\bar u_s(4)T^C\frac{\Sl{n}}{2}u_s(1)\,,
\end{align}
where we have used $q_\perp=q_{s\perp}-p_{5\perp}$. Moreover, since $p_5$ is on-shell, we have $q_{s\perp}^2-p_{5\perp}^2=q_{s\perp}^2+k_nk_\bn=q_s^2$, and hence the $q_{s\perp}^2-p_{5\perp}^2$ factor in the numerator cancels out with the $\frac{1}{q_s^2}$ factor from the soft gluon propagator. This also explains why we didn't see any difference between the QCD amplitudes and the SCET T-products in the four-point case ($q_ng_s\to q_ng_s$), where we take $q_s$ to be on-shell.

Thus, after performing the 5-point matching, we find a new 5-point operator for the $q_nq_s\to q_nq_sg_s$ process:
\begin{align}\label{eq:ops_5pt_ns_qq}
\cO^{(1)}_{q_nq_sg_s}=-\cO^{q(1)B}_{n\mu}\frac{1}{\cP_\perp^2}\left[\frac{n^\nu}{i n\cdot\partial_s}g\widetilde{\cB}^{(n)BC\mu}_{s\perp}\right]\cO^{q_nC}_{s\nu}\,.
\end{align}

\subsubsection{Soft gluon insertion into $(q)_n(g)_s\to (q)_n (g)_s$}\label{app:qngsqngsgs}
When the fields in the soft sector are replaced with gluons, similar to the previous case, we can compute all the QCD diagrams and the SCET T-products and compute the difference between them. We find that there is an operator similar to \eq{ops_5pt_ns_qq}, and the only difference is that $\cO^{q_nC}_{s}$ is replaced with $\cO^{g_nC}_{s}$. The relevant result for the operator is
\begin{align}
&\left.\left(\fd{2.5cm}{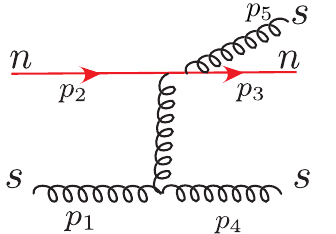}+\fd{2.5cm}{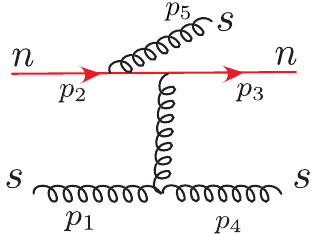}+\fd{2.5cm}{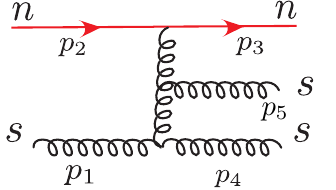}-\fd{2.5cm}{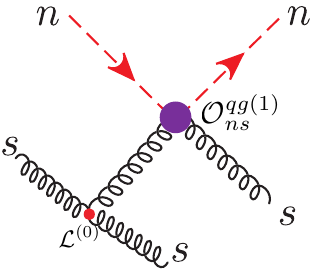}\right)\right|_{\cO(\lambda)}\, \nn \\
=&ig^3\bar u_n(3)T^B\left(\frac{\Sl{\bn}}{2}\frac{\Sl{p}_{3\perp}}{\bn\cdot p_3}\gamma_{\perp\mu}+\gamma_{\perp\mu}\frac{\Sl{p}_{2\perp}}{\bn\cdot p_2}\frac{\Sl{\bn}}{2}\right)u_n(2)\frac{1}{q_\perp^2}if^{A_5 BC}if^{A_1A_4C}\frac{\epsilon^{*\mu}_{5\perp}}{n\cdot p_5}(\epsilon_{1\perp}\cdot\epsilon_{4\perp}^*)n\cdot (p_1+p_4)\,,
\end{align}
and there are two more similar terms due to the cyclic permutations of the three soft gluons. These terms can be reproduced by the operator
\begin{align}
\cO^{(1)}_{q_ng_sg_s}=-\cO^{q(1)B}_{n\mu}\frac{1}{\cP_\perp^2}\left[\frac{n^\nu}{i n\cdot\partial_s}g\widetilde{\cB}^{(n)BC\mu}_{s\perp}\right]\cO^{g_nC}_{s\nu}\,.
\end{align}
In addition, there is also a new operator that does not have an analog in the quark case, and it is from the QCD diagram with the 4-gluon vertex:
\begin{align}
\left.\fd{2.5cm}{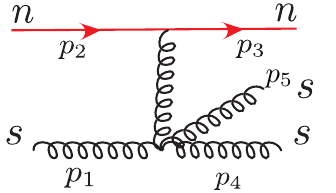}\right|_{\cO(\lambda)}=&ig^3\bar u_n(3)T^B\left(\frac{\Sl{\bn}}{2}\frac{\Sl{p}_{3\perp}}{\bn\cdot p_3}\gamma_{\perp\mu}+\gamma_{\perp\mu}\frac{\Sl{p}_{2\perp}}{\bn\cdot p_{2}}\frac{\Sl{\bn}}{2}\right)u_n(2)\frac{1}{q_\perp^2}\, \nn \\
&\left[if^{A_1A_4C}if^{A_5BC}\left((\epsilon_{1\perp}\cdot\epsilon_{5\perp}^*)\epsilon_{4\perp}^{*\mu}-(\epsilon_{4\perp}^*\cdot\epsilon_{5\perp}^*)\epsilon_{1\perp}^\mu\right)\right.\, \nn \\
&+if^{A_1A_5C}if^{A_4BC}\left((\epsilon_{1\perp}\cdot\epsilon_{4\perp}^*)\epsilon_{5\perp}^{*\mu}-(\epsilon_{4\perp}^*\cdot\epsilon_{5\perp}^*)\epsilon_{1\perp}^\mu\right)\, \nn \\
&+\left.if^{A_4A_5C}if^{A_1BC}\left((\epsilon_{1\perp}\cdot\epsilon_{4\perp}^*)\epsilon_{5\perp}^{*\mu}-(\epsilon_{1\perp}\cdot\epsilon_{5\perp}^*)\epsilon_{4\perp}^{*\mu}\right)\right]\,.
\end{align}
This diagram can be reproduced by the operator
\begin{align}\label{eq:qnqngsgsgs}
\cO^{(1)g}_{q_ng_sg_s}=\cO_{n\mu}^{q(1)B}\frac{1}{\cP_\perp^2}if^{ABC}if^{CDE}\left(g\cB_{s\perp}^{(n)D}\cdot g\cB_{s\perp}^{(n)A}\right)g\cB^{(n)E\mu}_{s\perp}\,.
\end{align}

\subsubsection{Soft gluon insertion into $(g)_n(q)_s\to (g)_n (q)_s$}\label{app:universality}
Now we consider the case of soft gluon insertions into $(g)_n(q)_s\to (g)_n (q)_s$. Note that for the operators in the leading power Lagrangian given in~\cite{Rothstein:2016bsq}, they are always of the form like $\cO_{n\mu}^{iB}\frac{1}{\cP_\perp^2}\cO_{s}^{jB\mu}$, where different rapidity sectors are factorized and separated by a $\frac{1}{\cP_\perp^2}$ factor. Also, the fields in each rapidity sector can be expressed as building blocks such as $\cO_{n\mu}^{qB},~\cO_{n\mu}^{gB}$. This universality of factorization of different rapidity sectors can also be seen in the subleading Lagrangian such as \eq{ops_G_ns}. The only difference is that the building blocks become the subleading ones such as $\cO_{n\mu}^{q(1)B},~\cO_{n\mu}^{g(1)B}$.

Therefore, when the fields in the collinear sector are replaced with gluons, since the fields in the soft sector are unchanged, we should expect that the operator is similar to the one given by \eq{ops_5pt_ns_qq}, just with $\cO^{q(1)B}_{n\mu}$ replaced with $\cO^{g(1)B}_{n\mu}$. To verify this argument of universality, we will show the result of the full theory matching for this particular case and show that the operator is indeed what we expected. The operator of the soft insertion into $(g)_n(g)_s\to (g)_n (g)_s$ will then be obtained directly using this argument. 

To carry out the matching, similar to the previous case, we can compute the difference between the full theory and the EFT T-product for the process $(g)_n(q)_s\to (g)_n (qg)_s$, and the relevant result is
\begin{align}
&\left.\left(\fd{2.5cm}{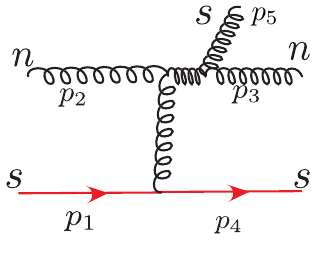}+\fd{2.5cm}{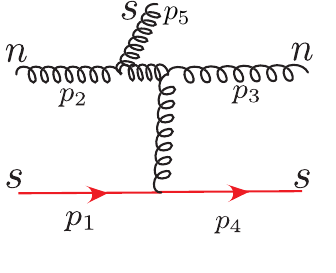}+\fd{2.5cm}{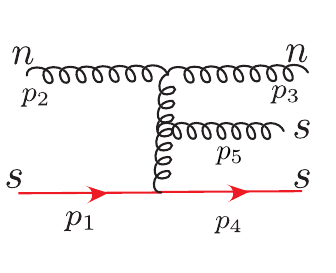}+\fd{2.5cm}{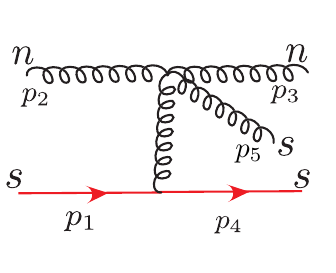}-\fd{2.5cm}{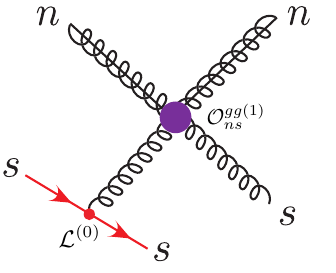}\right)\right|_{\cO(\lambda)}\, \nn \\
=&2ig^3\bar u_s(4)T^B\frac{\Sl{n}}{2}u_s(1)\frac{1}{q_\perp^2}\frac{1}{n\cdot p_5}\epsilon^{*\mu}_{5\perp}if^{A_5BC}if^{A_3A_2C}\, \nn \\
&\left(\epsilon^*_{3\perp}\cdot\epsilon_{2\perp}(p_{3\perp}+p_{2\perp})^\mu-\epsilon^{*\mu}_{3\perp}(2p_{3\perp}-2p_{2\perp})\cdot\epsilon_{2\perp}-\epsilon_{2\perp}^\mu(2p_{2\perp}-2p_{3\perp})\cdot\epsilon^*_{3\perp}\right)\,.
\end{align}
This term can be reproduced by the operator given by the following:
\begin{align}
\cO^{(1)}_{g_nq_sg_s}=-\cO^{g(1)B}_{n\mu}\frac{1}{\cP_\perp^2}\left[\frac{n^\nu}{in\cdot\partial_s}g\widetilde{\cB}^{(n)BC\mu}_{s\perp}\right]\cO^{q_nC}_{s\nu}\,.
\end{align}
So, the operator is almost the same as the one in \eq{ops_5pt_ns_qq}, just with $\cO^{q(1)B}_{n\mu}$ replaced with $\cO^{g(1)B}_{n\mu}$, which is consistent with our argument of universality.

\subsubsection{Collinear gluon insertion into $(q)_n(q)_s\to (q)_n (q)_s$}\label{app:collineargluoninsert}
 Finally, for the operators for the collinear gluon insertion, we notice that they can be obtained directly from the soft insertion operators by a Lorentz boost. This boost argument is described in \app{boostargument}.

Again, to verify our argument we will consider the matching of one particular case, which is the collinear gluon insertion into $(q)_n(q)_s\to (q)_n (q)_s$, namely the process $(q)_n(q)_s\to (qg)_n (q)_s$. The difference between the full theory and the EFT T-product for this process is given by
\begin{align}
&\left.\left(\fd{2.5cm}{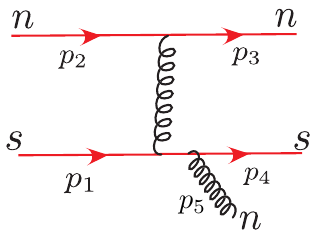}+\fd{2.5cm}{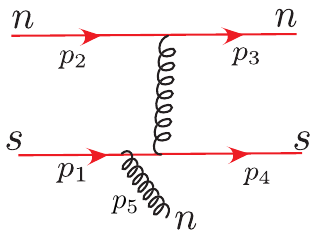}+\fd{2.5cm}{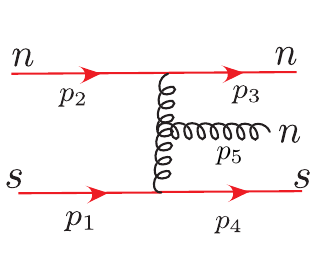}-\fd{2.5cm}{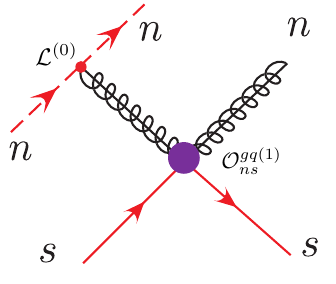}\right)\right|_{\cO(\lambda)}\, \nn \\
=&2ig^3\bar u_n(3)T^B\frac{\Sl{\bn}}{2}u_n(2)\frac{1}{q_\perp^2}if^{A_5BC}\frac{1}{\bn\cdot p_5}\epsilon_{5\perp}^{*\mu}\bar u_s(4)T^C\gamma_{\perp\mu}u_s(1)\,.
\end{align}
Thus, the operator that reproduces this term is 
\begin{align}
\cO^{(1)}_{q_nq_sg_n}=-\cO^{q_n B}_{s\perp\mu}\frac{1}{\cP_\perp^2}\left[\frac{\bn^\nu}{\bn\cdot\cP}g\widetilde{\cB}^{BC\mu}_{n\perp}\right]\cO^{qC}_{n\nu}\,,
\end{align}
which is exactly what we expect the operator to be from the boost argument.

\subsection{Collinear fermion number changing operators}\label{app:numberchanging}

\subsubsection{$(q)_n(g)_\bn\rightarrow(g)_n (q)_\bn$}\label{app:qngnb}
Two diagrams for this process have zero $\cO(\lambda)$ term, and the only nonzero diagram is: 
\begin{align}
\left. \fd{2.5cm}{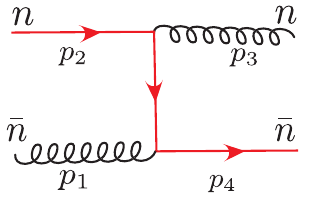}\right|_{\cO(\lambda)} &= \bar u_{\bn}(4)igT^{A_1}\Sl{\epsilon}_{1\perp}\frac{i\Sl{q}_\perp}{q_\perp^2}igT^{A_3}\Sl{\epsilon}_{3\perp}^*u_n(2)\,,
\end{align}
which gives the operator
\begin{align}
-4\pi\alpha_s\bar\chi_{\bar n}\Sl{\cB}_{\bar n\perp}\frac{1}{\Sl{\cP}_\perp}\Sl{\cB}_{n\perp}\chi_n\,,
\end{align}
which is exactly the operator in \eq{ops_regge_nsnbar} with zero soft emission. The Feynman rule for the operator is 
\begin{align}
&\fd{2.5cm}{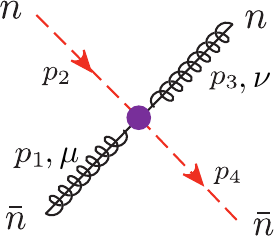}\, \nn \\
&=-ig^2T^{A_1}T^{A_3}\left(\gamma^\mu_\perp-\frac{n^\mu}{n\cdot p_1}\Sl{p}_{1\perp}\right)\frac{1}{\Sl{p}_{4\perp}-\Sl{p}_{1\perp}}\left(\gamma^\nu_\perp-\frac{\bn^\nu}{\bn\cdot p_3}\Sl{p}_{3\perp}\right)\,.
\end{align}

\subsubsection{$(q)_n(q)_\bn\to (q)_n(g)_\bn(q)_s$}\label{app:nnbarsoftquark}
This process can be viewed as soft quark insertion into the $n$-$\bn$ scattering process. There are three diagrams that can contribute to this process at the $\cO(\lambda^{1/2})$ power. Here $q_1 = p_3 - p_2$ and $q_2 = p_1 - p_4$. We have
\begin{align}
\left. \fd{2.5cm}{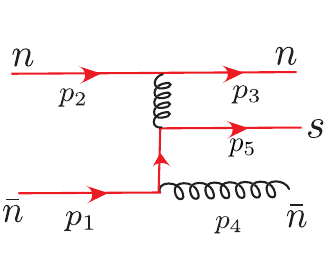}\right|_{\cO(\lambda^{\frac{1}{2}})} &=-2ig^3\bar u_n(3)T^B\frac{\Sl{\bn}}{2}u_n(2)\frac{1}{q_{1\perp}^2}\bar u_s(5)T^BT^{A_4}\frac{\Sl{n}}{2}\frac{\Sl{q}_{2\perp}}{q_{2\perp}^2}\left(\Sl{\epsilon}_{4\perp}^*-\frac{n\cdot\epsilon^*_{4}}{n\cdot p_4}\Sl{p}_{4\perp}\right)u_\bn(1)\, \nn \\
&+2ig^3\bar u_n(3)T^B\frac{\Sl{\bn}}{2}u_n(2)\frac{1}{q_{1\perp}^2}\bar u_s(5)T^BT^{A_4}\frac{\Sl{n}}{2}\frac{n\cdot\epsilon^*_{4}}{n\cdot p_4}u_\bn(1)\,, \nn \\
\left. \fd{2.5cm}{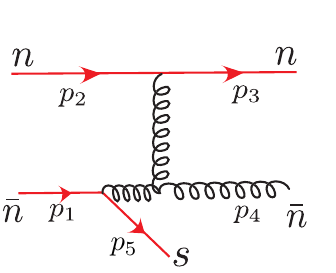}\right|_{\cO(\lambda^{\frac{1}{2}})} &=2ig^3\bar u_n(3)T^B\frac{\Sl{\bn}}{2}u_n(2)\frac{1}{q_{1\perp}^2}if^{A_4BC}\frac{1}{\bn\cdot p_5}\bar u_s(5)T^C\left(\Sl{\epsilon}^*_{4\perp}-\frac{n\cdot\epsilon^*_4}{n\cdot p_4}\Sl{p}_{4\perp}\right)u_\bn(1)\, \nn \\
&+2ig^3\bar u_n(3)T^B\frac{\Sl{\bn}}{2}u_n(2)\frac{1}{q_{1\perp}^2}if^{A_4BC}\bar u_s(5)T^C\frac{n\cdot\epsilon^*_4}{n\cdot p_4}\frac{\Sl{n}}{2}u_\bn(1)\,, \nn \\
\left. \fd{2.5cm}{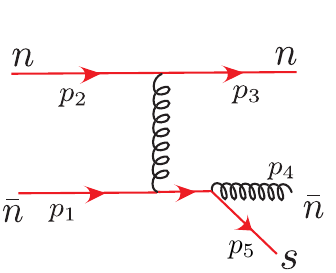}\right|_{\cO(\lambda^{\frac{1}{2}})} &=-2ig^3\bar u_n(3)T^B\frac{\Sl{\bn}}{2}u_n(2)\frac{1}{q_{1\perp}^2}\frac{1}{\bn\cdot p_5}\bar u_s(5)T^{A_4}T^B\left(\Sl{\epsilon}^*_{4\perp}-\frac{n\cdot\epsilon^*_4}{n\cdot p_4}\Sl{p}_{4\perp}\right)u_\bn(1)\, \nn \\
&-2ig^3\bar u_n(3)T^B\frac{\Sl{\bn}}{2}u_n(2)\frac{1}{q_{1\perp}^2}\bar u_s(5)T^{A_4}T^B\frac{n\cdot\epsilon^*_4}{n\cdot p_4}\frac{\Sl{n}}{2}u_\bn(1)\,.
\end{align}
Then one can immediately see that the second lines of the above three diagrams exactly cancel each other, and the first lines can be reproduced by the following two operators:
\begin{align}
&-g^3\cO^{qB}_{n\mu}\frac{1}{\cP_\perp^2}\bn^\mu\bar\psi_sT^B\frac{\Sl{n}}{2}\frac{1}{\Sl{\cP}_\perp}\Sl{\cB}_{\bn\perp}\chi_\bn\,, \nn \\
&-g^3\cO^{qB}_{n\mu}\frac{1}{\cP_\perp^2}\left[\bar\psi_s\frac{\bn^\mu}{(i \bn \cdot \partial_s)^\dagger}\right]T^B\Sl{\cB}_{\bn\perp}\chi_\bn\,.
\end{align}

\subsubsection{$(q)_s(g)_n\to (q\bar q)_s(q)_n$}\label{app:nsFractional5point}
We now consider the process $(q)_s(g)_n\to (q\bar q)_s(q)_n$, which can be viewed as soft quark insertion into the $n$-$s$ scattering process. The amplitude of this process is actually $\cO(\lambda^{\frac{1}{2}})$ at the leading power. We take the kinematics to be the same as the one in \eq{5pt_kinematics}. There are three full-theory diagrams contributing to this process. One of the three QCD diagrams is given by: 
\begin{align}
\left.\fd{2.5cm}{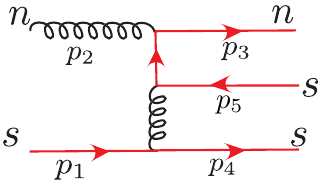}\right|_{\cO(\lambda^\frac{1}{2})}=&-ig^3\bar u_n(3)T^{A_2}\Sl{\epsilon}_{2\perp}\frac{\Sl{q}_{\perp}}{q_{\perp}^2}T^B\gamma_{\perp\mu}v_s(5)\frac{1}{q_s^2}\bar u_s(4)T^B\gamma_{\perp}^\mu u_s(1)\, \nn \\
&-2ig^3\bar u_n(3)T^{A_2}\Sl{\epsilon}_{2\perp}\frac{\Sl{q}_{\perp}}{q_{\perp}^2}T^B\frac{\Sl{\bn}}{2}v_s(5)\frac{1}{q_s^2}\bar u_s(4)T^B\frac{\Sl{n}}{2} u_s(1)\,.
\end{align}
There is one SCET T-product that can contribute to this process. It is from the operator 
\begin{align}
\cO^{qg(\frac{1}{2})}_{ns}=-4\pi\alpha_s\bar\chi_n\Sl{\cB}_{n\perp}\frac{1}{\Sl{\cP}_\perp}\Sl{\cB}_{s\perp}^{(n)}\psi_{s}^{(n)}\,,
\end{align}
which is given in \eq{ops_onehalfpower2}, or \eq{qreggens} in the main text. Then the SCET T-product is given by
\begin{align}
\left.\fd{2.5cm}{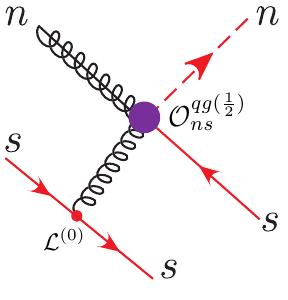}\right|_{\cO(\lambda^\frac{1}{2})}=&-ig^3\bar u_n(3)T^{A_2}\Sl{\epsilon}_{2\perp}\frac{\Sl{q}_{\perp}}{q_{\perp}^2}T^B\gamma_{\perp\mu}v_s(5)\frac{1}{q_s^2}\bar u_s(4)T^B\gamma_{\perp}^\mu u_s(1)\, \nn \\
&-2ig^3\bar u_n(3)T^{A_2}\Sl{\epsilon}_{2\perp}\frac{\Sl{q}_{\perp}}{q_{\perp}^2}T^B(-\frac{1}{n\cdot q_s}\Sl{q}_{s\perp})v_s(5)\frac{1}{q_s^2}\bar u_s(4)T^B\frac{\Sl{n}}{2} u_s(1)\,.
\end{align}
In order to see if there is any new 5-point operator, we compute the difference of the two diagrams:
\begin{align}
\left.\left(\fd{2.5cm}{figures/qsqngn_onehalf.pdf}-\fd{2.3cm}{figures/SCET_qsqngn_onehalf.pdf}\right)\right|_{\cO(\lambda^\frac{1}{2})}=&-2ig^3\bar u_n(3)T^{A_2}\Sl{\epsilon}_{2\perp}\frac{\Sl{q}_{\perp}}{q_{\perp}^2}T^B\frac{\Sl{\bn}}{2}v_s(5)\frac{1}{q_s^2}\bar u_s(4)T^B\frac{\Sl{n}}{2} u_s(1)\, \nn \\
&-2ig^3\bar u_n(3)T^{A_2}\Sl{\epsilon}_{2\perp}\frac{\Sl{q}_{\perp}}{q_{\perp}^2}T^B\frac{1}{n\cdot q_s}\Sl{q}_{s\perp}v_s(5)\frac{1}{q_s^2}\bar u_s(4)T^B\frac{\Sl{n}}{2} u_s(1)\,.
\end{align}
We can use the relation $\Sl{p}_5v_s(5)=0$ to rewrite the first term. In particular, note the following:
\begin{align}
\frac{\Sl{\bn}}{2}v_s(5)=\frac{1}{n\cdot p_5}n\cdot p_5\frac{\Sl{\bn}}{2}v_s(5)=\frac{1}{n\cdot p_5}(-\Sl{p}_{5\perp}-\bn\cdot p_5\frac{\Sl{n}}{2})v_s(5)\,,
\end{align}
and the second term in the parentheses will vanish due to the collinear spinor $\bar u_n(3)$. So, the difference between the QCD diagram and the SCET T-product can be written as (also use the momentum conservation $q_\perp=q_{s\perp}-p_{5\perp}$):
\begin{align}
\left.\left(\fd{2.5cm}{figures/qsqngn_onehalf.pdf}-\fd{2.3cm}{figures/SCET_qsqngn_onehalf.pdf}\right)\right|_{\cO(\lambda^\frac{1}{2})}=&-2ig^3\bar u_n(3)T^{A_2}T^B\Sl{\epsilon}_{2\perp}\frac{\Sl{q}_\perp}{q_\perp^2}\frac{1}{n\cdot p_5}(\Sl{q}_{s\perp}-\Sl{p}_{5\perp})v_s(5)\frac{1}{q_s^2}\, \nn \\
&\quad\bar u_s(4)T^B\frac{\Sl{n}}{2}u_s(1)\, \nn \\
=&-2ig^3\bar u_n(3)T^{A_2}T^B\Sl{\epsilon}_{2\perp}\frac{1}{n\cdot p_5}v_s(5)\frac{1}{q_s^2}\bar u_s(4)T^B\frac{\Sl{n}}{2}u_s(1)\,.
\end{align}
Surprisingly, the Glauber propagator $\frac{1}{q_\perp^2}$ is cancelled out, but the on-shell soft gluon propagator $\frac{1}{q_s^2}$ is still in the amplitude.

There are two additional hard-collinear QCD diagrams that can contribute to this 5-point function. The first one is
\begin{align}
\left.\fd{2.5cm}{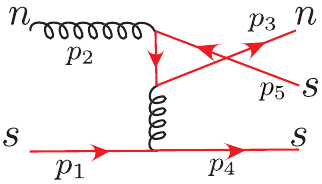}\right|_{\cO(\lambda^\frac{1}{2})}=2ig^3\bar u_n(3)T^BT^{A_2}\Sl{\epsilon}_{2\perp}\frac{1}{n\cdot p_5}v_s(5)\frac{1}{q_s^2}\bar u_s(4)T^B\frac{\Sl{n}}{2}u_s(1)\,,
\end{align}
and the second one is
\begin{align}
\left.\fd{2.5cm}{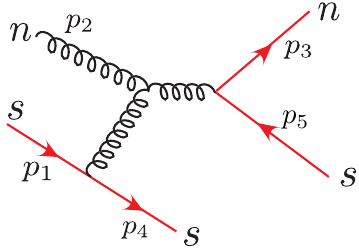}\right|_{\cO(\lambda^\frac{1}{2})}=-2ig^3\bar u_n(3)T^B\Sl{\epsilon}_{2\perp}v_s(5)\frac{if^{A_2BC}}{n\cdot p_5}\frac{1}{q_s^2}\bar u_s(4)T^C\frac{\Sl{n}}{2}u_s(1)\,.
\end{align}
Therefore, combining the three diagrams and subtracting the SCET T-product, we obtain
\begin{align}
&\left.\left(\fd{2.5cm}{figures/qsqngn_onehalf.pdf}+\fd{2.5cm}{figures/qsqngn2_onehalf.pdf}+\fd{2.5cm}{figures/qsqngn3_onehalf.pdf}-\fd{2.3cm}{figures/SCET_qsqngn_onehalf.pdf}\right)\right|_{\cO(\lambda^\frac{1}{2})}\, \nn \\
&=2ig^3\bar u_n(3)(T^BT^{A_2}-T^{A_2}T^B-if^{A_2CB}T^C)\Sl{\epsilon}_{2\perp}\frac{1}{n\cdot p_5}v_s(5)\frac{1}{q_s^2}\bar u_s(4)T^B\frac{\Sl{n}}{2}u_s(1)\, \nn \\
&=0\,.
\end{align}
Therefore, the 5-point functions of $n$-$s$ scattering at tree level can be exactly reproduced by the operators in \eq{qreggens} with Lagrangian insertions.

\subsection{Matching with three rapidity sectors and soft gluon insertion}\label{app:matching_nsnbar}

\subsubsection{$(q)_n(\bar q)_\bn\to (q)_n(\bar q)_\bn(g)_s$}\label{app:nsnbar_quark}

In this section we carry out the matching for the operators that can contribute to the $(q)_n(\bar q)_\bn\to (q)_n(\bar q)_\bn(g)_s$ process at subleading power. The $s$-channel diagrams do not have an $\cO(\lambda)$ term since the exchanged gluons are hard. Therefore, the relevant full theory diagrams are
\begin{align}
	\left.\left( \fd{2.5cm}{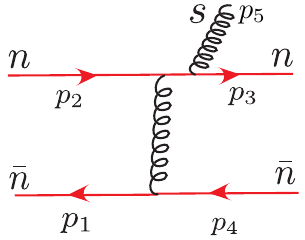} + \fd{2.5cm}{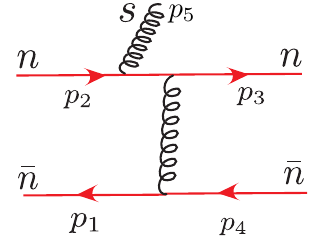} + \fd{2.5cm}{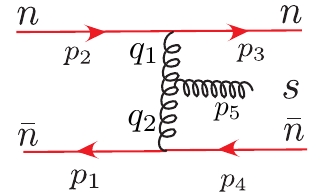}\right)\right|_{\cO(\lambda)}\,.
\end{align}
There are two other diagrams where the soft gluon is attached on the $\bn$-collinear quarks, but they can be obtained by charge conjugation. On the EFT side, we know that there will be contributions from the subleading 3 rapidity sector Glauber terms obtained from RPI. In particular, these operators are
\begin{align}\label{eq:expansionops_nsnbar}
	\cO^{qq(1)}_{ns\bn1}&=-\cO_{n\mu}^{qB}\frac{in\cdot\partial_{us} i\bn\cdot\partial_s}{(\cP_\perp^2)^2}\cO_s^{BC}\frac{1}{\cP_\perp^2}\cO_\bn^{qC\mu}\,, \nn \\
	\cO^{qq(1)}_{ns\bn2}&=-\cO_{n\mu}^{qB}\frac{1}{\cP_\perp^2}\cO_s^{BC}\frac{in\cdot\partial_si\bn\cdot\partial_{us}}{(\cP_\perp^2)^2}\cO_\bn^{qC\mu}\,, \nn \\
	\cO_{ns\bn\RPIO}^{qq(1)}&=\cO^{qB \mu}_{n}\frac{1}{\cP_\perp^2}	
	\cO^{(1)\RPIO BC}_{s\mu\nu} \frac{1}{\cP_\perp^2}\cO_\bn^{qC\nu}
	\,,
\end{align}
where $\cO^{(1)\RPIO BC}_{s\mu\nu}$ is given in \eq{Os_RPI0}. To match onto other operators, we power expand the full theory amplitudes as usual. We choose an on-shell momentum routing where $p_1$ and $p_2$ carry residual momentum such that
\begin{align}
	p_1^\mu = \big(n \cdot p_{1,l} + n \cdot p_{1,r}^{(1)} + n \cdot p_{1,r}^{(2)} \big) \frac{\bn^\mu}{2}, && p_2^\mu = \big(\bn \cdot p_{2,l} + \bn \cdot p_{2,r}^{(1)} + \bn \cdot p_{2,r}^{(2)}\big) \frac{n^\mu}{2} \,,
\end{align}
where subscript $l$ and $r$ denote label and residual respectively, and the superscript denotes the order in $\lambda$.  With this initial state configuration, the momentum can be routed such that $p_3 \sim (\lambda^2, 1, \lambda)$, $p_4 \sim (1,\lambda^2,\lambda)$, $p_5 \sim(\lambda, \lambda, \lambda)$ are on shell, and have no subleading momentum flowing through them.

Now we expand the full theory diagrams. At $\cO{(\lambda)}$, the first diagram gives
\begin{align}\label{eq:diagram1}
	\left. \fd{2.5cm}{figures/qnqbarnbargs1.pdf}\right|_{\cO(\lambda)} =&-2ig^3\bar u_n(3)T^{A_5}\frac{\left(\Sl{\epsilon}^*_{5\perp}-\frac{n\cdot\epsilon^*_5}{n\cdot p_5}\Sl{p}_{5\perp}\right)\Sl{p}_{5\perp}}{(\bn\cdot p_3)(n\cdot p_5)}T^B\frac{\Sl{\bn}}{2}u_n(2)\frac{1}{q_\perp^2}\bar v_\bn(1)T^B\frac{\Sl{n}}{2}v_\bn(4)\, \nn \\
	&-2ig^3\bar u_n(3)T^{A_5}\frac{2p_{3\perp}\cdot\left(\epsilon^*_{5\perp}-\frac{n\cdot\epsilon_5^*}{n\cdot p_5}p_{5\perp}\right)}{(\bn\cdot p_3)(n\cdot p_5)}T^B\frac{\Sl{\bn}}{2}u_n(2)\frac{1}{q_\perp^2}\bar v_\bn(1)T^B\frac{\Sl{n}}{2}v_\bn(4)\, \nn \\
	&+2ig^3\bar u_n(3)T^{A_5}\frac{n\cdot\epsilon^*_5}{n\cdot p_5}T^B\frac{\Sl{\bn}}{2}u_n(2)\frac{(n\cdot q_2)(\bn\cdot q_2)%
	}{(q_{2\perp}^2)^2}\bar v_\bn(1)T^B\frac{\Sl{n}}{2}v_\bn(4)\,.
\end{align}
The first two lines give the following Glauber-hard-collinear mixed operator:
\begin{align}\label{eq:hc1_nsnbar}
	\cO^{qq(1)}_{ns\bn, \text{mixed}1}=&-4\pi\alpha_s\left[\bar\chi_n T^A T^B\gamma_{\perp\nu} \gamma_{\perp\rho} \frac{\Sl{\bn}}{2}\frac{1}{\bn\cdot\cP}\chi_n\right]\left[\frac{n^\mu\cP_\perp^\rho}{i n \cdot \partial_s}g\cB_{s\perp}^{(n)A\nu}\right]\frac{1}{\cP_\perp^2}\cO_{\bn\mu}^{qB}\, \nn \\
	&+8\pi\alpha_s\left[\bar\chi_n \cP^{\dagger}_{\perp\nu}T^AT^B\frac{1}{\bn\cdot\cP}\frac{\Sl{\bn}}{2}\chi_n\right]\left[\frac{n^\mu}{i n \cdot \partial_s}g\cB_{s\perp}^{(n)A\nu}\right]\frac{1}{\cP_\perp^2}\cO_{\bn\mu}^{qB}\,.
\end{align}
Similarly, one can see that the second diagram is
\begin{align}\label{eq:diagram2}
	\left. \fd{2.5cm}{figures/qnqbarnbargs2.pdf}\right|_{\cO(\lambda)} =&-2ig^3\bar u_n(3)T^{B}\frac{\Sl{\bn}}{2}\frac{\Sl{p}_{5\perp}\left(\Sl{\epsilon}^*_{5\perp}-\frac{n\cdot\epsilon_5^*}{n\cdot p_5}\Sl{p}_{5\perp}\right)}{(\bn\cdot p_2)(n\cdot p_5)}T^{A_5}u_n(2)\frac{1}{q_\perp^2}\bar v_\bn(1)T^B\frac{\Sl{n}}{2}v_\bn(4)\, \nn \\
	&-2ig^3\bar u_n(3)T^B\frac{\Sl{\bn}}{2}T^{A_5}\frac{n\cdot\epsilon^*_5}{n\cdot p_5}u_n(2)\frac{(n\cdot q_2)(\bn\cdot q_2)}{(q_{2\perp}^2)^2}\bar v_\bn(1)T^B\frac{\Sl{n}}{2}v_\bn(4)\,.
\end{align}
The first line is reproduced by the following operator %
\begin{align}\label{eq:hc2_nsnbar}
	\cO^{qq(1)}_{ns\bn, \text{mixed}2}=&-4\pi\alpha_s\left[\bar\chi_n T^B T^A\gamma_{\perp\rho} \gamma_{\perp\nu}\frac{\Sl{\bn}}{2}\frac{1}{\bn\cdot\cP}\chi_n\right]\left[\frac{n^\mu\cP_\perp^\rho}{i n \cdot \partial_s}g\cB_{s\perp}^{(n)A\nu}\right]\frac{1}{\cP_\perp^2}\cO_{\bn\mu}^{qB}\, \nn \\
	&-8\pi\alpha_s\left[\bar\chi_n\cP_{\perp\nu} T^BT^A \frac{1}{\bn\cdot\cP}\frac{\Sl{\bn}}{2}\chi_n\right]\left[\frac{n^\mu}{i n \cdot \partial_s}g\cB_{s\perp}^{(n)A\nu}\right]\frac{1}{\cP_\perp^2}\cO_{\bn\mu}^{qB}\,.
\end{align}
Note that the second line of this operator yields zero for our momentum configuration since $p_{2\perp} = 0$, but we have chosen to write it in a form symmetric with \eq{hc1_nsnbar}.
Then we can see that the operator in \eq{hc_nsnbar_quark} given in the main text is the sum of \eqs{hc1_nsnbar}{hc2_nsnbar}.

Looking at the structure of the remaining terms in \eq{diagram1} and \eq{diagram2} (and the equivalent terms from the two diagrams where the gluon emission is from the $\bn$-collinear line), we can see that they will be captured by the operators $\cO_{ns\bn 1}^{qq(1)}$, and $\cO_{ns\bn 2}^{qq(1)}$ which arise from expanding the Glauber propagators $1/q_\perp^2$ to subleading power. To work through this carefully, we now power expand the last diagram which yields 
\begin{align}\label{eq:diagram3}
	\left. \fd{2.5cm}{figures/qnqbarnbargs3.pdf}\right|_{\cO(\lambda)}=&-2ig^3\bar u_n(3)T^{B_1}\frac{\Sl{\bn}}{2}u_n(2)\frac{1}{q_{1\perp}^2}if^{A_5B_1B_2}n\cdot p_5\left(\epsilon^{*\mu}_{5\perp}-\frac{n\cdot\epsilon_5^*}{n\cdot p_5}p_{5\perp}^\mu\right)\frac{1}{q_{2\perp}^2}\, \nn \\
	&~~~\bar v_{\bn}(1)T^{B_2}\gamma_{\perp\mu}\frac{\Sl{p}_{4\perp}}{n\cdot p_4}\frac{\Sl{n}}{2}v_\bn(4)\, \nn \\
	&+2ig^3\bar u_n(3)T^{B_1}\frac{\Sl{\bn}}{2}\frac{\Sl{p}_{3\perp}}{\bn\cdot p_3}\gamma_{\perp\mu}u_n(2)\frac{1}{q_{1\perp}^2}if^{A_5B_1B_2}\bn\cdot p_5\, \nn \\
	&~~~\left(\epsilon^{*\mu}_{5\perp}-\frac{\bn\cdot\epsilon_5^*}{\bn\cdot p_5}p_{5\perp}^\mu\right)\frac{1}{q_{2\perp}^2}\bar v_\bn(1)T^{B_2}\frac{\Sl{n}}{2}v_\bn(4)\, \nn \\
	&-2ig^3\bar u_n(3)T^{B_1}\frac{\Sl{\bn}}{2}u_n(2)\frac{1}{q_{1\perp}^2}if^{A_5B_1B_2}(q_{2\perp}+q_{1\perp})\cdot\epsilon^*_{5\perp}\frac{(n\cdot q_2)(\bn\cdot q_2)%
	}{(q_{2\perp}^2)^2}\, \nn \\
	&~~~\bar v_\bn(1)T^{B_2}\frac{\Sl{n}}{2}v_\bn(4)\, \nn \\
	&-2ig^3\bar u_n(3)T^{B_1}\frac{\Sl{\bn}}{2}u_n(2)\frac{(n\cdot q_1)(\bn\cdot q_1)%
	}{(q_{1\perp}^2)^2}if^{A_5B_1B_2}(q_{2\perp}+q_{1\perp})\cdot\epsilon^*_{5\perp}\frac{1}{q_{2\perp}^2}\, \nn \\
	&~~~\bar v_\bn(1)T^{B_2}\frac{\Sl{n}}{2}v_\bn(4)\, \nn \\
	&+ig^3\bar u_n(3)T^{B_1}\frac{\Sl{\bn}}{2}u_n(2)\frac{1}{q_{1\perp}^2}if^{A_5B_1B_2}(\bn\cdot\epsilon^*_5n\cdot p_5-n\cdot\epsilon^*_5\bn\cdot p_5)\frac{n\cdot q_2\bn\cdot q_2%
	}{(q_{2\perp}^2)^2}\, \nn \\
	&~~~\bar v_\bn(1)T^{B_2}\frac{\Sl{n}}{2}v_\bn(4)\, \nn \\
	&+ig^3\bar u_n(3)T^{B_1}\frac{\Sl{\bn}}{2}u_n(2)\frac{n\cdot q_1\bn\cdot q_1%
	}{(q_{1\perp}^2)^2}if^{A_5B_1B_2}(\bn\cdot\epsilon^*_5n\cdot p_5-n\cdot\epsilon^*_5\bn\cdot p_5)\frac{1}{q_{2\perp}^2}\, \nn \\
	&~~~\bar v_\bn(1)T^{B_2}\frac{\Sl{n}}{2}v_\bn(4)\, \nn \\
	&+2ig^3\bar u_n(3)T^{B_1}\frac{\Sl{\bn}}{2}u_n(2)\frac{1}{q_{1\perp}^2}if^{A_5B_1B_2}\left(n\cdot\epsilon^*_5 \bn\cdot q_2 +\bn\cdot\epsilon^*_5 n\cdot q_1 \right)\frac{1}{q_{2\perp}^2} \nn\\&~~~\bar v_\bn(1)T^{B_2}\frac{\Sl{n}}{2}v_\bn(4)\,,
\end{align}
where $q_1 = p_3 - p_2 \sim (\lambda^2, \lambda, \lambda)$ and $q_2 = p_1 - p_4 \sim (\lambda, \lambda^2, \lambda)$. Note that in this configuration, $n \cdot p_5 = (n \cdot q_2)_{\cO{(\lambda)}}$, $\bn \cdot p_5 = - (\bn \cdot q_1)_{\cO{(\lambda)}}$, and that $\bn \cdot q_1$ and $n \cdot q_2$ both have a subleading $\cO{(\lambda^2)}$ component. For the first two terms, we can immediately see that they can be reproduced by two Glauber operators: 
\begin{align}\label{eq:Gops_nsnbar_app}
	\cO^{qq(1)}_{ns\bn, G1}&=-4\pi\alpha_s\cO^{qB}_{n\nu}\frac{1}{\cP_\perp^2}\bn^\nu\left[in\cdot\partial_s g\tilde{\cB}^{(n)\mu}_{s\perp}\right]^{BC}\frac{1}{\cP_\perp^2}\cO^{q(1)C}_{\bn\mu}\,, \nn \\
	\cO^{qq(1)}_{ns\bn, G2}&=4\pi\alpha_s\cO^{q(1)B}_{n\mu}\frac{1}{\cP_\perp^2}n^\nu\left[i\bn\cdot\partial_s g\tilde{\cB}^{(\bn)\mu}_{s\perp}\right]^{BC}\frac{1}{\cP_\perp^2}\cO_{\bn\nu}^{qC}\,.
\end{align}
Note that these two operators are actually equivalent when we swap $n$ and $\bn$. Removing the terms captured by these two operators, as well as those in \eq{hc1_nsnbar} and \eq{hc2_nsnbar}, we are left with just the terms with structure $n \cdot q_i \bn \cdot q_i / (q_{i\perp}^2)^2$, as well as the last term in \eq{diagram3}.

Now we consider the contributions from the operators in \eq{expansionops_nsnbar}. Firstly we notice that an insertion of the operator $\cO_{ns\bn\RPIO}^{qq(1)}$ which arises from RPI-0 completing the mid-rapidity soft operator will yield no contribution for our momentum configuration.
It is easy to see that this is the case from \eq{GRPI0}, since everything commutes if the soft field only carries $\cO{(\lambda)}$ momentum and no residual $\cO{(\lambda^2)}$ pieces. For momentum routings in which the soft gluon does carry residual momentum, we have used Claude to check numerically that the full theory amplitude is still reproduced at this order once the matrix element of this operator and the expansion of the soft gluon polarization vector described in \sec{SCETIIRPI0} are included. Then we just need to subtract the contributions from $\cO^{qq(1)}_{ns\bn1}$ and $\cO^{qq(1)}_{ns\bn2}$ which are equivalent to the leading power Lipatov vertex multiplied by the subleading structure $n \cdot q_i \bn \cdot q_i / (q_{i\perp}^2)^2$ from expanding the Glauber propagators. If we sum up the three terms with coefficient $n \cdot q_2 \bn \cdot q_2 / (q_{2\perp}^2)^2$ from the QCD diagrams above, we find
\begin{align}
	2ig^3C \frac{n \cdot q_2 \bn \cdot q_2}{(q_{2\perp}^2)^2}\bigg( \frac{1}{q_{1\perp}^2} L \cdot \epsilon_5^* + \frac{q_{2\perp}^2}{q_{1\perp}^2} \frac{\bn\cdot\epsilon_5^*}{\bn\cdot p_5}\bigg)\,, && C = -i f^{A_5 B_1 B_2} \bar u_n T^{B_1} \frac{\Sl{\bn}}{2} u_n \bar v_\bn T^{B_2} \frac{\Sl{n}}{2} v_\bn\,,
\end{align}
where $L^\mu$ is the Lipatov vertex. Notably, this demonstrates that after removing the contributions from $\cO^{qq(1)}_{ns\bn1}$ and $\cO^{qq(1)}_{ns\bn2}$, there will be a leftover term which must be added to the final term of \eq{diagram3} to match onto any missing EFT operators.

In summary, we are left with the result
\begin{align}\label{eq:matching_nsnbar_final}
	&\left.\left( \fd{2.5cm}{figures/qnqbarnbargs1.pdf} + \fd{2.5cm}{figures/qnqbarnbargs2.pdf} + \text{2 permutations} \, +  \fd{2.5cm}{figures/qnqbarnbargs3.pdf}\right)\right|_{\cO(\lambda)}\, \nn \\
	&-\left\langle\cO^{qq(1)}_{ns\bn 1}+\cO^{qq(1)}_{ns\bn 2}+\cO^{qq(1)}_{ns\bn\RPIO}+\cO^{qq(1)}_{ns\bn, \text{mixed}1}+\cO^{qq(1)}_{ns\bn, \text{mixed}2}+\cO^{qq(1)}_{ns\bn, G1}+\cO^{qq(1)}_{ns\bn, G2}\right\rangle\, \nn \\
	=&2ig^3\bar u_n(3)T^{B_1}\frac{\Sl{\bn}}{2}u_n(2)\frac{1}{q_{1\perp}^2}if^{A_5B_1B_2}\left(\bn\cdot q_1n\cdot q_1+n\cdot q_2\bn\cdot q_2\right)\left(\frac{n\cdot \epsilon^*_5}{n\cdot p_5}-\frac{\bn\cdot \epsilon^*_5}{\bn\cdot p_5}\right)\frac{1}{q_{2\perp}^2}\bar v_\bn(1)T^{B_2}\frac{\Sl{n}}{2}v_\bn(4)\,.
\end{align}
Then, we see that the remaining term can be reproduced by the following operator
\begin{align}\label{eq:Oqqqqg_appA3}
	\cO_{n\mu}^{qB}\frac{1}{\cP_\perp^2}4\pi\alpha_s
   (i\bn\cdot\partial_s \cS^T_n\cS_\bn in\cdot\partial_{us} 
   +i\bn\cdot\partial_{us} \cS^T_n\cS_\bn in\cdot\partial_s)^{BC}
    \frac{1}{\cP_\perp^2}\cO_\bn^{qC\mu}\,.
\end{align}
Note that the contraction $\mathcal{O}^{qB}_{n\mu} \mathcal{O}^{qC\mu}_\bn$ generates the additional prefactor of two which appears in \eq{matching_nsnbar_final}.

This operator can be obtained as an RPI completion of the leading power Glauber mid-rapidity soft operator in \eq{iain_ira_soft_old}, by relating the transverse derivatives $\cP_\perp^\mu$ to subleading components. After completing and expanding to the relevant subleading order, the first term in the mid-rapidity soft operator gives the contribution
\begin{align}\label{eq:RPIterm1}
	\big(8 \pi \alpha_s \cP_\perp^\mu \mathcal{S}_n^T \mathcal{S}_\bn \cP_{\mu\perp}\big) \big\rvert^{\text{RPI}}_{\cO{(\lambda)}} = 4 \pi\alpha_s (i \bn \cdot \partial_s  \mathcal{S}_n^T \mathcal{S}_\bn i n \cdot \partial_{us} + i \bn \cdot \partial_{us}  \mathcal{S}_n^T \mathcal{S}_\bn i n \cdot\partial_s) \,.
\end{align}
This is half of the contribution in \eq{matching_nsnbar_final}. Similarly, for the relevant terms, the second term in the mid-rapidity soft operator completes as
\begin{align}
	(-8\pi\alpha_s \cP_{\perp\mu} g \tilde \cB_{s(n)\perp}^\mu \mathcal{S}_n^T \mathcal{S}_\bn) \big\rvert^{\text{RPI}}_{\cO{(\lambda)}}  &= -4\pi\alpha_s i n \cdot \partial_{us} g \bn \cdot \tilde \cB_{s(n)} \mathcal{S}_n^T \mathcal{S}_\bn \\
	&\nn = 4 \pi \alpha_s i n \cdot \partial_{us} [i \bn \cdot \partial_s \mathcal{S}_n^T \mathcal{S}_\bn] \\
	&\nn = 4 \pi \alpha_s i n \cdot \partial_{us} i \bn \cdot \partial_s \mathcal{S}_n^T \mathcal{S}_\bn  \,.
\end{align}
Here we used $g \bn \cdot \tilde \cB_{s(n)} \mathcal{S}_n^T \mathcal{S}_\bn = -[i \bn \cdot \partial_s \mathcal{S}_n^T \mathcal{S}_\bn]$, which follows from $\mathcal{S}_n^T \mathcal{S}_\bn gn \cdot \tilde \cB_{s(\bn)} = [\mathcal{S}_n^T i n \cdot D_s \mathcal{S}_\bn]$~\cite{Rothstein:2016bsq} which is equivalent to $[i n \cdot \partial_s \mathcal{S}_n^T \mathcal{S}_\bn]$ using the Wilson line equation of motion. We also used that $[i \bn \cdot \partial_s \mathcal{S}_n^T \mathcal{S}_\bn] =i \bn \cdot \partial_s \mathcal{S}_n^T \mathcal{S}_\bn $ (since $\cO_{\bn}$ to the right carries no $\cO{(\lambda)}$ $p^-$ momentum). At this stage, the $i n \cdot \partial_{us}$ can be pulled to the right of the Wilson lines since the soft gluon carries no residual momentum, and we find an identical contribution to the first term in \eq{RPIterm1} so we end up with the correct overall coefficient. A similar argument follows from an RPI completion of the analogous third term in the mid-rapidity soft operator.  The operator \eq{Oqqqqg_appA3} is therefore an RPI completion of the leading power mid-rapidity soft operator. 

As mentioned in the main text, one can use the relation
\begin{align}\label{eq:ops_relation}
		\frac{\bn^\mu}{2}in\cdot\partial_{us} \cO^{iB}_{n\mu} = - \cP_{\perp}^\mu  \cO_{n\mu}^{i(1)B}+ \ldots \,,
\end{align}
to eliminate $i n \cdot \partial_{us} \cO^{iB}_{n\mu}$ from the operator basis. The proof of this relation for the quark case is (dropping terms with more building blocks than the two quark fields)
\begin{align}
	\cO_{n\mu}^{q(1)B}\cP_{\perp}^\mu &\rightarrow\bar u_n(3)T^B\left(\frac{\Sl{\bn}}{2}\frac{\Sl{p}_{3\perp}}{\bn\cdot p_3}\gamma_{\perp\mu}+\gamma_{\perp\mu}\frac{\Sl{p}_{2\perp}}{\bn\cdot p_2}\frac{\Sl{\bn}}{2}\right)u_n(2)q_{1\perp}^\mu\, \nn \\
	&=\bar u_n(3)T^B\left(\frac{\Sl{\bn}}{2}\frac{\Sl{p}_{3\perp}}{\bn\cdot p_3}(\Sl{p}_{3\perp}-\Sl{p}_{2\perp})+(\Sl{p}_{3\perp}-\Sl{p}_{2\perp})\frac{\Sl{p}_{2\perp}}{\bn\cdot p_2}\frac{\Sl{\bn}}{2}\right)u_n(2)\, \nn \\
	&=\bar u_n(3)T^B\left(\frac{\Sl{\bn}}{2}\frac{1}{\bn\cdot p_3}(p_{3\perp}^2-p_{2\perp}^2)\right)u_n(2)\, \nn \\
	&=\bar u_n(3)T^B\left(\frac{\Sl{\bn}}{2}\frac{1}{\bn\cdot p_3}(-\bn\cdot p_3n\cdot p_3+\bn\cdot p_2n\cdot p_2)\right)u_n(2)\, \nn \\
	&=\bar u_n(3)T^B\frac{\Sl{\bn}}{2}u_n(2)(-n\cdot q_1)\, \nn \\
	&\rightarrow-\frac{\bn^\mu}{2}\cO^{qB}_{n\mu}in\cdot\partial_{us}\,,
\end{align}
where we have used the conditions $\bn\cdot p_3=\bn\cdot p_2$, $p_3^2=p_2^2=0$, and $q_1=p_3-p_2$. Similarly, for the gluon case we have
\begin{align}
	\cO_{n\mu}^{g(1)B}\cP_{\perp}^\mu&\rightarrow if^{BA_3A_2}\left(\epsilon_{3\perp}^*\cdot\epsilon_{2\perp}(p_{3\perp}+p_{2\perp})_\mu-\epsilon_{3\perp\mu}^{*}(2p_{3\perp}-2p_{2\perp})\cdot\epsilon_{2\perp}-\epsilon_{2\perp\mu}(2p_{2\perp}-2p_{3\perp})\cdot\epsilon_{3\perp}^*\right)q_{1\perp}^\mu\, \nn \\
	&=if^{BA_3A_2}\left(\epsilon_{3\perp}^*\cdot\epsilon_{2\perp}(p_{3\perp}^2-p_{2\perp}^2)-(q_{1\perp}\cdot\epsilon_{3\perp}^{*})(2q_{1\perp}\cdot\epsilon_{2\perp})-(q_{1\perp}\cdot\epsilon_{2\perp})(-2q_{1\perp}\cdot\epsilon_{3\perp}^*)\right)\, \nn \\
	&=if^{BA_3A_2}\epsilon_{3\perp}^*\cdot\epsilon_{2\perp}\bn\cdot p_3(-n\cdot q_1)\, \nn \\
	&\rightarrow-\frac{\bn^\mu}{2}\cO^{gB}_{n\mu}in\cdot\partial_{us}\,,
\end{align}
again dropping terms with more building blocks.

\subsubsection{$(g)_n (\bar q)_\bn\to (g)_n(\bar q)_\bn(g)_s$}\label{app:gnqbarnbgnqbarnbgs}
Now we consider soft gluon insertion into $(g)_n (\bar q)_\bn\to (g)_n(\bar q)_\bn$. Using the argument of universality of factorization of different rapidity sectors in the Lagrangian mentioned in \app{universality}, we expect that the operators should be almost the same as the ones in the quark case given in \app{nsnbar_quark}, just with the quark building blocks replaced with the gluon building blocks. For example, $\cO^{qB}_{n\mu}$ and $\cO^{q(1)B}_{n\mu}$ should be replaced with $\cO^{gB}_{n\mu}$ and $\cO^{g(1)B}_{n\mu}$. The only operator that requires additional matching calculation is the Glauber-hard-collinear mixed operator, which is given by \eqs{hc1_nsnbar}{hc2_nsnbar} in the quark case, since we do not know the corresponding gluon building blocks.
The relevant full theory diagrams for the Glauber-hard-collinear operator are
\begin{align}
\left. \fd{2.5cm}{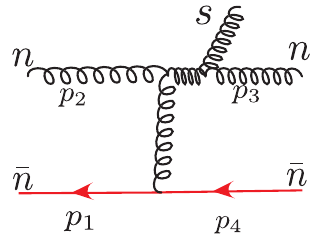}\right|_{\cO(\lambda)}&=4ig^3\bar v_\bn(1)T^B\frac{\Sl{n}}{2}v_\bn(4)\frac{1}{q_\perp^2}\frac{if^{A_3A_5C}if^{A_2BC}}{n\cdot p_5}\, \nn \\
&\qquad\left(p_{5\perp}\cdot\epsilon_{3\perp}^*\epsilon_{2\perp}\cdot\epsilon_{5\perp}^*-p_{5\perp}\cdot\epsilon_{2\perp}\epsilon_{3\perp}^*\cdot\epsilon_{5\perp}^*-p_{3\perp}\cdot\epsilon_{5\perp}^*\epsilon_{2\perp}\cdot\epsilon_{3\perp}^*\right)+...\,, \nn \\
\left. \fd{2.5cm}{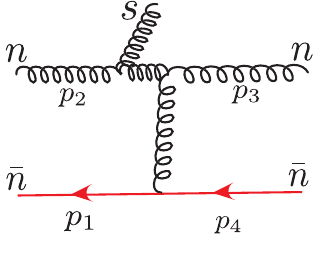}\right|_{\cO(\lambda)}&=4ig^3\bar v_\bn(1)T^B\frac{\Sl{n}}{2}v_\bn(4)\frac{1}{q_\perp^2}\frac{if^{A_2A_5C}if^{A_3BC}}{n\cdot p_5}\, \nn \\
&\qquad\left(-p_{5\perp}\cdot\epsilon_{3\perp}^*\epsilon_{2\perp}\cdot\epsilon_{5\perp}^*+p_{5\perp}\cdot\epsilon_{2\perp}\epsilon_{3\perp}^*\cdot\epsilon_{5\perp}^*+p_{2\perp}\cdot\epsilon_{5\perp}^*\epsilon_{2\perp}\cdot\epsilon_{3\perp}^*\right)+...\,, \nn \\
\left. \fd{2.5cm}{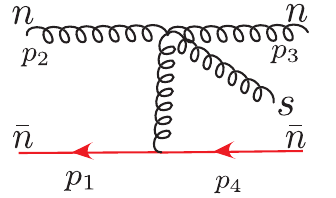}\right|_{\cO(\lambda)}&=ig^3\bar v_\bn(1)T^B\frac{\Sl{n}}{2}v_\bn(4)\frac{1}{q_\perp^2}\, \nn \\
&\qquad\left(if^{A_3A_5C}if^{A_2BC}+if^{A_2A_5C}if^{A_3BC}\right)\epsilon_{2\perp}\cdot\epsilon_{3\perp}^*\left(-\frac{2p_{5\perp}\cdot\epsilon_{5\perp}^*}{n\cdot p_5}\right)+...\,,
\end{align}
where the dots represent the propagator expansion terms, the $\RPIO$ term, and terms involving longitudinal gluon polarizations. Note that the way we deal with the gluon polarizations is the same as what was described in the beginning of \app{matching_ns}, and we have assumed that the Wilson line structure of the soft gluon is $\cB_{s\perp}^{(n)}$.

Thus, from the above full theory result we can obtain that the Glauber-hard-collinear operator for the gluons is
\begin{align}\label{eq:hc_nsnbar_gluon_app}
	\cO^{gq(1)}_{ns\bn, \text{mixed}} = 4\pi\alpha_sif^{ABC}if^{DEC}&\left\{\cB^{A}_{n\perp\nu}\left[\cB^{D\nu}_{n\perp}\left(2\cP_\perp^\dagger-\cP_\perp\right)\cdot\left[\frac{n^\mu}{i n \cdot \partial_s}g\cB^{(n)E}_{s\perp}\right]\right]\right.\, \nn \\
	&+\cB^{A}_{n\perp\nu}\left[\left[\frac{n^\mu}{i n \cdot \partial_s}g\cB^{(n)E\nu}_{s\perp}\right]\bigg(-2\cP_\perp^\dagger\cdot\cB^{D}_{n\perp}\bigg)\right]\, \nn \\
	&\left.+\cB^{D}_{n\perp\nu}\left[\left[\frac{n^\mu}{i n \cdot \partial_s}g\cB^{(n)E\nu}_{s\perp}\right]2\cP_\perp^\dagger\cdot\cB^{A}_{n\perp}\right]\right\}\frac{1}{\cP_\perp^2}\cO_{\bn\mu}^{qB}\,.
\end{align}

\section{Relating two rapidity sector operators using boost invariance}\label{app:boostargument}

In this section we want to illustrate how we can connect different operators by using the symmetry under boost of 2 rapidity sector operators. Let us consider a generic 2 rapidity sector operator/Lagrangian, made of $k$ $n$-collinear fields and $k'$ soft fields
\be\label{eq:generic_2rap_op}
	\cO^{ns}_{k,k^\prime} = \cO_1^n \cdots \cO_{k}^n \cO_{1}^s \cdots \cO_{k'}^s  + \text{h.c.}\,.
\ee
Note that if we boost our reference frame by $\lambda$ we get
\begin{align}\label{eq:mom_boost}
	&&&&&&&&p_n &\sim Q(\lambda^2,1,\lambda) &&\overset{\text{boost}}{\longrightarrow}&& Q(\lambda,\lambda,\lambda) \sim p_s \,, \nn&&&&&&&& \\
	&&&&&&&&p_s &\sim Q(\lambda,\lambda,\lambda) &&\overset{\text{boost}}{\longrightarrow}&& Q(1,\lambda^2,\lambda) \sim p_\bn\,. &&&&&&&&
\end{align}
\eq{mom_boost} implies that under the same boost, our generic two rapidity sector operator $\cO^{ns}_{k,k^\prime}$ transforms as
\be
	\cO^{ns}_{k,k^\prime} \to \cO^{s\bn}_{k,k^\prime} = \cO_{1}^s \cdots \cO_{k}^s \cO_1^\bn \cdots \cO_{k'}^\bn + \text{h.c.}\,.
\ee
Moreover we can send $\bn \to n$ in $ \cO^{s\bn}_{k,k^\prime}$ to get the following chain of relations
\be
	\cO^{ns}_{k,k^\prime} \overset{\text{boost}}{\to} \cO^{s\bn}_{k,k^\prime} \overset{n \leftrightarrow \bn}{\to} \cO^{s n}_{k,k^\prime}\,.
\ee
Therefore every two rapidity sector operator $\cO^{ns}_{k,k^\prime}$ is related to the same operator with all soft fields replaced by $n$-collinear fields and vice versa by boost and $n \leftrightarrow \bn$. At tree level there is no rapidity dependence on the Wilson coefficient and therefore, since the full theory is invariant under boost, their Wilson coefficients are also the same.
This relation is quite powerful since it allows us to show the vanishing at tree level of a large class of two rapidity sector operators just by computing a few of them.

Another interesting relation regarding two rapidity sector operators can be worked out in the case where the rapidity sectors are the $n$ and the $\bn$ collinear ones. Here the situation is a bit more involved. Let's start from a generic 2 rapidity sector operator involving $n$ and $\bn$ collinear fields
\begin{align}
	\cO^{n\bn}_{k,k^\prime} = \cO_1^n \cdots \cO_{k}^n \cO_{1}^\bn \cdots \cO_{k'}^\bn
\end{align}
and consider the following series of transformations of the momenta $p_n$, $p_\bn$
\begin{align}
	p_n\sim (\lambda^2,1,\lambda) \overset{\text{rescale}}{\longrightarrow} (\lambda,1,\lambda^{1/2}) \overset{\text{lower virtuality}}{\longrightarrow} (\lambda^{3/2},\lambda^{1/2},\lambda) \overset{\text{boost }}{\longrightarrow}  (\lambda^2,1,\lambda) \sim p_n^\prime \,, \\
	p_\bn\sim (1,\lambda^2,\lambda) \overset{\text{rescale}}{\longrightarrow} (1,\lambda,\lambda^{1/2}) \overset{\text{lower virtuality}}{\longrightarrow} (\lambda^{1/2},\lambda^{3/2},\lambda) \overset{\text{boost }}{\longrightarrow}  (\lambda,\lambda,\lambda) \sim p^\prime_s \,.
\end{align}
Therefore $\cO^{n\bn}_{k,k^\prime}$ is the $\cO^{ns}_{k,k^\prime}$ operator of a theory with the same power counting and degrees of freedom, after taking into account the change of virtuality of the particles (and the boost). Again at tree level there is neither $\mu$ nor $\nu$ running of the operators therefore the Wilson coefficient of $\cO^{ns}_{k,k^\prime}$ and $\cO^{n\bn}_{k,k^\prime}$ must be the same.
It is crucial that there are no soft fields in the operator $\cO^{n\bn}_{k,k^\prime}$ since the additional rapidity sector would break the argument followed in this section.

\section{New hard and Glauber rescattering effects in \SCETI }\label{app:rescattering}
Our analysis of subleading power \SCETII Lagrangians directly implies that there are new contributions to the subleading \SCETI Lagrangians. In particular, we use our results to construct subleading power \SCETI Glauber Lagrangians which cause rescattering. We also find a new class of Lagrangian terms appearing at $\cO{(\lambda^2)}$ which we denote as hard rescattering operators. 
In the following we give the explicit form of these operators and perform their tree level matching from QCD. We briefly comment at the end on their possible role beyond tree level.

\subsection{Subleading \SCETI rescattering Lagrangians}
In this section we give the subleading power Glauber and hard rescattering Lagrangians in \SCETI up to $\cO{(\lambda^2)}$. We work up to 4-point and consider only operators connecting $n$ and $\bn$ collinear sectors; we leave constraining operators involving soft and ultrasoft particles to future work. 

Consider first the subleading power Glauber terms. These largely carry over from our \SCETII analysis in the main body of the paper. However, the presence of ultrasoft perpendicular momentum components yields new terms constrained by RPI-0. We also find new terms at $\cO{(\lambda^2)}$ relative to the $\cO{(\lambda)}$ analysis carried out in \app{matching}. Starting at $\cO{(\lambda)}$, we can \RPIO complete the leading power Glauber Lagrangian after replacing the mid-rapidity soft operator  $\cO_{s\mu\nu}^{AB} = 4\pi\alpha_s \cP_\perp^2 \delta^{AB}g_{\mu\nu} + \ldots$ to obtain
\begin{align}\label{eq:nbnGI}
	\cL^{(1)\RPIO}_{n\bn,G,I}=4\pi\alpha_s e^{-i x \cdot \cP}\sum_{n, \bn}\sum_{i,j=q,g}& \bigg(\cO_{n}^{i(1)\RPIO A\mu}\frac{1}{\cP_\perp^2}\cO_{\bn\mu}^{jA}\, +\cO_{n}^{iA\mu}\frac{1}{\cP_\perp^2}\cO_{\bn\mu}^{j(1)\RPIO A} \nn \\
	&- \cO_{n\mu}^{iA}\frac{2\cP_\perp\cdot i\partial_{us\perp}}{\cP_\perp^4}\cO_{\bn}^{jA\mu} \bigg) + \ldots\,,
\end{align}	
where the $...$ represent higher order soft and ultrasoft emissions. The only difference from \SCETII is in the \RPIO completion of $\cP_\perp^2$; the operators $\cO^{i(1)\RPIO A\mu}_{n_i}$ are the same as defined in \eq{qRPIO} and \eq{gRPIO}. 
Note that operators involving $i\partial_{us\perp}^\mu$ will necessarily only be non-zero if there is an external injection of ultrasoft momentum. The $n\bn$ Glauber terms at this order that are not constrained by \RPIO are exactly shared with the \SCETII terms in the main body of the paper so we have\footnote{This Lagrangian also describes soft emissions but in this case the soft structure is fully constrained within \SCETII.}
\begin{align}
	\cL^{(1)}_{n\bn,G,I} = \cL^{(1)}_{n\bn,G} \,.
\end{align}
Next, let's consider the $\cO{(\lambda^2)}$ $n\bn$ Glauber terms. We deduce these terms by combination of RPI-0, kinematic completions of the Glauber propagators, and the index structure of the external operators (in particular, this prohibits terms of the type $\cO^{i(2)A}_{n\mu}\frac{1}{\cP_\perp^2} \cO_\bn^{jA\mu}$). We also verify a subset of these operators through the matching in \app{rescattering_matching}.
We find that the \RPIO terms are given by
\begin{align}
	\cL^{(2)\RPIO}_{n\bn,G,I}=4\pi\alpha_s e^{-i x \cdot \cP}  \sum_{n, \bn} \sum_{i,j=q,g} &\bigg(\cO_{n\mu}^{i(2)\RPIO A}\frac{1}{\cP_\perp^2}\cO_\bn^{jA\mu}\, +\cO_{n\mu}^{iA}\frac{1}{\cP_\perp^2}\cO_\bn^{j(2)\RPIO A\mu} \nn \\
	&+ \cO_{n\mu}^{iA} \bigg(\frac{4(\cP_\perp\cdot i\partial_{us\perp})^2}{\cP_\perp^6} - \frac{(i\partial_{us\perp})^2}{\cP_\perp^4} \bigg)\cO_{\bn}^{jA\mu} \bigg) + \ldots\,,
\end{align}	
where the $...$ again represent terms with soft and ultrasoft emissions. Only the collinear gluon operator has a non-zero RPI-0 completion at this order given by
\begin{align}
	\mathcal{O}_{n\mu}^{g(2) A \text{RPI-0}} &= n_\mu \frac{i}{2} f^{ACD} \cB^C_{n\perp \nu} 
  \frac{1}{2} \Big(i \bn \cdot \partial_{us} + (i \bn \cdot \partial_{us})^\dagger \Big) \cB^{D\nu}_{n\perp}\,, 
	&& \mathcal{O}_{n\mu}^{q (2)A \text{RPI-0}} = 0 \,.
\end{align}
The remaining terms come from the kinematic completion of $1/\cP_\perp^2$ as well as subleading external operators and are given by
\begin{align}
	\cL_{n\bn, G,I}^{(2)}&= 4\pi\alpha_s e^{-i x \cdot \cP}\sum_{n, \bn}\sum_{i,j=q,g}\left\{-\cO_{n\mu}^{iA}\frac{in\cdot\partial_{us} i\bn\cdot\partial_{us}}{\cP_\perp^4}\cO_{\bn}^{jA\mu}+\cO_{n\mu}^{i(1)A}\frac{1}{\cP_\perp^2}\cO_{\bn}^{j(1)A\mu}\right\} + \ldots \,,
\end{align}
where the $...$ again represent higher order emissions. 
As an aside, we note there will also be Glauber quark Lagrangians in \SCETI. Up to $\cO{(\lambda)}$, these are shared with the \SCETII terms (see \eq{qreggens} and \eq{ops_regge_nsnbar} for the $ns$ and $n\bn$ terms respectively), but at $\cO{(\lambda^{3/2})}$ and $\cO{(\lambda^{2})}$ there will be new contributions. They can be constructed in an analogous manner and we leave writing them down to future work.

Finally we have the hard rescattering Lagrangian which arises from integrating out hard propagators. These terms will also appear in the \SCETII Lagrangian but since they only appear at $\cO{(\lambda^2)}$ they weren't given in the main body of the text where we stopped at $\cO{(\lambda)}$. Carrying out the tree level matching up to 4-point (see \app{rescattering_matching}) we find that the Lagrangian is given by
\begin{align}
	\cL_{\text{I},n\bn, \text{hr}}^{(2)}&=e^{-ix\cdot\cP}\sum_{n, \bn}\sum_{i,j=q,g}\cO_{i_nj_\bn,\text{hr}}^{(2)}\,,
\end{align}
with the constituent operators
\begin{align}
	\cO_{q_nq_\bn,\text{hr}}^{(2)}&=4\pi\alpha_s\bar\chi_\bn T^B\gamma_{\perp\mu}\chi_n\frac{1}{\bn\cdot\cP n\cdot\cP}\bar\chi_nT^B\gamma_\perp^\mu\chi_\bn\, \nn \\
	&+2\pi\alpha_s\bar\chi_\bn T^B\gamma_{\perp\mu}\chi_n\frac{1}{n\cdot\cP\bn\cdot\cP}\bar\chi_\bn T^B\gamma_\perp^\mu\chi_n\, \nn \\
	&+2\pi\alpha_s\bar\chi_n T^B\gamma_{\perp\mu}\chi_\bn\frac{1}{n\cdot\cP\bn\cdot\cP}\bar\chi_n T^B\gamma_\perp^\mu\chi_\bn\,, \nn \\
	\cO_{q_ng_\bn,\text{hr}}^{(2)}&=-4\pi\alpha_s\bar\chi_n \Sl{\cB}_{\bn\perp}\frac{\Sl{\bn}}{2\bn\cdot\cP}\Sl{\cB}_{\bn\perp}\chi_n\,, \nn \\
	\cO_{g_nq_\bn,\text{hr}}^{(2)}&=-4\pi\alpha_s\bar\chi_\bn\Sl{\cB}_{n\perp}\frac{\Sl{n}}{2n\cdot\cP}\Sl{\cB}_{n\perp}\chi_\bn\,, \nn \\
	\cO_{g_ng_\bn,\text{hr}}^{(2)}&=2\pi\alpha_sif^{BCD}if^{BEF}(\cB^{C}_{n\perp}\cdot\cB^D_{\bn\perp})(\cB^{E}_{n\perp}\cdot\cB^F_{\bn\perp})\, \nn \\
	&+2\pi\alpha_sif^{BCD}if^{BEF}(\cB^C_{n\perp}\cdot\cB^E_{n\perp})(\cB^D_{\bn\perp}\cdot\cB^F_{\bn\perp})\, \nn \\
	&+2\pi\alpha_sif^{BCD}if^{BEF}(\cB^C_{n\perp}\cdot\cB^E_{\bn\perp})(\cB^D_{\bn\perp}\cdot\cB^F_{n\perp})\, \nn \\
	&+2\pi\alpha_sif^{BCD}if^{BEF}(\cB^C_{n\perp}\cdot\cB^E_{\bn\perp})(\cB^D_{n\perp}\cdot\cB^F_{\bn\perp})\,,
\end{align}
where hr is short for hard rescattering. One can verify that these operators correspond to the pure hard-collinear $ns$ operators presented in \eq{ops_hc1}, \eq{ops_hc2}, and \eq{ops_hc3} with an appropriate boost.

To conclude, we note that we have briefly investigated the role of these operators beyond tree level.
For standard \SCETI observables such as thrust, we find that they do not contribute to LL resummation at next-to-leading power: in the color-singlet channels relevant for these observables, the lowest order insertion vanishes by color, and a non-vanishing contribution first requires additional perturbative interactions. 
We furthermore find a close connection between loop level insertions of rescattering operators and Glauber interactions, including both active-active and spectator-spectator configurations: the corresponding loop integrals share the same longitudinal structure as the analogous Glauber graphs, with the Glauber potential replaced by the hard rescattering kernel. 
A detailed investigation of these loop-level effects and of their relation to Glauber dynamics is beyond the scope of this work, and we leave it to future study.

\subsection{Matching for \SCETI rescattering}\label{app:rescattering_matching}
In this section we carry out the tree level matching for the hard rescattering operators presented above, as well as a subset of the subleading Glauber operators.
We follow the same setup and conventions as discussed at the start of \app{matching}. 
\paragraph{\underline{$(q)_n(q)_{\bn}\rightarrow (q)_n(q)_{\bn}:$}}
There are two possible diagrams, and the $\cO(\lambda)$ terms are given by operators in \sec{nbnEven} with no soft emission. The $\cO(\lambda^2)$ terms are
\begin{align}
	\left. \fd{2.5cm}{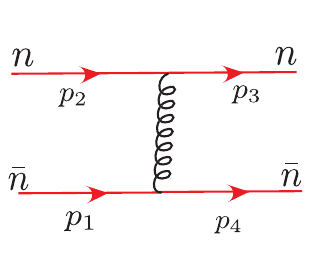}\right|_{\cO(\lambda^2)}=&-2ig^2\bar u_n(3)T^B\frac{\Sl{\bn}}{2}u_n(2) \frac{(n \cdot q) (\bn \cdot q)}{(q_\perp^2)^2} \bar u_\bn(4)T^B\frac{\Sl{n}}{2}u_\bn(1)\, \nn \\
	+&ig^2\bar u_n(3)T^B\left(\frac{\Sl{\bn}}{2}\frac{\Sl{p}_{3\perp}}{\bn\cdot p_3}\gamma^\mu_\perp+\gamma^\mu_\perp\frac{\Sl{p}_{2\perp}}{\bn\cdot p_2}\frac{\Sl{\bn}}{2}\right)u_n(2)\frac{1}{q^2_\perp}\, \nn \\
	&\times\bar u_\bn(4)T^B\left(\frac{\Sl{n}}{2}\frac{\Sl{p}_{4\perp}}{n\cdot p_4}\gamma_{\perp\mu}+\gamma_{\perp\mu}\frac{\Sl{p}_{1\perp}}{n\cdot p_1}\frac{\Sl{n}}{2}\right)u_\bn(1)\,, \nn \\
	\left. \fd{2.5cm}{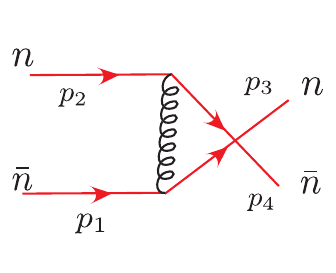}\right|_{\cO(\lambda^2)}=& \:\: 
   -  ig^2\bar u_\bn(4)T^B\gamma^\mu_\perp u_n(2)\frac{1}{(n \cdot q_u)(\bn \cdot q_u)}\bar u_n(3)T^B\gamma_{\perp\mu}u_\bn(1)\,.
\end{align}
They are reproduced by the operators
\begin{align}
	-&4\pi\alpha_s\cO^{qB}_{n\mu} \frac{i n \cdot \partial_{us} i \bn \cdot\partial_{us}}{(\cP_\perp^2)^2}\cO^{qB\mu}_\bn\,, \nn \\
	&4\pi\alpha_s\cO^{q(1)B}_{n\mu}\frac{1}{\cP_\perp^2}\cO^{q(1)B\mu}_\bn\,, \nn \\
	&4\pi\alpha_s\bar\chi_\bn T^B\gamma_{\perp\mu}\chi_n\frac{1}{\bn\cdot\cP n\cdot\cP}\bar\chi_nT^B\gamma_\perp^\mu\chi_\bn\,.
\end{align}
The Feynman rule for the hard rescattering operator is thus given by
\begin{align}
	\fd{2.5cm}{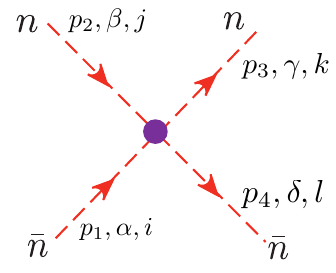}=ig^2T^B_{\delta\beta}\gamma_{\perp\mu lj}\frac{1}{n\cdot p_1 \bn\cdot p_2}T^B_{\gamma\alpha}\gamma_{\perp ki}^{\mu}\,.
\end{align}
Note that these operators can be used also to reproduce the $\cO(\lambda^2)$ contribution to the scattering process $(q)_n(\bar q)_{\bn}\rightarrow (q)_n(\bar q)_{\bn}$.

\paragraph{\underline{$(q)_n(\bar q)_{\bn}\rightarrow (q)_{\bn}(\bar q)_{n}:$}}
There are two possible diagrams which at $\cO(\lambda^2)$ are given by
\begin{align}
	\left. \fd{2.5cm}{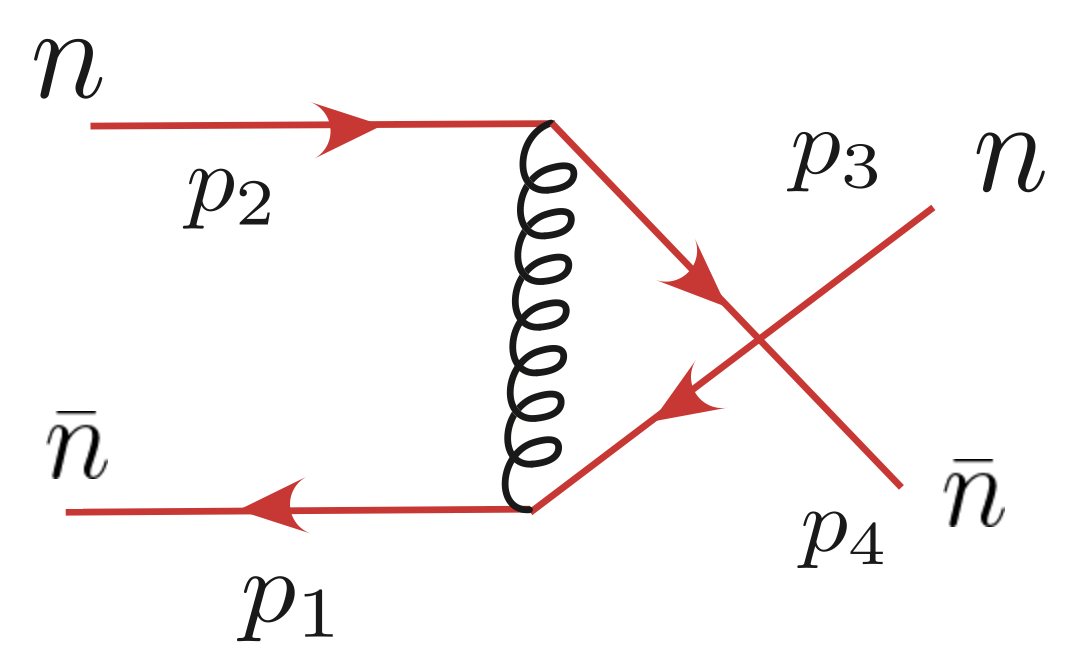}\right|_{\cO(\lambda^2)} 
&= -  ig^2\bar u_\bn(4)T^A\gamma^\mu_\perp u_n(2)\frac{1}{(n\cdot q_u)(\bn\cdot q_u)}\bar v_\bn(1)T^A\gamma_{\mu\perp}v_n(3)\,,
 \nn \\
	\left. \fd{2.5cm}{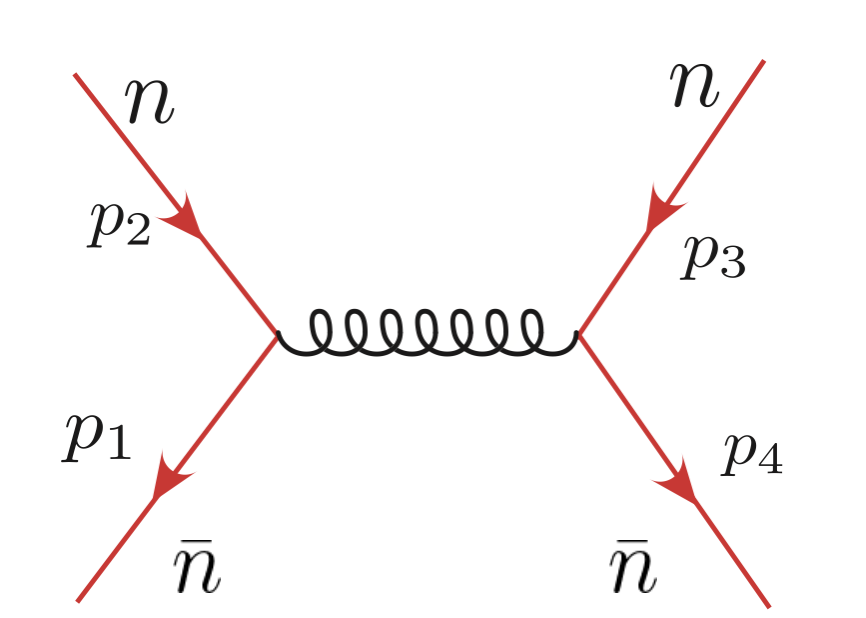}\right|_{\cO(\lambda^2)} 
&=ig^2\bar u_\bn(4)T^A\gamma^\mu_\perp v_n(3)\frac{1}{(n\cdot q_s)(\bn\cdot q_s)}\bar v_\bn(1)T^A\gamma_{\mu\perp} u_n(2)\,,
\end{align}
and they are reproduced by the operator 
\begin{align}
	2\pi\alpha_s\bar\chi_\bn T^B\gamma_{\perp\mu}\chi_n\frac{1}{n\cdot\cP\bn\cdot\cP}\bar\chi_\bn T^B\gamma_\perp^\mu\chi_n\,.
\end{align}
By Hermiticity, if we also consider $(q)_\bn(\bar q)_{n}\rightarrow (q)_{n}(\bar q)_{\bn}$, we should obtain the operator
\begin{align}
	2\pi\alpha_s\bar\chi_n T^B\gamma_{\perp\mu}\chi_\bn\frac{1}{n\cdot\cP\bn\cdot\cP}\bar\chi_n T^B\gamma_\perp^\mu\chi_\bn\,.
\end{align}

\paragraph{\underline{$(q)_n(g)_{\bn}\rightarrow (q)_{n}(g)_{\bn}:$}}
There are three diagrams which at $\cO{(\lambda^2)}$ evaluate to
\begin{align}
	\left. \fd{2.5cm}{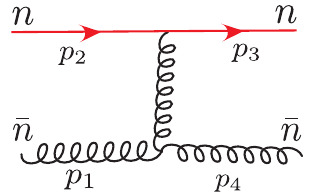}\right|_{\cO(\lambda^2)} &=-2ig^2\bar u_n(3)\frac{\Sl{\bar n}}{2}T^Bu_n(2)\frac{(n\cdot q)(\bar n\cdot q)}{(q_\perp^2)^2}if^{BA_4A_1}\epsilon^*_{4\perp}\cdot\epsilon_{1\perp}n\cdot p_1 \nn \\
	&-ig^2\bar u_n(3)T^B(\frac{\Sl{\bn}}{2}\frac{\Sl{p}_{3\perp}}{\bn\cdot p_3}\gamma_{\perp\mu}+\gamma_{\perp\mu}\frac{\Sl{p}_{2\perp}}{\bn\cdot p_2}\frac{\Sl{\bn}}{2})u_n(2)\frac{1}{q_\perp^2}if^{BA_4A_1}\, \nn \\
	&\times(\epsilon_{4\perp}^{*\mu}(2p_{4\perp}-2p_{1\perp})\cdot\epsilon_{1\perp}+\epsilon_{1\perp}^\mu(2p_{1\perp}-2p_{4\perp})\cdot\epsilon_{4\perp}^*-\epsilon^*_{4\perp}\cdot\epsilon_{1\perp}(p_{1\perp}^\mu+p_{4\perp}^\mu))\,, \nn \\
	\left. \fd{2.5cm}{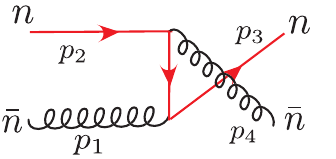}\right|_{\cO(\lambda^2)} &=-ig^2\bar u_n(3)T^{A_1}T^{A_4}\Sl{\epsilon}_{1\perp}\frac{n\cdot q_u\frac{\Sl{\bar n}}{2}}{(n\cdot q_u)(\bar n\cdot q_u)}\Sl{\epsilon}^*_{4\perp}u_n(2)\,, \nn \\
	\left. \fd{2.5cm}{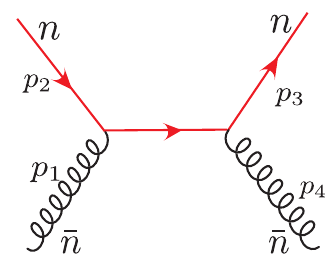}\right|_{\cO(\lambda^2)} &=-ig^2\bar u_n(3)T^{A_4}T^{A_1}\Sl{\epsilon}^*_{4\perp}\frac{n\cdot q_s\frac{\Sl{\bar n}}{2}}{(n\cdot q_s)(\bar n\cdot q_s)}\Sl{\epsilon}_{1\perp}u_n(2)\,,
\end{align}
so the operators at $\cO(\lambda^2)$ are
\begin{align}
	-&4\pi\alpha_s\cO^{qB}_{n\mu}\frac{i n \cdot \partial_{us} i \bn \cdot\partial_{us}}{(\cP_\perp^2)^2}\cO^{gB\mu}_\bn\,, \nn \\
	&4\pi\alpha_s\cO^{q(1)B}_{n\mu}\frac{1}{\cP_\perp^2}\cO^{g(1)B\mu}_\bn\,, \nn \\
	&-4\pi\alpha_s\bar\chi_n\Sl{\cB}_{\bn\perp}\frac{\Sl{\bn}}{2\bn\cdot\cP}\Sl{\cB}_{\bn\perp}\chi_n\,.
\end{align}
The Feynman rule for the hard rescattering operator is given by
\begin{align}
	\fd{2.5cm}{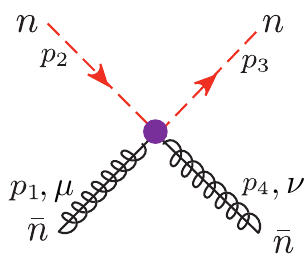}=-ig^2T^{A_1}T^{A_4}\left(\gamma_\perp^\mu-\frac{n^\mu}{n\cdot p_1}\Sl{p}_{1\perp}\right)\frac{\Sl{\bn}}{2\bn\cdot p_2}\left(\gamma_\perp^\nu-\frac{n^\nu}{n\cdot p_4}\Sl{p}_{4\perp}\right)+(1\leftrightarrow 4)\,.
\end{align}
Moreover, if we swap $n$ and $\bn$, we see that by considering $(q)_\bn(g)_{n}\rightarrow (q)_{\bn}(g)_{n}$ we should obtain the following operators:
\begin{align}
	-&4\pi\alpha_s\cO^{gB}_{n\mu}\frac{i n \cdot \partial_{us} i \bn \cdot\partial_{us}}{(\cP_\perp^2)^2}\cO^{qB\mu}_\bn\,, \nn \\
	&4\pi\alpha_s\cO^{g(1)B}_{n\mu}\frac{1}{\cP_\perp^2}\cO^{q(1)B\mu}_\bn\,, \nn \\
	&-4\pi\alpha_s\bar\chi_\bn\Sl{\cB}_{n\perp}\frac{\Sl{n}}{2n\cdot\cP}\Sl{\cB}_{n\perp}\chi_\bn\,.
\end{align}

\paragraph{\underline{$(g)_n(g)_{\bn}\rightarrow (g)_n(g)_{\bn}:$}}
There are four diagrams which at $\cO{(\lambda^2)}$ are (again only $\perp$ polarized gluons are necessary)
\begin{align}
	\left. \fd{2.5cm}{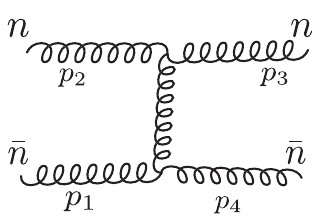}\right|_{\cO(\lambda^2)} &=-if^{BA_3A_2}f^{BA_4A_1}\frac{g^2}{q_\perp^2}\, \nn \\
	&\hspace{-2cm}\times [(\epsilon^*_{3\perp}\cdot\epsilon^*_{4\perp})(2(p_{3\perp}-p_{2\perp})\cdot\epsilon_{2\perp})(2(p_{4\perp}-p_{1\perp})\cdot\epsilon_{1\perp})+(2\leftrightarrow3) + (1\leftrightarrow4) + (2\leftrightarrow3,1\leftrightarrow4)\, \nn \\
	&\hspace{-2cm}-\epsilon^*_{3\perp}\cdot(p_{4\perp}+p_{1\perp})(\epsilon^*_{4\perp}\cdot\epsilon_{1\perp})(2(p_{3\perp}-p_{2\perp})\cdot\epsilon_{2\perp})+(2\leftrightarrow3)\, \nn \\
	&\hspace{-2cm}-\epsilon^*_{4\perp}\cdot(p_{2\perp}+p_{3\perp})(\epsilon^*_{3\perp}\cdot\epsilon_{2\perp})(2(p_{4\perp}-p_{1\perp})\cdot\epsilon_{1\perp})+(1\leftrightarrow4)\, \nn \\
	&\hspace{-2cm}+(\epsilon^*_{3\perp}\cdot\epsilon_{2\perp})(\epsilon^*_{4\perp}\cdot\epsilon_{1\perp})(p_{2\perp}+p_{3\perp})\cdot(p_{4\perp}+p_{1\perp})]\, \nn \\
	&\hspace{-2cm}+if^{BA_3A_2}f^{BA_4A_1}\frac{g^2(n\cdot q)(\bn\cdot q)}{(q_\perp^2)^2}(\epsilon^*_{3\perp}\cdot\epsilon_{2\perp})(\epsilon^*_{4\perp}\cdot\epsilon_{1\perp})\frac{\bn\cdot(p_2+p_3)n\cdot(p_1+p_4)}{2}\,, \nn \\
	\left. \fd{2.5cm}{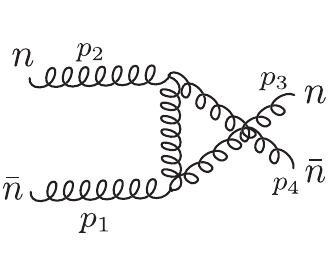}\right|_{\cO(\lambda^2)} &=-if^{BA_4A_2}f^{BA_3A_1}\frac{g^2}{(n\cdot q_u)(\bn\cdot q_u)}(\epsilon_{2\perp}\cdot\epsilon_{4\perp}^*)(\epsilon^*_{3\perp}\cdot\epsilon_{1\perp})\frac{\bn\cdot p_2n\cdot p_1+\bn\cdot p_3n\cdot p_4}{2}\,, \nn \\
	\left. \fd{2.5cm}{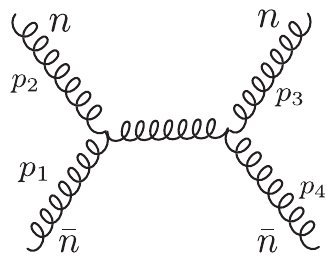}\right|_{\cO(\lambda^2)} &=if^{BA_2A_1}f^{BA_4A_3}\frac{g^2}{(n\cdot q_s)(\bn\cdot q_s)}(\epsilon_{2\perp}\cdot\epsilon_{1\perp})(\epsilon^*_{3\perp}\cdot\epsilon_{4\perp}^*)\frac{\bn\cdot p_2n\cdot p_4+\bn\cdot p_3n\cdot p_1}{2}\,, \nn \\
	\left. \fd{2.5cm}{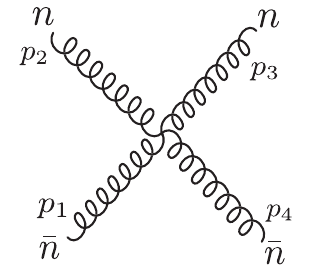}\right|_{\cO(\lambda^2)} &=-ig^2[f^{BA_2A_3}f^{BA_1A_4}(\epsilon_{2\perp}\cdot\epsilon_{1\perp}\epsilon^*_{3\perp}\cdot\epsilon^*_{4\perp}-\epsilon_{2\perp}\cdot\epsilon^*_{4\perp}\epsilon_{1\perp}\cdot\epsilon^*_{3\perp})\, \nn \\
	&\qquad\quad 
    + f^{BA_2A_1}f^{BA_3A_4}(\epsilon_{2\perp}\cdot\epsilon^*_{3\perp}\epsilon_{1\perp}\cdot\epsilon^*_{4\perp}-\epsilon_{2\perp}\cdot\epsilon^*_{4\perp}\epsilon_{1\perp}\cdot\epsilon^*_{3\perp})\, \nn \\
	&\qquad\quad 
    + f^{BA_2A_4}f^{BA_3A_1}(\epsilon_{2\perp}\cdot\epsilon^*_{3\perp}\epsilon_{1\perp}\cdot\epsilon^*_{4\perp}-\epsilon_{2\perp}\cdot\epsilon_{1\perp}\epsilon^*_{3\perp}\cdot\epsilon^*_{4\perp})]\,,
\end{align}
so the operators are
\begin{align}
	-&4\pi\alpha_s\cO^{gB}_{n\mu}\frac{i n \cdot \partial_{us} i \bn \cdot\partial_{us}}{(\cP_\perp^2)^2}\cO^{gB\mu}_\bn\,, \nn \\
	&4\pi\alpha_s\cO^{g(1)B}_{n\mu}\frac{1}{\cP_\perp^2}\cO^{g(1)B\mu}_\bn\,, \nn \\
	&2\pi\alpha_sif^{BCD}if^{BEF}(\cB^{C}_{n\perp}\cdot\cB^D_{\bn\perp})(\cB^{E}_{n\perp}\cdot\cB^F_{\bn\perp})\, \nn \\
	+&2\pi\alpha_sif^{BCD}if^{BEF}(\cB^C_{n\perp}\cdot\cB^E_{n\perp})(\cB^D_{\bn\perp}\cdot\cB^F_{\bn\perp})\, \nn \\
	+&2\pi\alpha_sif^{BCD}if^{BEF}(\cB^C_{n\perp}\cdot\cB^E_{\bn\perp})(\cB^D_{\bn\perp}\cdot\cB^F_{n\perp})\, \nn \\
	+&2\pi\alpha_sif^{BCD}if^{BEF}(\cB^C_{n\perp}\cdot\cB^E_{\bn\perp})(\cB^D_{n\perp}\cdot\cB^F_{\bn\perp})\,.
\end{align}

\bibliography{bibliography}{}
\bibliographystyle{jhep}

\end{document}